\documentclass{jfm}

\usepackage{graphicx}
\usepackage[T1]{fontenc}
\usepackage{newtxtext}
\usepackage{newtxmath}
\DeclareMathAlphabet{\mathcal}{OMS}{cmsy}{m}{n}
\usepackage{natbib}
\usepackage{booktabs}
\usepackage{placeins}
\usepackage{xcolor}
\usepackage{hyperref}
\hypersetup{
    colorlinks = true,
    urlcolor   = blue,
    citecolor  = blue,
}

\makeatletter
\let\pagelimitfooter\relax
\let\absfooterflag\relax % The revised abstract has been checked to fit on page 1.
\makeatother

\newcommand{\ReR}{\mathit{Re}_{R}}
\newcommand{\StR}{\mathit{St}_{R}}

\newcommand{\todvel}{\boldsymbol{u}}
\newcommand{\todconv}{\boldsymbol{c}}
\newcommand{\todimag}{\mathrm{i}}
\newcommand{\todreal}{\operatorname{Re}}
\definecolor{todpositive}{HTML}{B40426}
\definecolor{todnegative}{HTML}{3B4CC0}

\title{On the near-wake structure and instability of flow past a wall-mounted hemisphere}

\author{Huanxia Wei\aff{1},
  Yaguang Xie\aff{2},
  Chao Xia\aff{3}\corresp{\email{chao.xia@chalmers.se}},
  Qing Jia\aff{4},
  Zhigang Yang\aff{4,5}
  \and Shuolin Xiao\aff{6}\corresp{\email{sxiao20@jh.edu}}}

\affiliation{\aff{1}Department of Mechanical and Aerospace Engineering, The University of Manchester, Manchester M13 9PL, United Kingdom
\aff{2}Advanced Gas Turbine Laboratory, Institute of Engineering Thermophysics, Chinese Academy of Sciences, Beijing 100190, China
\aff{3}Department of Mechanical Engineering, Chalmers University of Technology, Gothenburg 412 96, Sweden
\aff{4}College of Automotive and Energy Engineering, Tongji University, Shanghai 201804, China
\aff{5}Beijing Aeronautical Science and Technology Research Institute, The Commercial Aircraft Corporation of China, Beijing 102211, China
\aff{6}Ralph O'Connor Sustainable Energy Institute, Johns Hopkins University, Baltimore, Maryland 21218, United States}
\begin{document}
\maketitle

\begin{abstract}
Flow past a hemisphere mounted in a Blasius boundary layer is studied at $\ReR=650$ and $1370$ by direct numerical simulation. As $\ReR$ increases, the mean recirculation region lengthens, the downstream central upwash doubles, and the regular, symmetric train of primary hairpins becomes more closely spaced, flanked by secondary side hairpins and modulated quasi-periodically at $\StR\approx0.04$. Global stability analysis of the steady base flow yields one weakly unstable varicose mode at $\ReR=650$, replaced at $\ReR=1370$ by a broad band of unstable varicose modes spanning the shedding frequencies, alongside weaker, predominantly antisymmetric modes. In the saturated wake, time-domain spectral proper orthogonal decomposition separates harmonic shedding at $\ReR=650$ from the broadened shedding band and elongated low-frequency structures at $\ReR=1370$, while triadic dynamics shows that shedding draws energy from the mean shear and its second harmonic is fed by two routes. At $\ReR=1370$, two local amplification mechanisms operate in the lower central upwash. Negative vertical shear beneath the lifted steady wake deficit, erased by mixing at $\ReR=650$, survives saturation, and the upward flux of streamwise momentum turns from a local sink into a source as shedding stresses descend into this layer. Slow vertical oscillation of the counter-rotating streamwise vortex pair produces a wall-normal compression that locally focuses shedding energy on the centre plane, phase-locked with stress modulation from beating between neighbouring shedding components. This central gain is embedded in negative cross-plane shear work on the flanks.
\end{abstract}

% Keywords are chosen from the JFM list during online submission:
% Wakes; Vortex shedding; Absolute/convective instability.
% \begin{keywords}
% \end{keywords}

% {\bf MSC Codes }  {\it(Optional)} Please enter your MSC Codes here

\section{Introduction}
\label{sec:introduction}

Flow past a wall-mounted hemisphere is a canonical configuration in which a boundary layer meets a smooth three-dimensional obstacle attached to a no-slip wall, with no separation lines fixed by sharp edges. Whereas the wake of a free sphere passes from a steady axisymmetric state through a symmetry-breaking bifurcation and a Hopf bifurcation to unconfined periodic shedding \citep{JohnsonPatel1999,FabreAugusteMagnaudet2008}, the wall removes the axial and fore--aft symmetries, fixes a junction line and supplies boundary-layer vorticity, so that the laminar hemisphere wake passes through states that cannot be obtained by truncating the sphere wake \citep{KimChoi2003}. The upstream stagnation region, the horseshoe-vortex system, the top and side shear layers and the flow separating from the body form a single wall-bounded wake, controlled by near-wall vorticity generation, wall-normal momentum exchange and three-dimensional pressure gradients. The same coupling governs hemispherical domes and protrusions in aerodynamic, hydraulic and environmental flows, whose pressure loading and wake structure depend strongly on the thickness and turbulence level of the incoming boundary layer \citep{ToyMossSavory1983,TaniguchiSakamotoKiyaArie1982,SavoryToy1986b,ChengFu2010}. A laminar incoming boundary layer isolates these interactions from the effects of free-stream and boundary-layer turbulence.

The near wake is shaped first by the junction flow. The upstream horseshoe-vortex system is dynamically coupled to the downstream wake rather than being a passive appendage \citep{Baker1979,DevenportSimpson1990}, and junction flows combine slow unsteadiness, multiple vortical scales and strong near-wall anisotropy \citep{Simpson2001}. Around low-aspect-ratio obstacles, vorticity generated at the wall is turned and organised into trailing streamwise vortex pairs \citep{MasonMorton1987}, which interact with the separated top and side shear layers \citep{SavoryToy1988,HajimirzaieWojcikBuchholz2012} and, through the horseshoe system and the side wake, affect force production and wake organisation \citep{AsgariSaeediEtemadi2022}.

The wake topology evolves with the Reynolds number $\ReR=U_\infty R/\nu$, based on the free-stream velocity $U_\infty$, the radius (or height) $R$ of the hemisphere and the kinematic viscosity $\nu$. At moderate $\ReR$, the arch-shaped recirculation region behind the body sheds a regular, symmetric train of main hairpin vortices, accompanied by the legs of the horseshoe vortex, side hairpins and secondary vortices \citep{AcarlarSmith1987,ZhouWangFan2010}. Such hairpin packets organise wall-normal momentum transport \citep{ZhouAdrianBalachandarKendall1999}. Near $\ReR=1370$, main, side and counter-rotating hairpins are coupled through quasi-streamwise vortices, and hairpin formation follows wall-normal velocity fluctuations and pressure-gradient effects \citep{TuEtAl2023,LiuEtAl2024}. As $\ReR$ increases further, single-hairpin shedding gives way to paired and less ordered states \citep{TuEtAl2024}, and to coalescence and grouped shedding beyond $\ReR$ of order $2000$ \citep{TamaiAsaedaTanaka1987}. Symmetric and asymmetric shedding can also coexist, the asymmetric component following the motion of the side hairpins and of the horseshoe vortex \citep{LiuZhuWang2025}. The near wake is thus governed by interactions between the upstream junction vortex, the top and side shear layers, the hairpin vortices and secondary three-dimensional modes.

At higher Reynolds numbers and in turbulent boundary layers, the incoming turbulence erodes much of this fine-scale coherence, yet hairpin-type and horseshoe-vortex structures persist \citep{SavoryToy1986a}, and symmetric arch-type roll-up alternates with side separation and large-scale motion of von K\'arm\'an type \citep{Manhart1998}. Lateral oscillations, arch-type structures, side vortices and the horseshoe system coexist in the turbulent hemisphere wake \citep{TavakolAboualiYaghoubi2015,WoodEtAl2016}, and their relative prominence depends on the inflow, the Reynolds number \citep{CaoTamura2020} and the submergence ratio $\delta_{99}/R$, where $\delta_{99}$ is the boundary-layer thickness \citep{LiuWangZhouLiQiu2024}. Turbulent inflow modifies, without removing, the organisation set by the junction vortex, the separated shear layers and the trailing vortex pairs. Across laminar and turbulent regimes, the competition between symmetric arch or hairpin shedding and asymmetric lateral motion recurs, rooted in the instability of the near wake.

The hemisphere is also a smooth, isolated roughness element, behind which finite-amplitude three-dimensional disturbances trigger roughness-induced transition \citep{KlebanoffTidstromSargent1962,KlebanoffClevelandTidstrom1992}. Depending on the geometry, aspect ratio and submergence of the element, the steady wake becomes globally unstable to varicose (symmetric) or sinuous (antisymmetric) modes, which grow in the shear layers surrounding the low-speed region behind the element \citep{LoiseauEtAl2014,YeSchrijerScarano2016,YeSchrijerScarano2018,MaMahesh2022,MaMahesh2023}. Varicose modes are symmetric about the centre plane and roll the shear layer above the element into hairpin vortices, whereas sinuous modes displace the low-speed region laterally. For hemispherical roughness, the primary global instability is varicose, and its structural sensitivity identifies the region of the steady flow that drives it \citep{CitroEtAl2015}. The linear dynamics of the steady base flow govern the onset of unsteadiness. Finite-amplitude saturation, by contrast, distorts the time-mean shear and shifts the shedding frequency away from that of the leading eigenmode \citep{Barkley2006,SippLebedev2007}, and it can activate energy sources that the linear eigenmodes do not exploit or suppress those that they do.

Beyond onset, the wake saturates into a shedding state with harmonics, a broadened shedding band and slow modulation. How this state sustains itself depends on two processes that a single-frequency modal description does not resolve: nonlinear transfer of energy between frequencies, and the interaction between slow deformation of the wake and the shedding fluctuations. Because the advective nonlinearity is quadratic, energy reaches a given frequency only through triads of frequencies that sum to it, so the energetic ranking of the modes need not reflect the pathways that sustain them. Dynamic mode decomposition and spectral proper orthogonal decomposition (SPOD) \citep{SieberEtAl2016SPOD,TowneEtAl2018} isolate the dominant frequency bands and spatial structures of hemisphere-generated disturbances \citep{TangJiang2012,ZhangEtAl2023}. A ranking of modes by their energy at each frequency, however, does not identify the triadic pathways through which the stationary shear and the primary shedding feed the harmonics \citep{YeungChuSchmidt2026}, nor how mean-flow distortion and low-frequency wake modulation alter the local production of shedding fluctuations. Resolving these processes requires near-wall and near-body gradients, the coupling between pressure and vorticity, and the linearised operators of the steady flow. Time-resolved tomographic particle image velocimetry (PIV) now captures the outer velocity topology of the wake in detail, but these quantities remain difficult to obtain experimentally, and large-eddy simulations at higher Reynolds numbers add subgrid modelling and turbulent inflow conditions that obscure the transitional instability dynamics.

Three open questions guide the present work. The first concerns the effect of the Reynolds number at fixed inflow conditions: existing comparisons often change the boundary-layer state, the facility, the measurement domain or the turbulence level together with $\ReR$, leaving unclear how the near-wake topology and frequency content evolve from near-onset, single-frequency shedding to broadband shedding with a low-frequency modulation. The second concerns the connection between linear instability and the saturated wake: how the varicose and antisymmetric global modes of the steady flow and their energy sources relate to the symmetry, frequency content and energy supply of the saturated wake. The third concerns the nonlinear sustenance of the saturated wake: which triadic pathways feed the shedding and its harmonics, and how mean-flow distortion and low-frequency wake modulation alter the local energy supply to the shedding fluctuations. Answering these questions requires a data set in which the nonlinear wake, the pressure field and the linearised dynamics are all available.

The present study uses fully resolved direct numerical simulation (DNS) at $\ReR=650$ and $1370$, at a fixed inlet boundary-layer thickness $\delta_{99}/R=1.165$, to follow the wake from near-onset, single-frequency limit-cycle shedding to broadband shedding with a low-frequency modulation. The higher Reynolds number matches the nominal Reynolds number and submergence ratio of the time-resolved tomographic PIV study of \citet{TuEtAl2023}. It lies in the regime of well-developed main and side hairpin shedding, below the threshold for grouped shedding identified by \citet{TamaiAsaedaTanaka1987}. The lower Reynolds number places the wake close to the onset of global instability, as shown in \S\ref{sec:stability}. Comparing the two states within a single discretisation isolates the effect of the Reynolds number. Beyond the onset analysis of \citet{CitroEtAl2015} and the measurements of \citet{LiuZhuWang2025}, the study resolves the nonlinear energy-transfer pathways of the saturated wake and connects them to the linear dynamics of the steady flow. The analysis proceeds in three steps. First, mean statistics, the instantaneous vortex topology \citep{HuntWrayMoin1988} and a global linear stability analysis \citep{Theofilis2011} of the steady flow, performed on the same mesh as the DNS, establish the wake structure, the global eigenspectra and the modal Reynolds--Orr budgets at both Reynolds numbers. Second, time-domain SPOD \citep{SieberEtAl2016SPOD} and triadic orthogonal decomposition (TOD) \citep{YeungChuSchmidt2026} isolate the coherent shedding and low-frequency modes and quantify the triadic routes that sustain the shedding and feed its second harmonic. Third, local phase-conditioned energy budgets quantify the survival of negative vertical shear in the lower central upwash at $\ReR=1370$, which reverses the local shear production, and the slow compression of the shedding stress by the streamwise vortex pair in phase with beating within the shedding band.

The paper is organised as follows. Section~\ref{sec:problemformulation} describes the numerical method, the computational set-up, the resolution checks and the comparison with experiments. Section~\ref{sec:results} presents the mean flow, the vortex structures and forces, the global stability of the steady flows, the SPOD modes and triadic energy transfer, and the mean-shear and slow-deformation mechanisms at $\ReR=1370$. Conclusions are drawn in \S\ref{sec:conclusions}. %Appendices~\ref{app:stability-method} and \ref{app:modal-diagnostics} document the stability computations and supplementary SPOD and TOD diagnostics.

\section{Problem formulation}
\label{sec:problemformulation}
\subsection{Numerical methods}
\label{sec:numericalmethods}

The simulations solve the incompressible Navier--Stokes equations,
\begin{equation}
  \nabla\cdot\boldsymbol{u}=0,\qquad
  \frac{\partial\boldsymbol{u}}{\partial t}
  +\boldsymbol{u}\cdot\nabla\boldsymbol{u}
  =-\nabla p + \frac{1}{\ReR}\nabla^2\boldsymbol{u},
  \label{eq:nse}
\end{equation}
where $\boldsymbol{u}=(u,v,w)$ and $p$ are the velocity and the kinematic pressure, made dimensionless with the free-stream velocity $U_\infty$ and the hemisphere radius $R$.

The equations are discretised with the spectral-element method \citep{Patera1984} and solved with the GPU-based code NekRS \citep{FischerEtAl2022} on four nodes of the Arrhenius GPU cluster, each hosting four NVIDIA GH200. The domain is decomposed into curvilinear hexahedral elements. Within each element, velocity and pressure are represented by polynomials of the same order ($P_N$--$P_N$ formulation) on tensor-product Gauss--Lobatto--Legendre (GLL) points. Derivatives and metric terms are evaluated in the mapped element coordinates, so that the curved surface of the hemisphere and its junction with the wall are represented without a stair-step approximation. The production simulations use polynomial order $N=7$. The nonlinear term is evaluated in convective form and dealiased by over-integration. All dynamically active scales are resolved, as verified below.
Time advancement uses a third-order backward-differentiation formula with third-order explicit extrapolation of the nonlinear terms. The time step is $\Delta t^*=5.0\times10^{-4}$, and the maximum Courant number remains below $0.4$ in all runs.

% The initial condition is the inflow Blasius boundary-layer profile extended through the domain, with a small three-dimensional disturbance of amplitude $10^{-4}U_\infty$ introduced near the separated-wake region to remove artificial symmetry. The flow is then advanced until the integrated forces and low-order wake statistics become statistically stationary. Mean fields and second-order moments are accumulated over the final $50$ units of $t^*$ of each run.

\subsection{Numerical set-up}
\label{sec:numericalsetup}

\begin{figure}
  \centerline{\includegraphics[width=\textwidth]{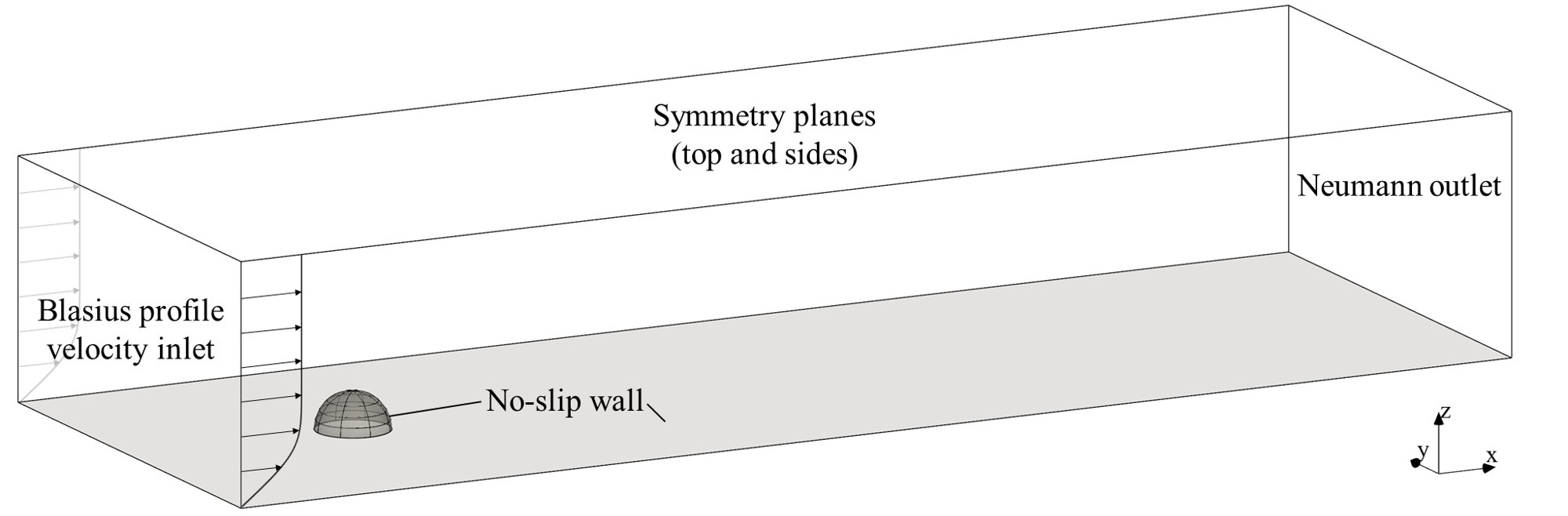}}
  \caption{Computational domain and boundary conditions.}
  \label{fig:geometry}
\end{figure}

The computational domain and boundary conditions are sketched in figure~\ref{fig:geometry}. A hemisphere of radius $R$ is mounted on a flat plate at $z=0$ with its centre at the origin, and $x$, $y$ and $z$ denote the streamwise, spanwise and wall-normal coordinates. Coordinates are made dimensionless with $R$ as $(x^*,y^*,z^*)=(x/R,y/R,z/R)$, time as $t^*=tU_\infty/R$ and velocities in units of $U_\infty$. A Blasius profile of thickness $\delta_{99}/R=1.165$, with displacement thickness $\delta^*/R=0.41$, is prescribed at the inlet, $x^*=-5$, where $\delta_{99}$ is the height at which the streamwise velocity reaches $0.99U_\infty$. No disturbances are added to the inflow. Two cases are simulated, at $\ReR=650$ and $1370$. The first lies close to the onset of global instability, and the second matches the nominal parameters of \citet{TuEtAl2023}. Over the $5R$ of plate between the inlet and the hemisphere centre, the undisturbed Blasius layer grows to $\delta_{99}/R=1.24$ at $\ReR=650$ and $1.20$ at $\ReR=1370$. The undisturbed velocity at the height of the hemisphere is then $u_h/U_\infty=0.952$ and $0.961$, giving $\mathit{Re}_h=u_hR/\nu=619$ and $1316$, respectively.

The computational domain extends over $-5\leq x^*\leq20$, $-5\leq y^*\leq5$ and $0\leq z^*\leq4$ ($25R\times10R\times4R$). Preliminary implicit large-eddy simulations at $\ReR=1370$ in a larger domain of size $56.25R\times18R\times8R$ confirmed that the outer boundaries do not affect the near wake, with the mean drag coefficient $\overline{C}_D$ and recirculation length $L_r^*$ differing by $1.4\,\%$ and $0.6\,\%$, respectively, from the production DNS.
No-slip conditions are imposed on the hemisphere and the bottom wall. At the inlet, $u=U_B(z^*)$ and $v=w=0$, where $U_B$ is the Blasius profile. A homogeneous Neumann condition is applied to the velocity at the outlet, and the lateral and upper boundaries are treated as symmetry planes.

Statistical stationarity is established from the forces and wake statistics before sampling begins. At $\ReR=650$ the flow is first advanced over $0\leq t^*\leq555$, i.e.\ 22.2 flow-through times of the domain. Statistics are then collected over $555\leq t^*\leq605$, a window of length $T_s=50$ containing approximately 10.5 shedding periods, from 1000 snapshots separated by $\Delta t^*_s=0.05$. At $\ReR=1370$ the initial transient spans $0\leq t^*\leq550$ (22 flow-through times) and is followed by two consecutive sampling windows. The short window, $550\leq t^*\leq600$ ($T_s=50$), contains 1000 snapshots at $\Delta t^*_s=0.05$ and is used for the shedding and triadic energy-transfer diagnostics. The long window, $600\leq t^*\leq1100$ ($T_s=500$, or 20 flow-through times), contains 1000 snapshots at $\Delta t^*_s=0.5$ and resolves the slow modulation at $\StR\approx0.04$. In all three windows, instantaneous fields are stored on the spectral elements inside $-3.5\leq x^*\leq12.5$, $-3.0\leq y^*\leq3.0$ and $0\leq z^*\leq3.5$.

\subsection{Mesh generation and verification}
\label{sec:meshverification}

The mesh is a body-fitted, multi-block structured mesh of hexahedral spectral elements. A curved O-grid resolves the hemisphere and its junction with the wall and is connected to uniformly spaced Cartesian blocks downstream of, beside and above the obstacle. The production mesh, G3, contains $437\,436$ curved hexahedral elements, giving $2.24\times10^8$ GLL points in total at $N=7$ (counting element-boundary points separately). %The element quality audit gives a minimum sampled scaled Jacobian of $0.577$, a first-percentile sampled scaled Jacobian of $0.749$, and a maximum edge-aspect ratio of $7.11$.

\begin{figure}
  \centerline{\includegraphics[width=\textwidth]{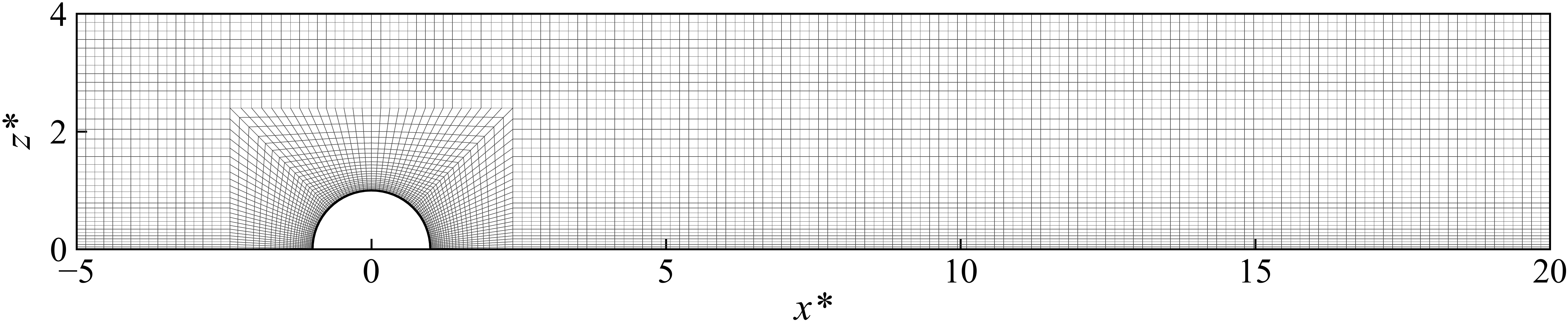}}
  \caption{Spectral-element mesh on the centre plane, $y^*=0$.}
  \label{fig:mesh}
\end{figure}

Figure~\ref{fig:mesh} shows the element distribution on the centre plane. Convergence with grid and polynomial order is assessed with the refinement sequence in table~\ref{tab:verification}: the grid sequence varies the element size at fixed $N=7$, and the order sequence varies $N$ on the G3 mesh. The force coefficients are defined as $(C_D,C_S,C_L)=(F_x,F_y,F_z)/(\tfrac{1}{2}\rho U_\infty^2 A_p)$, where $\rho$ is the fluid density and $A_p=\tfrac{1}{2}\pi R^2$ is the projected frontal area of the hemisphere. The monitored quantities are the mean viscous and pressure drag coefficients, $\overline{C}_{D,v}$ and $\overline{C}_{D,p}$, the mean lift coefficient $\overline{C}_{L}$ and the mean recirculation length on the centreline, $L_r^*$. The verification is performed at $\ReR=1370$ over a fixed 50-time-unit sampling window, which places the more stringent demand on spatial resolution. The G3-7 resolution is used for the production runs: its monitored quantities differ from the G4-7 values by less than $0.06\,\%$ and from the G3-9 values by less than $0.09\,\%$, at a substantially lower computational and storage cost.

\begin{table}
  \begin{center}
  \def~{\hphantom{0}}
  \begin{tabular}{lccccccc}
    Case & Elements & $N$ & GLL points & $\overline{C}_{D,v}$ & $\overline{C}_{D,p}$ & $\overline{C}_{L}$ & $L_r^*$ \\[3pt]
    G1-7 & $2.40\times10^5$ & 7 & $1.23\times10^8$ & 0.04870 & 0.24332 & 0.23211 & 4.287 \\
    G2-7 & $3.60\times10^5$ & 7 & $1.84\times10^8$ & 0.04841 & 0.24147 & 0.23084 & 4.305 \\
    G3-7 & $4.37\times10^5$ & 7 & $2.24\times10^8$ & 0.04827 & 0.24058 & 0.23015 & 4.327 \\
    G4-7 & $6.20\times10^5$ & 7 & $3.17\times10^8$ & 0.04826 & 0.24052 & 0.23007 & 4.329 \\
    G3-5 & $4.37\times10^5$ & 5 & $9.45\times10^7$ & 0.04826 & 0.24054 & 0.23020 & 4.321 \\
    G3-6 & $4.37\times10^5$ & 6 & $1.50\times10^8$ & 0.04829 & 0.24069 & 0.22986 & 4.316 \\
    G3-8 & $4.37\times10^5$ & 8 & $3.19\times10^8$ & 0.04828 & 0.24064 & 0.22989 & 4.319 \\
    G3-9 & $4.37\times10^5$ & 9 & $4.37\times10^8$ & 0.04827 & 0.24059 & 0.22996 & 4.324 \\
  \end{tabular}
  \caption{Grid and polynomial-order convergence at $\ReR=1370$ (averaged over $50R/U_\infty$). Case names give the mesh and the polynomial order $N$. The production case is G3-7, with $437\,436$ hexahedral elements.}
  \label{tab:verification}
  \end{center}
\end{table}

The resolution of the dissipative scales is checked on the production meshes at both Reynolds numbers with a refined form of the Gr\"otzbach criterion \citep{Grotzbach1983,MoinMahesh1998}. The local Kolmogorov scale is evaluated from the resolved dissipation as $\eta_K=(\nu^3/\epsilon)^{1/4}$, with $\epsilon=2\nu S_{ij}S_{ij}$ and $S_{ij}$ the strain-rate tensor. For each subcell of a spectral element, the ratios $r_k=\Delta_k/\eta_K$ ($k=1,2,3$) are formed along the three local element directions, and the most restrictive ratio is $r_{\max}=\max_k r_k$. The reference criterion is $r\leq\pi$, which is satisfied everywhere at $\ReR=650$, while $r<2\pi$ holds everywhere at $\ReR=1370$. Table~\ref{tab:grotzbachverification} gives the statistics for the more demanding case, $\ReR=1370$, evaluated from the full field at $t^*=550$. The 99th percentiles $p_{99,V}$ are volume-weighted.

\begin{table}
  \begin{center}
  \def~{\hphantom{0}}
  \begin{tabular}{lcccc}
    Diagnostic &  $N_s(r>\pi)/N_s$ & $V(r>\pi)/V$ & $p_{99,V}$ & $\max(r)$ \\[3pt]
    $r_1$ & $0.0535\,\%$ & $0.0328\,\%$ & 1.804 & 4.794 \\
    $r_2$ & $0.0499\,\%$ & $0.0310\,\%$ & 1.804 & 4.697 \\
    $r_3$ & $0.00366\,\%$ & $0.00161\,\%$ & 1.206 & 5.392 \\
    $r_{\max}$ & $0.0906\,\%$ & $0.0515\,\%$ & 1.967 & 5.392 \\
  \end{tabular}
  \caption{Statistics of the refined Gr\"otzbach criterion at $\ReR=1370$ ($t^*=550$): fractions of subcells, $N_s(r>\pi)/N_s$, and of volume, $V(r>\pi)/V$, with $r>\pi$; volume-weighted 99th percentile $p_{99,V}$; and maximum of $r$.}
  \label{tab:grotzbachverification}
  \end{center}
\end{table}

\subsection{Comparison with experiments}
\label{sec:validation}

Once differences in background disturbance level and inflow symmetry are taken into account, the simulated wakes are consistent with experiments on hemispheres in laminar boundary layers. At $\ReR=650$, the saturated shedding frequency, $\StR\approx0.21$, agrees closely with the low-turbulence water-channel measurements of \citet{AcarlarSmith1987}, who report $fR/u_h\approx0.22$--$0.25$ at comparable Reynolds numbers with a free-stream turbulence intensity of at most $0.2\,\%$, where $u_h$ is the undisturbed velocity at the hemisphere height (\S\ref{sec:numericalsetup}). At $\ReR=1370$, the shedding band $0.25\leq\StR<0.45$ and its two leading components, $\StR=0.32$ and $0.36$, lie within the range $fR/u_h\approx0.30$--$0.38$ reported by \citet{AcarlarSmith1987} at this Reynolds number (broadening to $0.20$--$0.37$ above $\ReR\approx1400$), and the component at $0.36$ matches the primary hairpin-shedding peak measured by \citet{LiuZhuWang2025} at $\mathit{Re}_h=1530$ and $\delta/R=1.12$. The elevated upper shear layer and the primary hairpin heads, at $z^*\approx1.1$--$1.2$, also agree with the tomographic PIV measurements of \citet{TuEtAl2023} ($z^*\approx1.15$) and \citet{LiuZhuWang2025} ($z^*\approx1.1$).

\citet{TuEtAl2023}, by contrast, reported a higher main shedding frequency ($\mathit{St}_1=0.468$), a shorter recirculation region on the centre plane, closing at $x^*\approx3.0$ compared with $L_r^*=4.33$ here (table~\ref{tab:verification}), and a subharmonic peak at half the shedding frequency ($\mathit{St}_{1/2}=0.234$) linked to downstream vortex merging, whereas \citet{LiuZhuWang2025} identified an asymmetric shedding mode at half the symmetric shedding frequency at $\mathit{Re}_h=1530$. These differences reflect three factors: the sensitivity of a transitional separated shear layer to free-stream turbulence (below $0.8\,\%$ in the water channel, whereas no inflow disturbances are imposed here); a slight spanwise asymmetry of the vertically mounted plate, noted by \citet{TuEtAl2023}; and the development of the upstream boundary layer. Indeed, within the same water channel, the change in leading-edge distance and Reynolds number between the two experiments lowers $\mathit{St}_1$ to $0.36$. With disturbance-free, symmetric inflow ($|C_S|\sim10^{-5}$), the separated shear layer remains laminar further downstream before rolling up, which lengthens the mean recirculation region and preserves symmetric hairpin shedding.

\section{Results and discussion}
\label{sec:results}

\subsection{Mean flow and secondary circulation}
\label{sec:meanflow}

\begin{figure*}
  \centering
  \includegraphics[width=\textwidth]{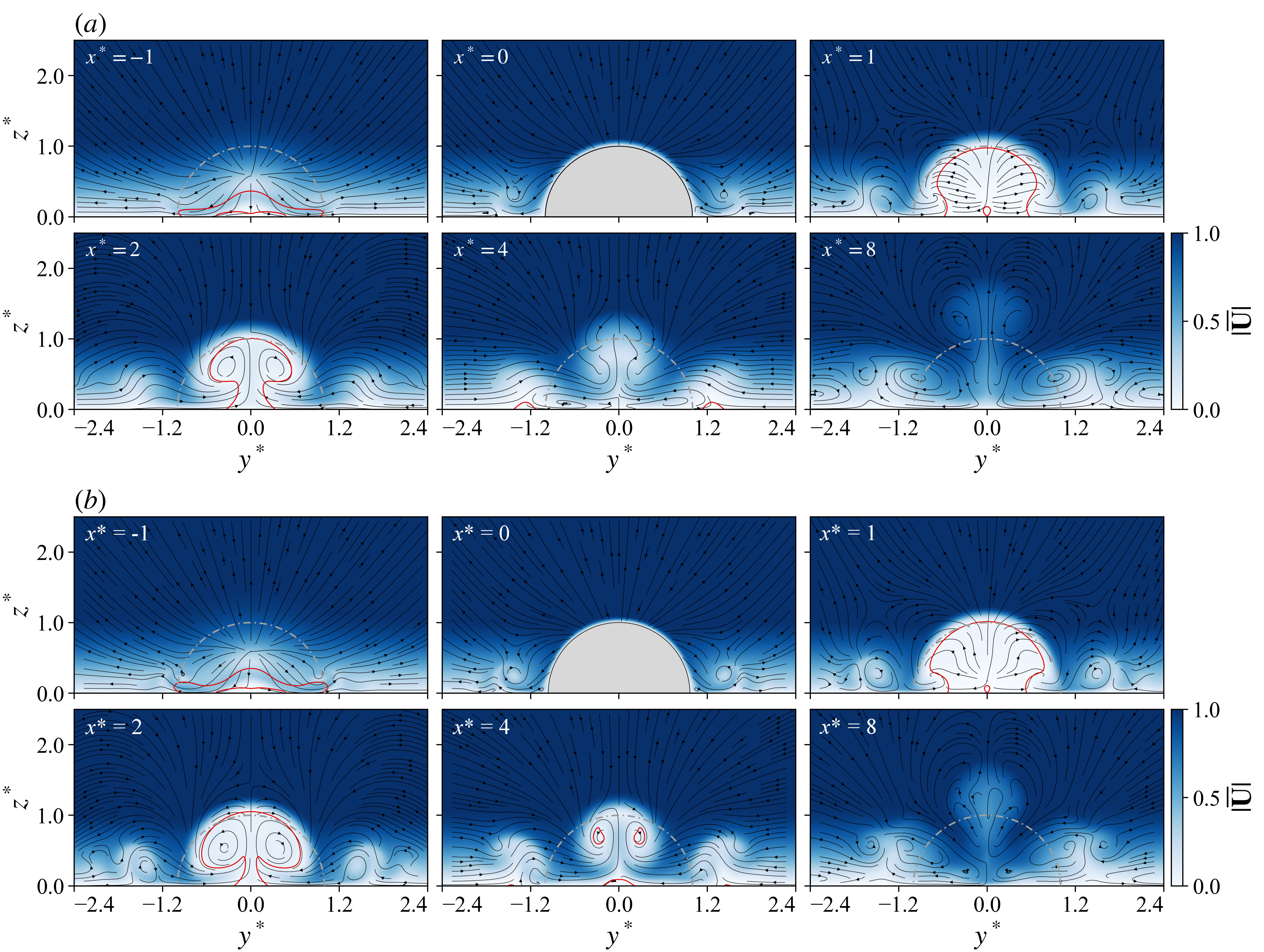}
  \caption{Mean velocity magnitude and cross-plane streamlines for (\textit{a}) $\ReR=650$ and (\textit{b}) $\ReR=1370$. Red curves mark $\overline{U}=0$. An animation of this figure including more $x^*$ positions is available as supplementary movie 1.}
  \label{fig:mean_um_slices}
\end{figure*}

\begin{figure*}
  \centering
  \includegraphics[width=\textwidth]{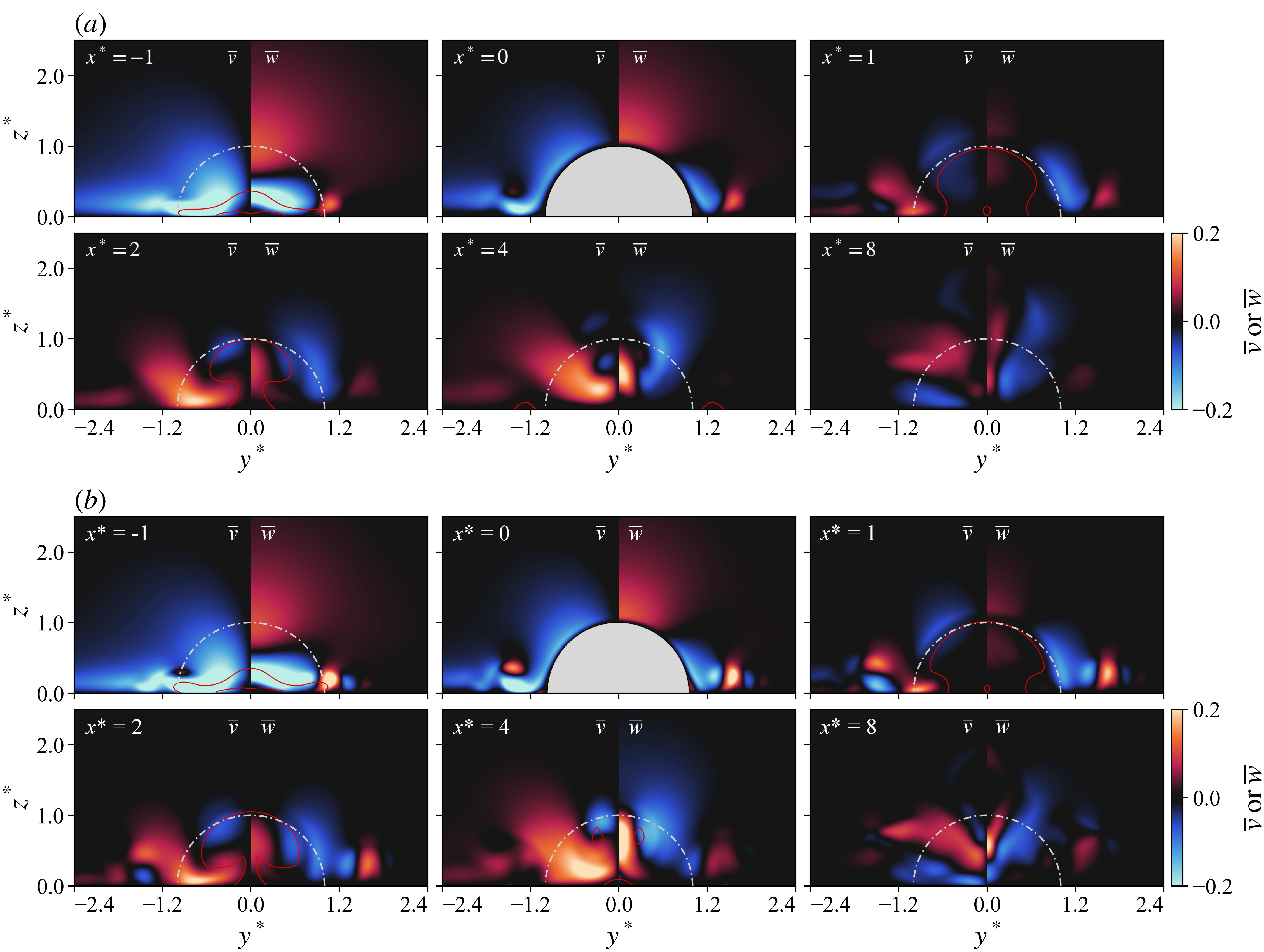}
  \caption{Mean cross-plane velocity components for (\textit{a}) $\ReR=650$ and (\textit{b}) $\ReR=1370$. Red curves mark $\overline{U}=0$. An animation of this figure including more $x^*$ positions is available as supplementary movie 2.}
  \label{fig:mean_vw_slices}
\end{figure*}

Figures~\ref{fig:mean_um_slices} and \ref{fig:mean_vw_slices} show the time-averaged velocity $\overline{\boldsymbol{U}}=(\overline{U},\overline{V},\overline{W})$ on six cross-planes that span the upstream junction, the recirculation region behind the body and the developing wake. Ahead of the hemisphere, the adverse pressure gradient imposed by the obstacle causes the approaching boundary layer to separate on the centre plane, at $x^*\approx-2.3$ for $\ReR=650$ and further upstream, at $x^*\approx-2.5$, for $\ReR=1370$. The incoming spanwise vorticity rolls up into a standing horseshoe-vortex system. At $x^*=-1$, the region of reversed flow ($\overline{U}<0$) extends over $|y^*|\lesssim1.0$ and up to $z^*\approx0.35$. It is accompanied by strong lateral deflection ($\overline{V}<0$ for $y^*<0$) and by downwash ahead of the windward face ($\overline{W}<0$), while the outer fluid passes over the crown ($\overline{W}>0$ above $z^*\approx0.6$). As the separated boundary-layer vorticity wraps around the flanks of the hemisphere ($x^*=0$), it forms the counter-rotating legs of the horseshoe vortex, centred at $(|y^*|,z^*)\approx(1.2,0.25)$. Increasing $\ReR$ from $650$ to $1370$ thins the near-wall shear layer, strengthens the lateral deflection and concentrates the legs into more compact vortex cores, flanked by a secondary circulation in the outer corner at $x^*=0$ and $1$ (figures~\ref{fig:mean_um_slices}\textit{b} and \ref{fig:mean_vw_slices}\textit{b}).

Downstream of separation from the crown and flanks ($x^*=1$ and $2$), the top and side shear layers enclose an arch-shaped recirculation region that is bounded by $\overline{U}=0$ and extends up to $z^*\approx1.0$. Near the wall, strong inward entrainment ($\overline{V}>0$ for $y^*<0$; figure~\ref{fig:mean_vw_slices}) feeds an intense upwash on the centre plane ($\overline{W}>0$). This upwash organises the cross-plane streamlines into a symmetric counter-rotating pair and, by $x^*=2$, pinches the lower part of the reversed-flow boundary into an omega-shaped neck. Raising $\ReR$ extends the laminar separation bubble and lengthens the recirculation region on the centreline from $L_r^*=3.81$ at $\ReR=650$ to $4.33$ at $\ReR=1370$ (table~\ref{tab:verification}). At $x^*=4$, the central recirculation region has therefore already closed at $\ReR=650$, leaving only shallow pockets of near-wall reversed flow at $|y^*|\approx1.3$, beneath the deflected side shear layers (figure~\ref{fig:mean_um_slices}\textit{a}). At $\ReR=1370$, by contrast, a small patch of near-wall reversed flow on $y^*=0$ and two lifted cores of reversed flow, centred at $(|y^*|,z^*)\approx(0.25,0.7)$, persist inside the counter-rotating pair (figure~\ref{fig:mean_um_slices}\textit{b}).

Downstream of the closure of the recirculation region ($x^*=8$), the cross-section of the wake is organised into a secondary circulation of four coupled vortices (figures~\ref{fig:mean_um_slices} and \ref{fig:mean_vw_slices}). An inner common-flow-up vortex pair straddling the centre plane pumps low-momentum fluid upwards into an elevated core of velocity deficit at $z^*\approx1.0$--$1.3$. An outer common-flow-down vortex system, fed by the legs of the horseshoe vortex and by the side shear layers, draws faster outer fluid downwards along the flanks ($\overline{W}<0$) and sweeps it inwards beneath the lifted core ($\overline{V}>0$ for $y^*<0$). At $\ReR=650$ viscous diffusion weakens this secondary circulation rapidly between $x^*=4$ and $8$: near $x^*=8$ the peak upwash on the centre plane has decayed to $0.11\,U_\infty$, and the profile $\overline{U}(z^*)$ remains monotonic. At $\ReR=1370$ the inner counter-rotating pair remains much more compact and energetic, and the peak central upwash doubles to $0.20\,U_\infty$. Together with the stronger lateral inflow near the wall, this upwash lifts the velocity-deficit core away from the wall and wedges higher-momentum fluid beneath it (figure~\ref{fig:mean_um_slices}\textit{b}, $x^*=8$). The result is a local velocity maximum in the lower wake and a layer of negative vertical shear, $\partial_z\overline{U}<0$, whose role in the energy budget is quantified in \S\ref{sec:mechanism-extension}.

\subsection{Instantaneous flow structures and forces}
\label{sec:instforces}

\begin{figure*}
  \centering
  \includegraphics[width=\textwidth]{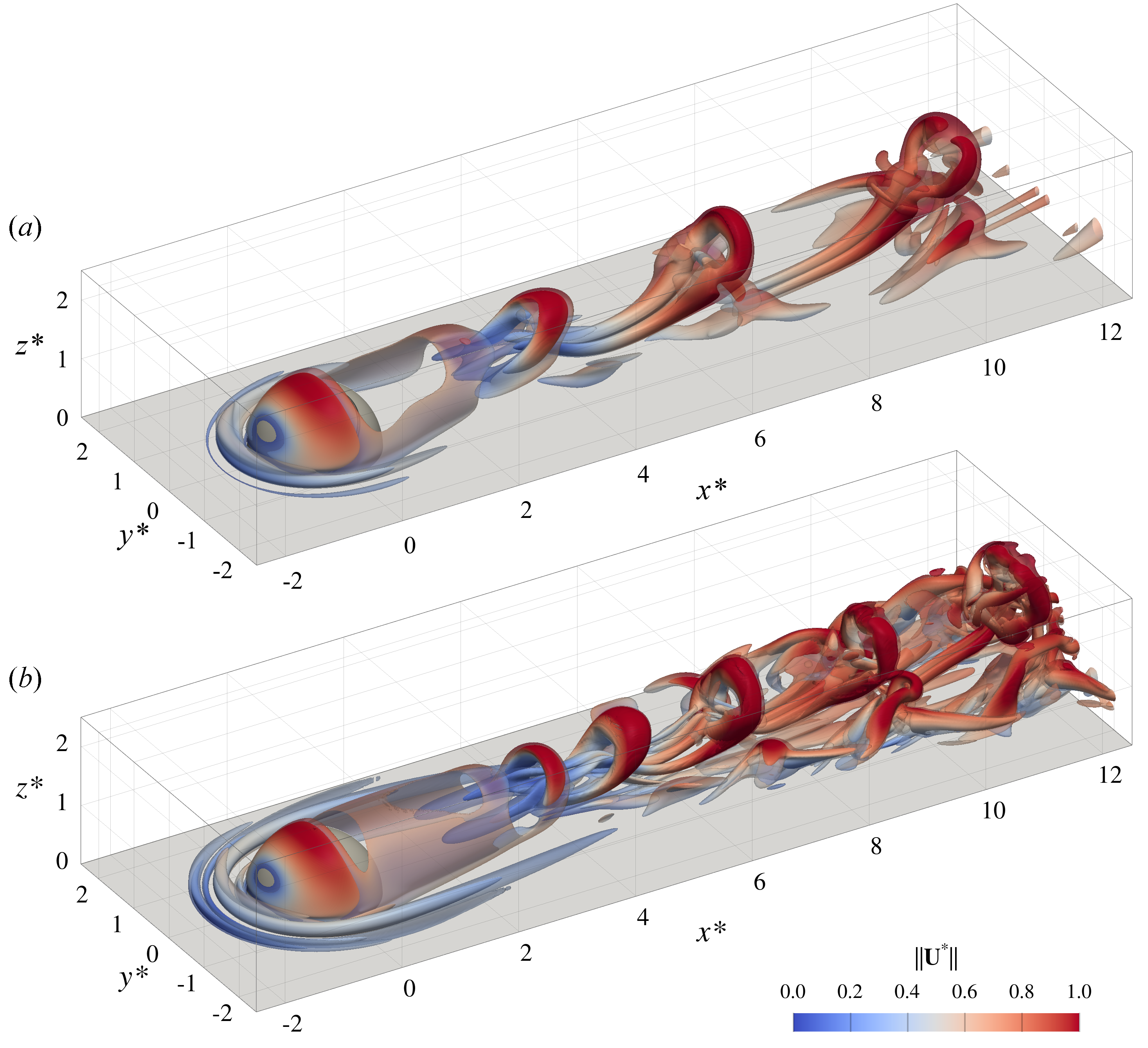}
  \caption{Instantaneous vortical structures for (\textit{a}) $\ReR=650$ and (\textit{b}) $\ReR=1370$. Isosurfaces show $Q^*=1$ (opaque) and $Q^*=0.2$ (translucent). An animation of this figure is available as supplementary movie 3.}
  \label{fig:qcriterion}
\end{figure*}

Instantaneous vortical structures, visualised by isosurfaces of the $Q$-criterion \citep{HuntWrayMoin1988} at $Q^*=QR^2/U_\infty^2=1$ and $0.2$ and coloured by the velocity magnitude $\|\boldsymbol{U}^*\|$, reveal the change in vortex topology that underlies these changes in the mean flow (figure~\ref{fig:qcriterion}). Ahead of the hemisphere, the standing horseshoe vortex wraps smoothly around the windward junction at $\ReR=650$ (\textit{a}); at $\ReR=1370$ it becomes a nested system of several vortices with sharper and longer trailing legs (\textit{b}). Behind the body at $\ReR=650$, the separated shear layer remains smooth over the recirculation region and rolls up at $x^*\approx3$--$4$ into a single, mirror-symmetric row of primary hairpin vortices. Their streamwise spacing, roughly $3.5$--$4R$, is consistent with the convection of structures shed at $\StR\approx0.21$. Each hairpin head rises progressively into the faster outer flow ($z^*\approx1.1$--$1.7$) and stretches its counter-rotating quasi-streamwise legs along the wake core, while inducing only weak secondary structures near the wall beyond $x^*\approx8$. At $\ReR=1370$, the roll-up produces a denser, higher-frequency train of primary hairpins, spaced by approximately $2.0$--$2.5R$, with sharper heads and stronger legs. From $x^*\approx5$--$6$ onwards, the upwash and lateral shear induced by the stronger legs interact with the flanking shear layers and generate secondary side hairpins on both sides of the central train. These form braided packets of several vortices over $8\leq x^*\leq12$, while the flow remains symmetric about $y^*=0$.

The integrated forces reflect both the thinning of the boundary layer on the body and the change in wake dynamics. Increasing $\ReR$ from $650$ to $1370$ reduces the mean drag coefficient from $\overline{C}_D=0.314$ to $0.289$ but raises the mean lift coefficient from $\overline{C}_L=0.215$ to $0.231$. The decomposition of drag into pressure and viscous contributions explains these opposite trends. The pressure drag remains nearly constant, $\overline{C}_{D,p}\approx0.24$, and its share of the total rises from $76\,\%$ to $83\,\%$, because the stronger base suction on the leeward side offsets a slightly lower stagnation pressure on the windward side. The viscous drag, in contrast, falls by $36\,\%$ as the boundary layer over the hemisphere thins. The lift is almost entirely due to pressure (more than $97\,\%$ at both Reynolds numbers) and increases with $\ReR$ as the faster flow over the crown lowers the pressure on the upper surface. In both cases the side-force coefficient fluctuates about zero without coherent lateral shedding and remains within $O(10^{-5})$ over the long window at $\ReR=1370$, showing that the centre-plane symmetry is preserved.

\begin{figure*}
  \centering
  \begin{minipage}{\textwidth}
    \raggedright
    \hspace*{4.0mm}{\normalfont\footnotesize (\textit{a})}\\[0.3mm]
    \centering
    \includegraphics[width=0.962\textwidth]{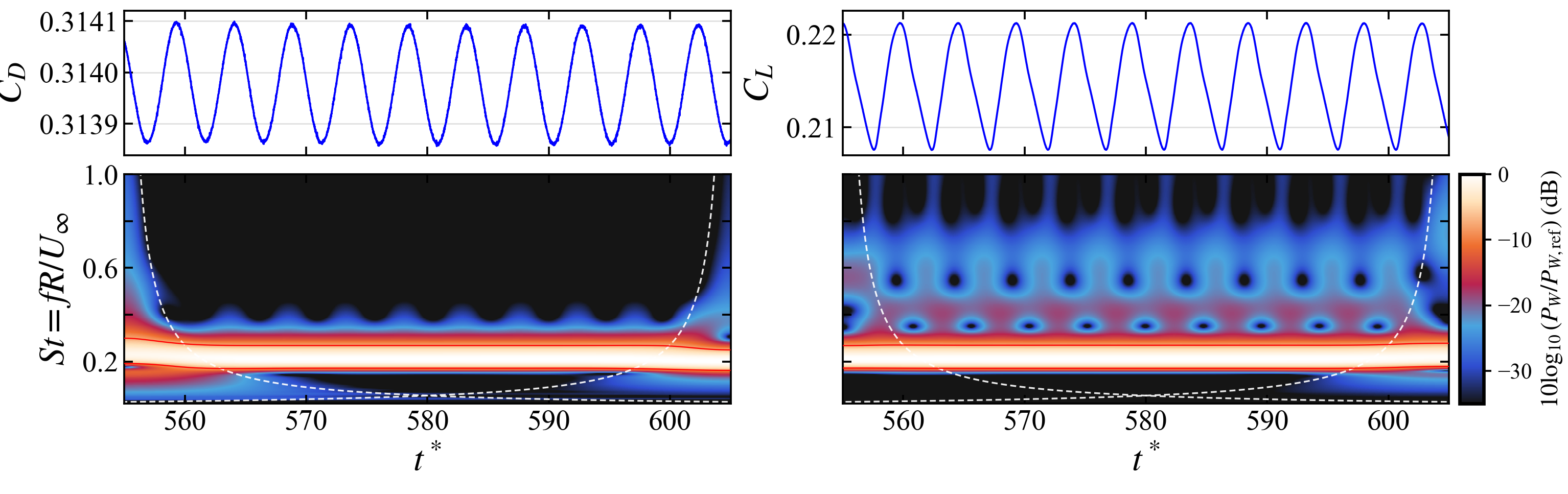}
  \end{minipage}
  
  \begin{minipage}{\textwidth}
    \raggedright
    \hspace*{4.0mm}{\normalfont\footnotesize (\textit{b})}\\[0.3mm]
    \centering
    \includegraphics[width=0.962\textwidth]{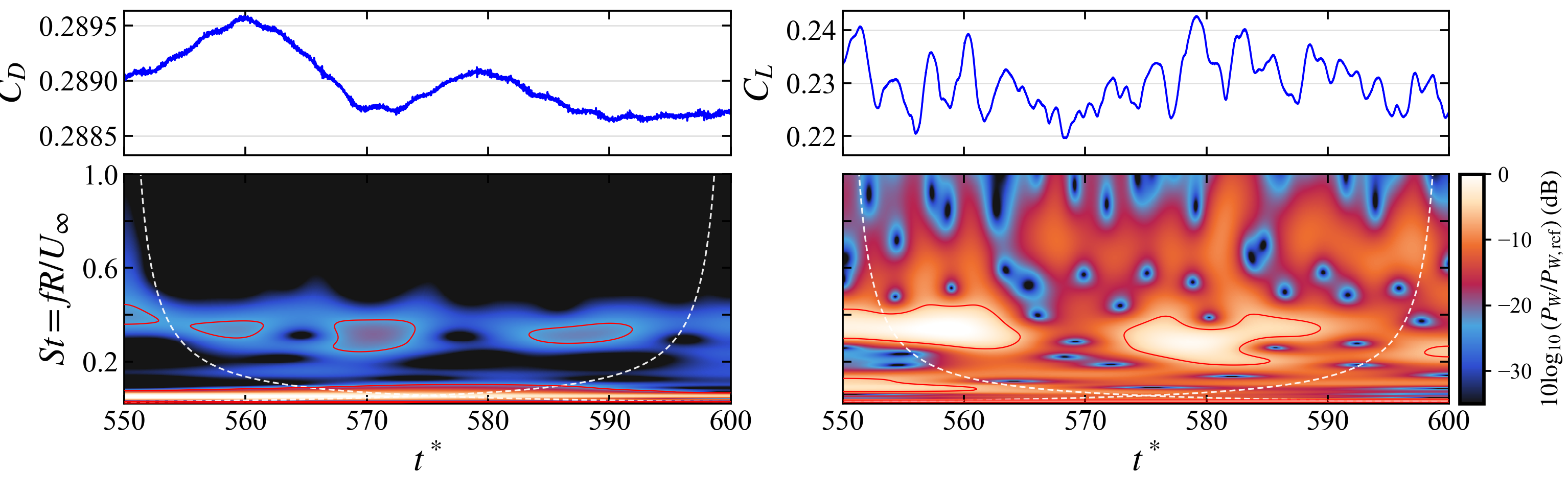}
  \end{minipage}
  
  \begin{minipage}{\textwidth}
    \raggedright
    \hspace*{4.0mm}{\normalfont\footnotesize (\textit{c})}\\[0.3mm]
    \centering
    \includegraphics[width=0.962\textwidth]{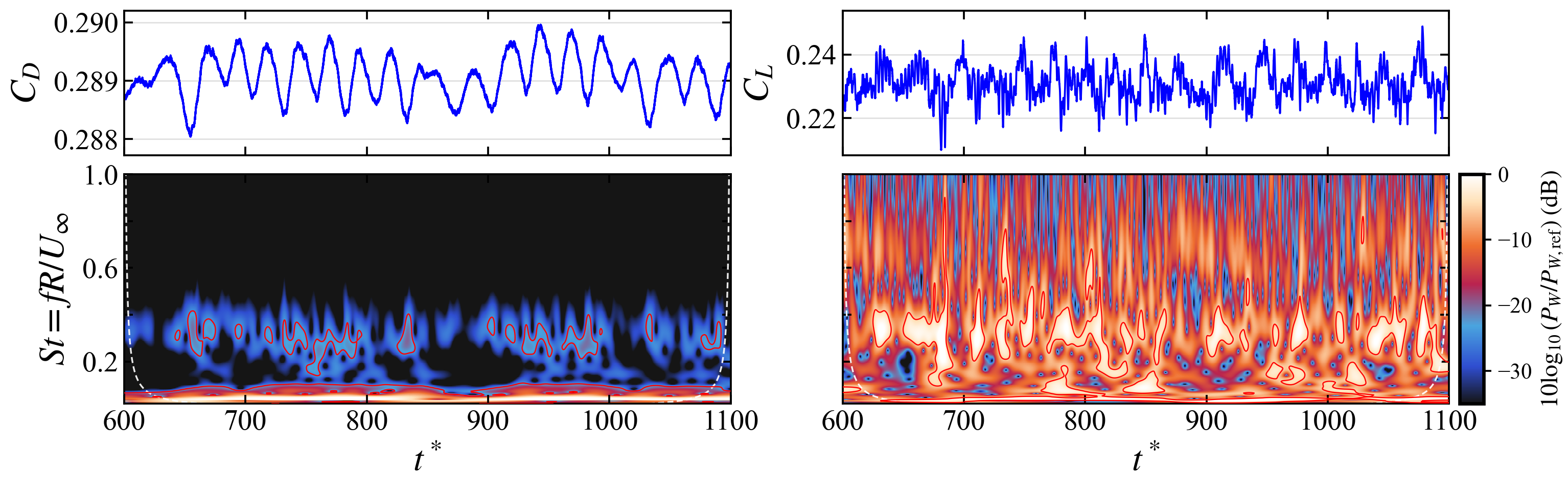}
  \end{minipage}
  \caption{Force histories and Morlet wavelet power spectra for (\textit{a}) $\ReR=650$, and $\ReR=1370$ over the (\textit{b}) short and (\textit{c}) long windows. In each scalogram, $P_{W,\text{ref}}$ is the 99.7th percentile, red contours mark the 90th percentile, and white dashed curves the cone of influence.}
  \label{fig:mean_speed_slices}
\end{figure*}

The force histories and Morlet wavelet scalograms in figure~\ref{fig:mean_speed_slices} show the change from periodic shedding to shedding with a quasi-periodic low-frequency modulation. At $\ReR=650$ (\textit{a}), $C_L$ oscillates almost sinusoidally, with an r.m.s.\ amplitude more than 50 times that of $C_D$, and its wavelet power is concentrated along a single horizontal ridge at $\StR\approx0.21$: the symmetric roll-up of hairpins over the crown modulates the vertical pressure load far more than the drag. At $\ReR=1370$ the single ridge is replaced by two distinct time scales. Over the short window, $550\leq t^*\leq600$ (\textit{b}), $C_L$ shows strongly modulated bursts across the shedding band $0.25\leq\StR<0.45$, with a peak at $\StR\approx0.32$, while $C_D$ varies smoothly over roughly $20$--$25$ time units. Over the long window, $600\leq t^*\leq1100$ (\textit{c}), this slow variation appears as roughly 20 quasi-periodic cycles of $C_D$, which follow a continuous wavelet ridge at $\StR=0.04$. Meanwhile, $C_L$ contains both intermittent shedding bursts across $0.25\leq\StR<0.45$ and their slow amplitude modulation at $\StR\approx0.04$. The fast fluctuations of the vertical load are thus driven by the roll-up of hairpins over the crown, whereas the slow breathing of the separated wake and of the recirculation region modulates the base suction and the drag at $\StR\approx0.04$.

% === Inlined from sections/stability.tex ===
\subsection{Global linear stability of the steady flow}
\label{sec:stability}

Having documented the transition from symmetric, single-frequency shedding at $\ReR=650$ to a broadened shedding band with slow modulation at $\ReR=1370$, we next ask which oscillations the steady flow supports before saturation, and how their frequencies, symmetries and linear energy sources anticipate the observed wake dynamics. At each Reynolds number we compute a steady solution of \eqref{eq:nse} and the leading eigenvalues of the Navier--Stokes operator linearised about it, following the global approach used for roughness-element wakes \citep{Theofilis2011,LoiseauEtAl2014,CitroEtAl2015,MaMahesh2022}.

Let $\boldsymbol{U}_b(\boldsymbol{x})$ denote the steady base velocity. A perturbation $\operatorname{Re}[(\hat{\boldsymbol{u}},\hat p)\exp(\lambda t)]$ with $\lambda=\sigma+\mathrm{i}\omega$ satisfies
\begin{equation}
  \lambda\hat{\boldsymbol{u}}
  +(\boldsymbol{U}_b\cdot\nabla)\hat{\boldsymbol{u}}
  +(\hat{\boldsymbol{u}}\cdot\nabla)\boldsymbol{U}_b
  =-\nabla\hat p+\frac{1}{\ReR}\nabla^2\hat{\boldsymbol{u}},
  \qquad
  \nabla\cdot\hat{\boldsymbol{u}}=0,
  \label{eq:stability-eigenproblem}
\end{equation}
with the homogeneous counterparts of the DNS boundary conditions. Here $\sigma$ is the growth rate and $\StR=\omega/(2\pi)$ the frequency, with $\sigma$ and $\omega$ in units of $U_\infty/R$. The base flows are computed by Newton--Krylov iteration on the DNS mesh at $N=7$, and the eigenvalues are obtained as Ritz values of the linearised map over a time $T$, each with a residual $\rho$. Appendix~\ref{app:stability-method} describes the procedure and its verification. Both base flows are steady to within a relative drift of $5\times10^{-5}$ per time unit.

\subsubsection{Single unstable mode at $\ReR=650$}

\begin{figure}
  \centering
  \includegraphics[width=372.05bp]{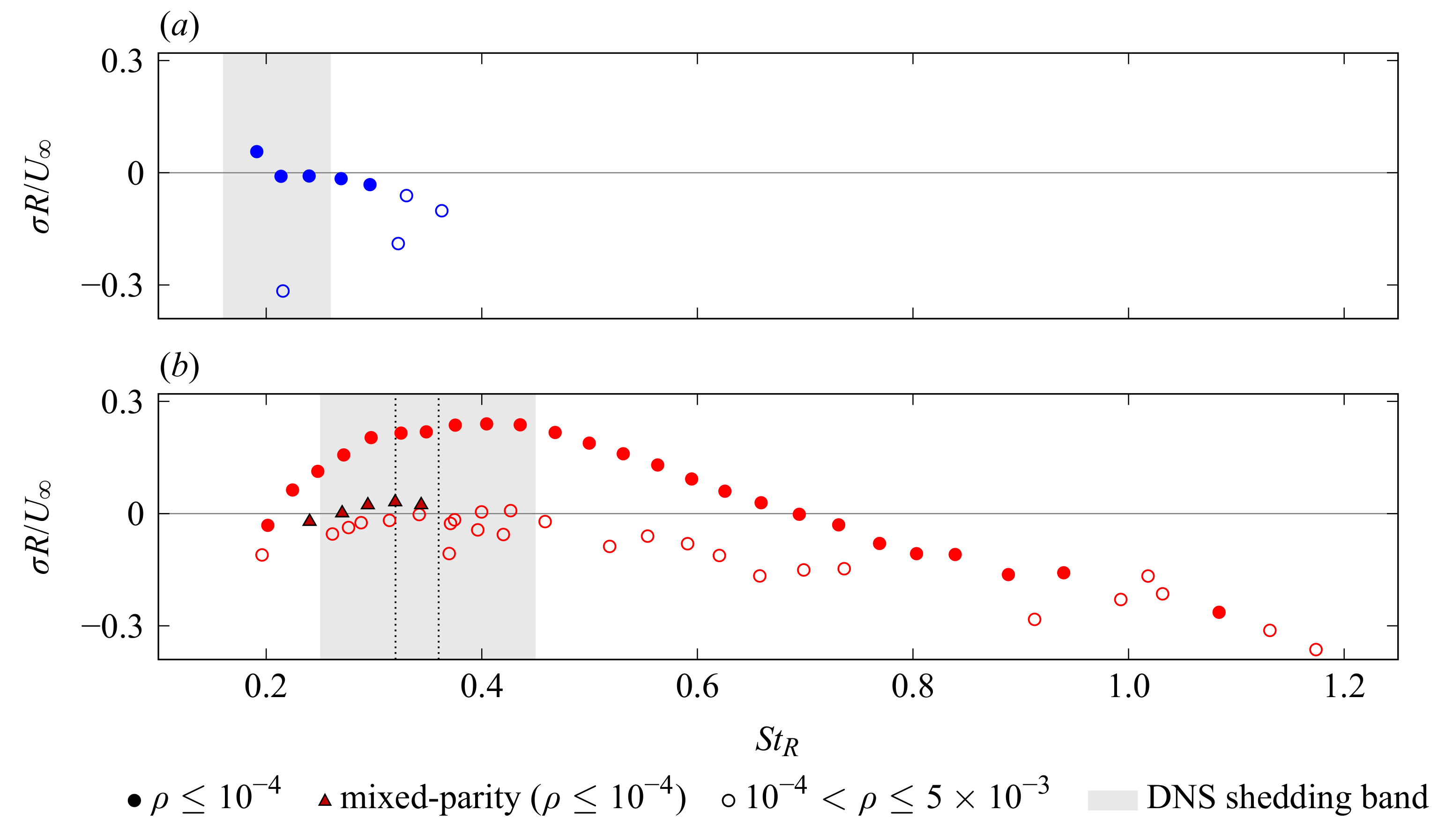}
  \caption{Leading eigenvalues of the steady base flow on the DNS mesh for (\textit{a}) $\ReR=650$ and (\textit{b}) $\ReR=1370$. Dotted lines in (\textit{b}) mark the two leading saturated shedding frequencies, $\StR=0.32$ and $0.36$.}
  \label{fig:stability-spectrum}
\end{figure}

At $\ReR=650$ one complex-conjugate pair is unstable (figure~\ref{fig:stability-spectrum}\textit{a}), with
\begin{equation}
  \sigma=0.0565,\qquad \StR=0.191 .
  \label{eq:stability-eigenvalue-650}
\end{equation}
Its amplitude grows by a factor $\mathrm{e}$ in $17.7R/U_\infty$, or 3.4 periods. The remaining leading eigenvalues are damped, with the nearest neighbouring eigenvalues lying just below the neutral axis at $-0.032\leq\sigma\leq-0.009$. The steady flow at $\ReR=650$ is therefore weakly supercritical, with only a single mode crossing into the unstable half-plane. Since the critical Reynolds number of a wall-mounted roughness element depends strongly on the submergence ratio $\delta_{99}/R$ \citep{CitroEtAl2015,MaMahesh2022}, the small growth rate shows that, for $\delta_{99}/R=1.165$, $\ReR=650$ lies close to the threshold of the primary global instability. The unstable frequency is $9\,\%$ below the saturated shedding frequency, $\StR\approx0.21$ (\S\ref{sec:instforces}). Such an increase in frequency upon saturation is the usual consequence of mean-flow distortion \citep{Barkley2006,SippLebedev2007}.

\begin{figure}
  \centering
  \includegraphics[width=\textwidth]{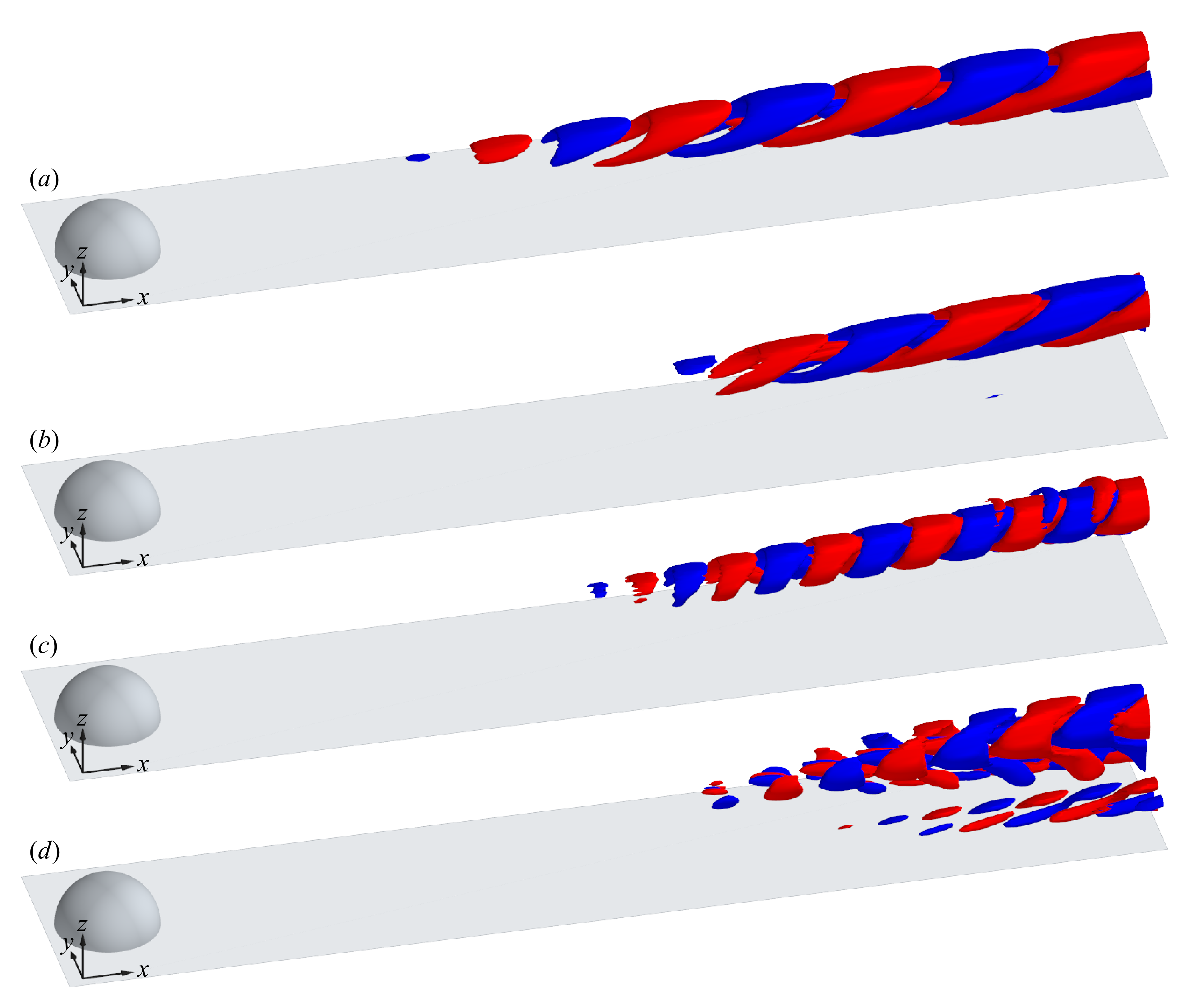}
  \caption{Unstable global modes: (\textit{a}) $\ReR=650$, $\StR=0.191$ ($\sigma=0.057$); primary varicose modes at $\ReR=1370$, (\textit{b}) $\StR=0.224$ ($\sigma=0.063$) and (\textit{c}) $\StR=0.404$ ($\sigma=0.240$); and (\textit{d}) secondary mixed-parity mode at $\ReR=1370$, $\StR=0.344$ ($\sigma=0.023$). Red and blue isosurfaces show $\operatorname{Re}(\hat u)=\pm0.15$ for unit modal energy $E=\tfrac12\int|\hat{\boldsymbol{u}}|^2\,\mathrm{d}V$, with the phase chosen so that the peak of $\hat u$ is real and positive.}
  \label{fig:stability-modes}
\end{figure}

The eigenvector is a wave train carried by the elevated wake (figure~\ref{fig:stability-modes}\textit{a}). Because perturbations are amplified as they are advected along the lifted shear layers, and no nonlinear saturation limits this growth, the direct global mode grows downstream towards the outlet. This is a standard consequence of the non-normality of open-flow eigenmodes, and it concentrates the isosurfaces of the unit-energy mode in the middle and far wake. The lobes of streamwise velocity appear simultaneously on both sides of the centre plane. With $\mathcal{R}$ denoting reflection in $y^*=0$, the antisymmetric part $(\hat{\boldsymbol{u}}-\mathcal{R}\hat{\boldsymbol{u}})/2$ carries a fraction $3.3\times10^{-10}$ of the modal kinetic energy. The instability is thus varicose, as found for hemispherical roughness by \citet{CitroEtAl2015}, and has the symmetry of the main hairpin shedding: $\hat u$ and $\hat w$ are even in $y^*$ and $\hat v$ is odd.

\subsubsection{Energy sources of the mode}

Taking the inner product of \eqref{eq:stability-eigenproblem} with $\hat{\boldsymbol{u}}$ gives $2\sigma E=P-D-F$, where $D$ is the viscous dissipation, $F$ the flux through the boundaries and
\begin{equation}
  P=\sum_{i,j}P_{ij},\qquad
  P_{ij}=\int_\Omega p_{ij}\,\mathrm{d}V,\qquad
  p_{ij}=-\operatorname{Re}(\hat u_i^*\hat u_j)\,\partial_jU_{b,i}
  \label{eq:stability-production}
\end{equation}
is the production by the base shear. The budget reproduces the eigenvalue growth rate to within $10^{-5}$ (Appendix~\ref{app:stability-method}). Production contributes $P/(2E)=0.213$, of which dissipation removes $0.092$ and advection through the outlet $0.065$.

\begin{figure}
  \centering
  \includegraphics[width=\textwidth]{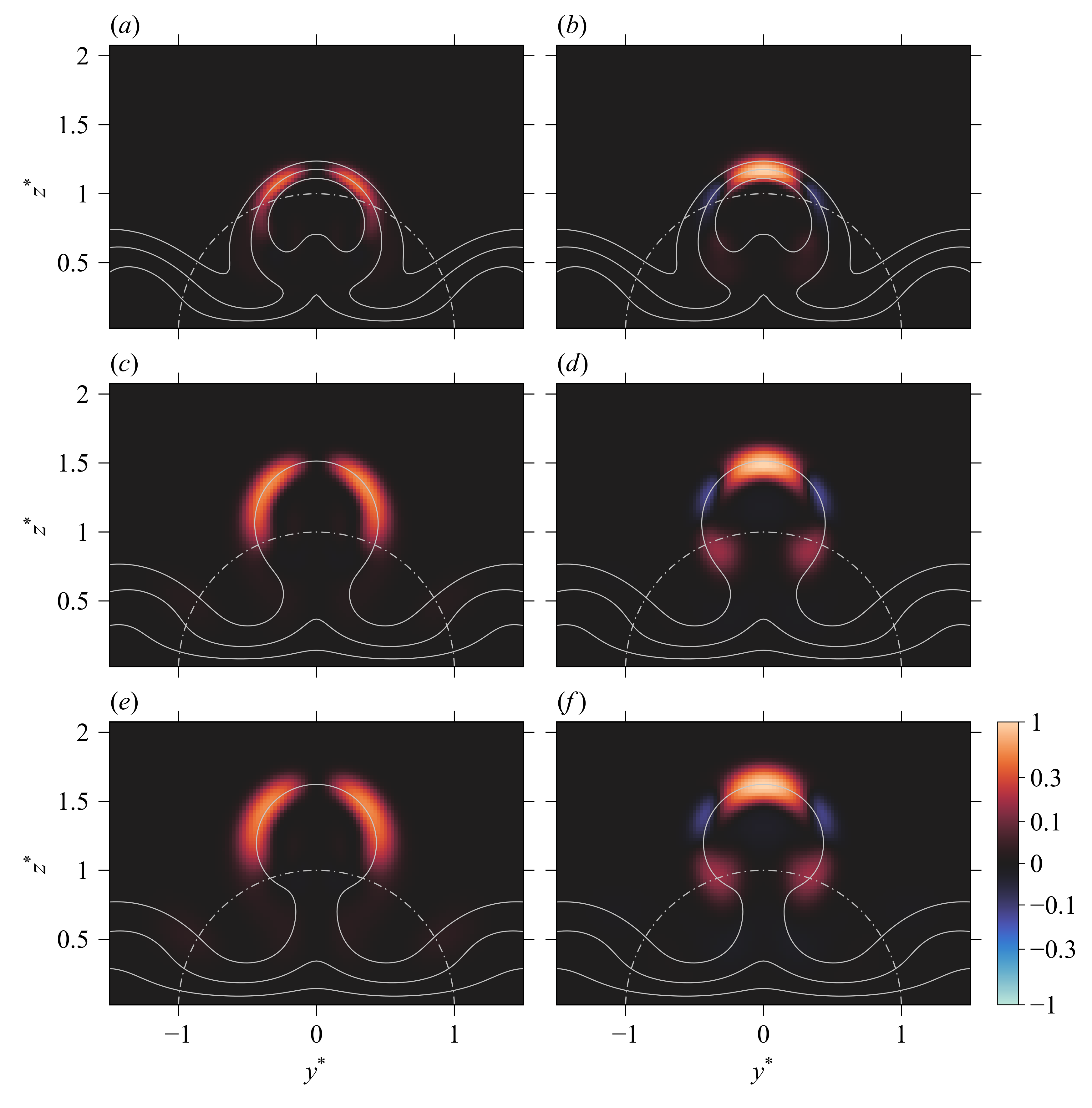}
  \caption{Modal production density at $\ReR=650$: (\textit{a},\textit{b}) $x^*=5$, (\textit{c},\textit{d}) $x^*=12$ and (\textit{e},\textit{f}) $x^*=16$, showing $p_{xy}/(EA_x)$ in the left column and $p_{xz}/(EA_x)$ in the right column. Each row is normalised by $A_x=\max|p_{xj}|/E=0.0095$, $0.162$ and $0.213$ from top to bottom on an inverse-hyperbolic-sine scale, and solid curves mark $U_b/U_\infty=0$, $0.25$, $0.5$ and $0.75$. An animation of this figure including more $x^*$ positions is available as supplementary movie 4.}
  \label{fig:stability-production}
\end{figure}

Two terms account for $93\,\%$ of the production: the lateral shear $\partial_yU_b$, acting on $-\operatorname{Re}(\hat u^*\hat v)$, contributes $P_{xy}/P=53\,\%$, and the wall-normal shear $\partial_zU_b$, acting on $-\operatorname{Re}(\hat u^*\hat w)$, contributes $P_{xz}/P=40\,\%$. They occupy different parts of the wake (figure~\ref{fig:stability-production}): the lateral term is concentrated on the two shoulders of the lifted low-speed region and the wall-normal term on its crown, with their maxima rising from $z^*\approx1.1$--$1.2$ at $x^*=5$ to $z^*\approx1.5$--$1.6$ at $x^*=16$. On the two shoulders $\partial_yU_b$ and $\hat v$ both change sign, so the lateral stress extracts energy on both sides at once.

The crown maximum corresponds to the upper shear source of the saturated wake (\S\ref{sec:mechanism-extension}). By contrast, modal production in the lower central upwash ($z^*\approx0.6$) is negligible: at both Reynolds numbers the global modes carry their energy and Reynolds stress in the elevated wake core ($z^*\approx1.0$--$1.5$), so any lower-centre source in the saturated wake must be activated by nonlinear saturation. The three-dimensional budget also reveals what a centre-plane diagnostic cannot: when integrated over the full domain, more than half of the modal production comes from the lateral shear away from the centre plane.

Shear production feeds the streamwise component almost exclusively ($\sum_jP_{xj}/P=98\,\%$), yet $\hat u$, $\hat v$ and $\hat w$ contain $75\,\%$, $11\,\%$ and $14\,\%$ of the modal energy. The difference is due to the pressure. The pressure--strain terms $\Pi_i=\int_\Omega\operatorname{Re}(\hat p\,\partial_i\hat u_i^*)\,\mathrm{d}V$ (no summation) remove energy from $\hat u$ and transfer $39\,\%$ of it to $\hat v$ and $61\,\%$ to $\hat w$. The wall-normal motion that carries streamwise momentum across the crown shear is therefore sustained by pressure rather than by direct production.

\subsubsection{Branch of unstable modes at $\ReR=1370$}

At $\ReR=1370$ the instability is no longer confined to a single mode (figure~\ref{fig:stability-spectrum}\textit{b}). The Krylov--Schur calculation on the DNS mesh resolves a broad primary varicose branch spanning $0.224\leq\StR\leq0.659$ together with a weaker secondary family below it (table~\ref{tab:stability-branch}). Along the primary branch the growth rate rises smoothly to a broad plateau across the upper part of the shedding band, with maxima at
\begin{equation}
  (\sigma,\,\StR)=(0.237,\,0.375),\quad(0.240,\,0.404)\quad\text{and}\quad(0.237,\,0.436),
  \label{eq:stability-eigenvalue-1370}
\end{equation}
more than four times the growth rate at $\ReR=650$, and becomes negative again just above $\StR=0.66$. Seven unstable modes lie within the shedding band of the DNS, $0.25\leq\StR<0.45$. The varicose branch that lay just below the neutral axis at $\ReR=650$ thus crosses well into the unstable half-plane at $\ReR=1370$, replacing the single-frequency selection at $\ReR=650$ with a broadband varicose instability spanning the observed shedding frequencies.

\begin{figure}
  \centering
  \includegraphics[width=374.49bp]{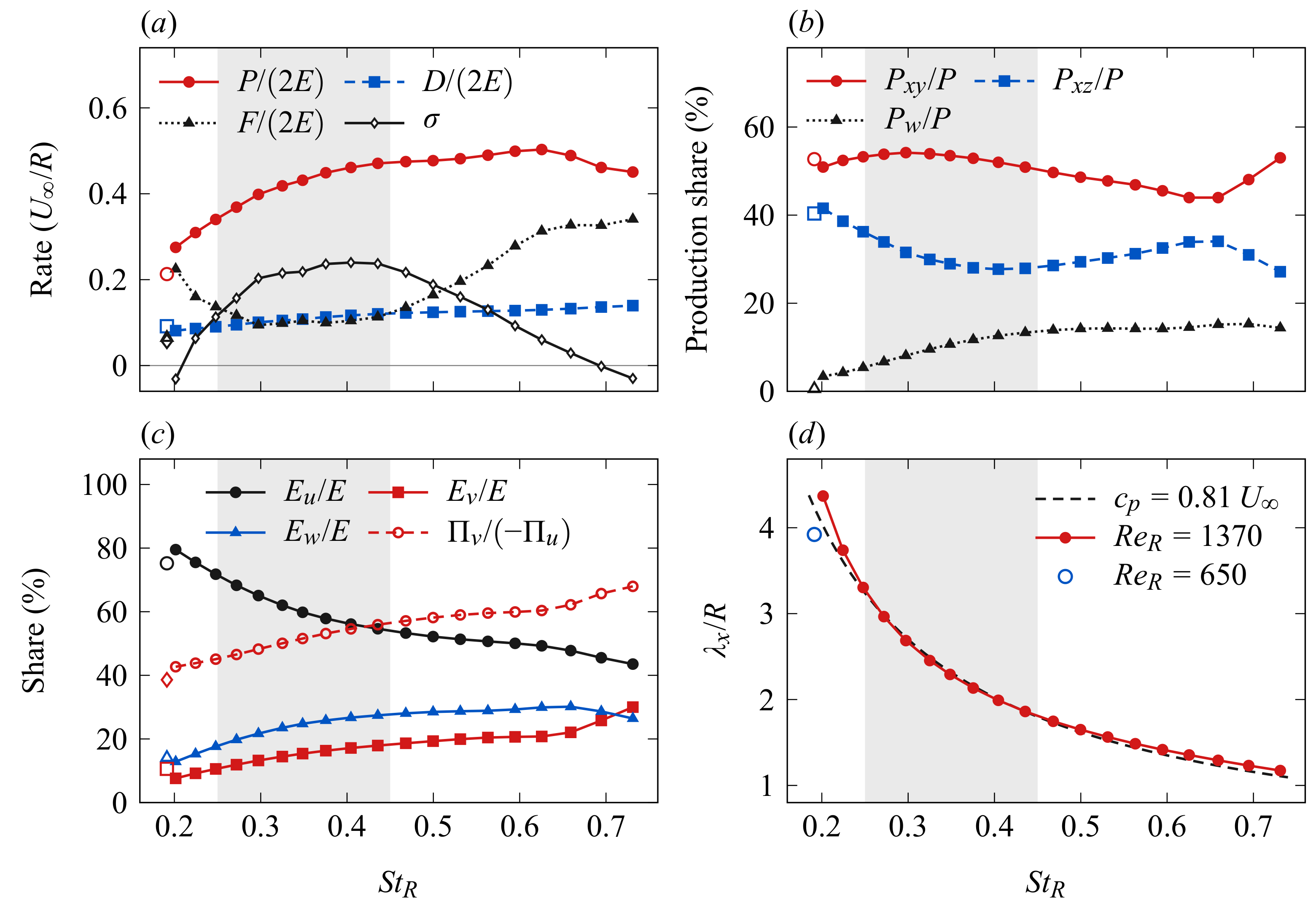}
  \caption{Modal energy budgets and streamwise dispersion along the primary varicose branch at $\ReR=1370$: (\textit{a}) budget rates and growth rate, (\textit{b}) shear-production shares, (\textit{c}) component energy and pressure--strain shares and (\textit{d}) wake-core wavelength over $8\leq x^*\leq19$. Open symbols at $\StR=0.191$ in (\textit{a})--(\textit{c}) show the unstable $\ReR=650$ mode, and shading marks the $\ReR=1370$ DNS shedding band.}
  \label{fig:stability-budget-1370}
\end{figure}

Every member of the primary branch is purely varicose (antisymmetric energy fraction below $5\times10^{-9}$), matching the symmetry of the primary hairpin shedding. Along the branch, the eigenvector remains an elevated wave train. Its streamwise wavelength in the wake core, evaluated over $8\leq x^*\leq19$ from the energy-weighted phase gradient $-\operatorname{Im}(\hat{\boldsymbol{u}}^*\cdot\partial_x\hat{\boldsymbol{u}})/|\hat{\boldsymbol{u}}|^2$, decreases monotonically by nearly a factor of three, from $\lambda_x/R=3.74$ at $\StR=0.224$ through $1.99$ at $\StR=0.404$ to $1.29$ at $\StR=0.659$ (figures~\ref{fig:stability-modes}\textit{b},\textit{c} and \ref{fig:stability-budget-1370}\textit{d}). The phase speed in the wake core, in contrast, remains nearly constant at $c_p=0.80$--$0.85\,U_\infty$, compared with $0.75\,U_\infty$ (and $\lambda_x/R=3.92$) at $\ReR=650$. As at $\ReR=650$, the spatial growth of the modes concentrates the unit-energy isosurfaces in the middle and far wake, increasingly towards the outlet as the frequency increases.

Below the primary arch, four further unstable pairs appear over $0.27\leq\StR\leq0.34$, together with two marginal modes at $\StR\approx0.40$--$0.43$. Their growth rates reach at most $\sigma=0.031$ (at $\StR=0.320$), roughly one-eighth of the varicose maximum. Unlike the primary branch, these modes are predominantly antisymmetric: for $\StR=0.344$, $73\,\%$ of the energy is odd in the full domain, with strong spanwise motion on the centre plane ($|\hat v(y^*=0)|/|\hat v|_{\max}\approx0.9$) and staggered lobes on the flanks accompanied by side streaks near the wall (figure~\ref{fig:stability-modes}\textit{d}). The base flow itself is reflection-symmetric to round-off (Appendix~\ref{app:stability-method}), and the odd projection $(\hat{\boldsymbol{u}}-\mathcal{R}\hat{\boldsymbol{u}})/2$ of the leading secondary mode ($\StR=0.320$, $64\,\%$ odd energy), propagated directly with the linearised map, reproduces its eigenvalue to five significant figures. The secondary family therefore contains genuine unstable antisymmetric (sinuous) global modes of the symmetric base flow. Because the eigensolver imposes no reflection symmetry, their near-degeneracy with closely spaced lower-growth even modes produces the mixed global parity of the computed eigenvectors. The eightfold larger growth rate of the varicose branch ensures that symmetric hairpin shedding dominates transition from the steady state, consistent with the symmetric hairpin wake maintained in the disturbance-free DNS, whereas inflow asymmetry or free-stream disturbances in experiments \citep{TuEtAl2023,LiuZhuWang2025} can still excite asymmetric wake oscillations.

Reynolds--Orr energy budgets evaluated independently over the full domain close to within $10^{-3}$ for all 20 unstable modes whose eigenvectors were saved (table~\ref{tab:stability-branch}). Along the primary branch (figure~\ref{fig:stability-budget-1370}\textit{a}), shear production increases steadily from $P/(2E)=0.31$ at the low-frequency end to $0.46$ at the dominant mode and $0.50$ near the high-frequency end, while viscous dissipation increases only slightly ($0.09$--$0.13$). Because convective amplification concentrates modal energy progressively further downstream at higher frequencies, the advective flux leaving the domain, $F/(2E)$, rises from about $0.10$ across the plateau to $0.33$ at $\StR=0.659$, balancing the rising shear production and limiting the high-frequency growth rate.

\begin{figure}
  \centering
  \includegraphics[width=372.04bp]{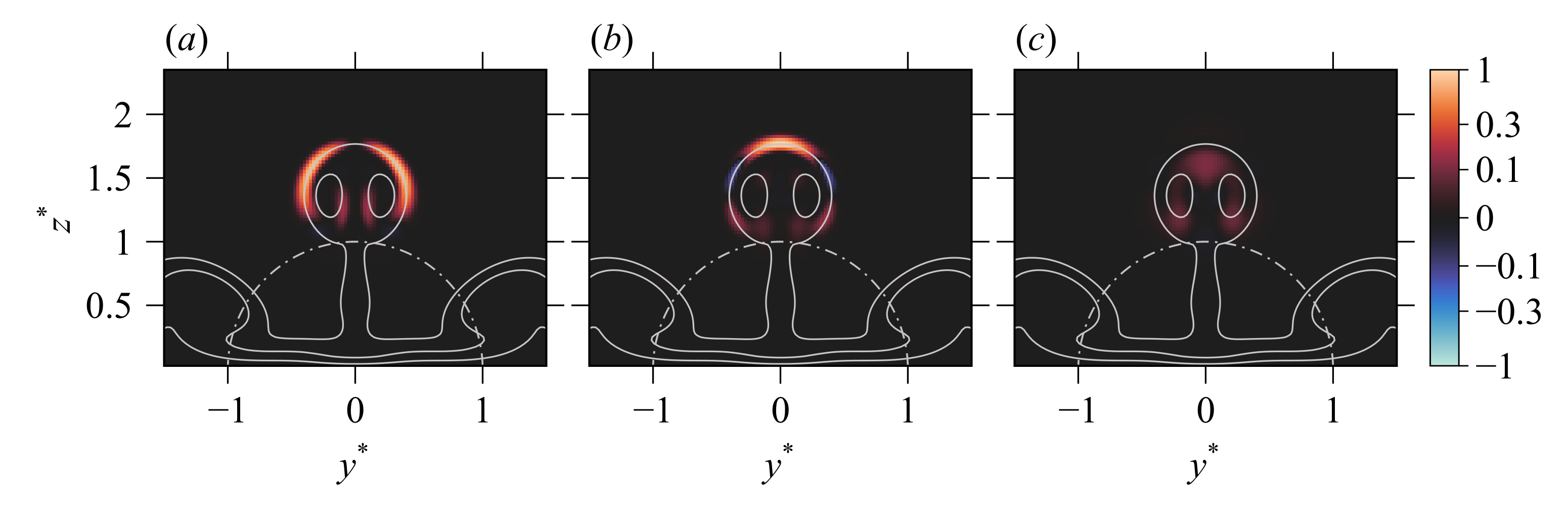}
  \caption{Production density of the dominant varicose mode at $\ReR=1370$ ($\StR=0.404$, $\sigma=0.240$) and $x^*=12$: (\textit{a}) $p_{xy}/(EA_{12})$, (\textit{b}) $p_{xz}/(EA_{12})$ and (\textit{c}) $(p_{zy}+p_{zz})/(EA_{12})$. Fields are normalised by $A_{12}=0.190$ on an inverse-hyperbolic-sine scale, and solid curves mark $U_b/U_\infty=0.25$, $0.5$ and $0.75$.}
  \label{fig:stability-production-1370}
\end{figure}

At the low-frequency end of the branch ($\StR=0.224$), the energy budget closely resembles that at $\ReR=650$: shoulder and crown shear provide more than $90\,\%$ of the production, the streamwise motion holds three-quarters of the energy, and pressure--strain work feeds $\hat w$ more strongly than $\hat v$ (figure~\ref{fig:stability-budget-1370}\textit{b},\textit{c}). Towards the dominant mode ($\StR=0.404$) and higher frequencies, the cross-stream components become much more important. Lateral shear on the shoulders remains the main source ($P_{xy}/P=52\,\%$) and wall-normal shear on the crown contributes $28\,\%$, while the direct production of wall-normal velocity, $P_w=\sum_j P_{zj}$, rises from less than $1\,\%$ at $\ReR=650$ to $13\,\%$ at the dominant mode ($15\,\%$ at $\StR=0.659$). At $x^*=12$ (figure~\ref{fig:stability-production-1370}), $p_{xy}$ and $p_{xz}$ still peak on the shoulders and crown of the elevated wake, whereas $p_{zy}+p_{zz}$ acts inside the lifted wake core, where the stronger steady upwash produces lateral gradients of the upwash and vertical compression.

Along the branch, the share of streamwise kinetic energy falls from $76\,\%$ at the low-frequency end to $56\,\%$ at the dominant mode and to less than half at the high-frequency end, so that a substantial part of the energy resides in the cross-stream fluctuations (figure~\ref{fig:stability-budget-1370}\textit{c}). The pressure--strain redistribution reverses: it favours the wall-normal component at $\ReR=650$ but the spanwise component above $\StR\approx0.33$, returning $55\,\%$ of the energy extracted from $\hat u$ to $\hat v$ at the dominant mode. In the predominantly antisymmetric secondary modes, lateral shear provides nearly $60\,\%$ of the production, and pressure--strain work transfers more than $70\,\%$ of the energy lost by $\hat u$ directly to $\hat v$.

Because the direct global modes grow spatially downstream, the full-domain shares above are weighted towards the middle and far wake. Locally normalised production shares partitioned along the wake separate near-wake generation from downstream amplification: in the near wake ($1\leq x^*<4$), wall-normal shear on the crown dominates over lateral shoulder shear ($P_{xz}/P=55\,\%$ versus $P_{xy}/P=40\,\%$ at $\ReR=650$, and $62\,\%$ versus $24\,\%$ for the dominant mode at $\ReR=1370$), whereas beyond $x^*\approx4$--$5$ lateral shear on the shoulders overtakes crown shear and dominates the convective amplification downstream.

The appearance of low-frequency modulation at $\ReR=1370$, absent at $\ReR=650$, coincides with the transition from a single weakly unstable mode to a broadband instability involving many modes with strong cross-stream components. How these linear instabilities saturate into coherent wake modes and transfer energy across frequencies is examined next using time-domain SPOD and TOD.

% === End of sections/stability.tex ===

\subsection{Energetic modes and triadic energy transfer}
\label{sec:modes}

\subsubsection{Time-domain SPOD modes}

While global stability of the steady flow accounts for the transition from a single varicose mode at $\ReR=650$ to a broad unstable branch at $\ReR=1370$, linear theory cannot describe how finite-amplitude saturation organises the wake modes, excites the slow modulation seen in the force spectra, or transfers energy between frequencies. We therefore apply time-domain SPOD \citep{SieberEtAl2016SPOD} to isolate compact, time-evolving mode pairs of the velocity field, and then apply TOD to trace the nonlinear convective pathways linking the stationary shear, the shedding band and its harmonics. Using the fluctuating velocity $\boldsymbol{u}'=(u',v',w')$ with the spatial inner product $\langle\cdot,\cdot\rangle_W$ defined by the native GLL quadrature weights normalised by the stored-subdomain volume, the snapshot correlation matrix is filtered along its diagonals by a zero-padded truncated Gaussian kernel of half-width $N_f$ before eigendecomposition. To resolve the fast shedding dynamics and high-frequency harmonic interactions, both cases are analysed over their short windows (\S\ref{sec:numericalsetup}, frequency spacing $\Delta\StR=0.02$), while multi-cycle statistics of the slow modulation at $\ReR=1370$ are quantified over the long window in \S\ref{sec:mechanism-extension}. Even within the short window at $\ReR=1370$, two cycles of the low-frequency pair at $\StR\approx0.04$ already match the continuous ridge observed over 20 cycles in the long window (figure~\ref{fig:mean_speed_slices}\textit{c}). Based on the coefficient phase portraits for $N_f=0$ (POD), $60$ and $120$ (Appendix~\ref{app:spod-sensitivity}, figure~\ref{fig:spod_nf_sensitivity}), we select $N_f=60$, which yields cleanly paired orbits while limiting the energy spreading across modes that accompanies larger $N_f$.

\begin{figure*}
  \centering
  \includegraphics[width=374.07bp]{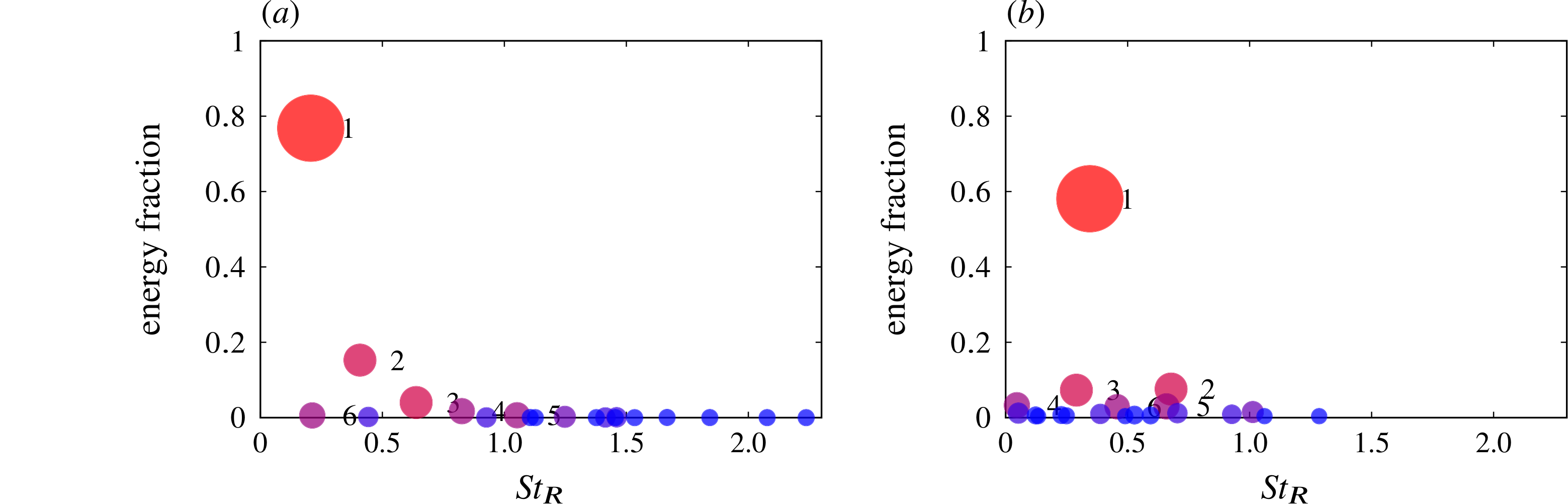}
  \caption{SPOD mode-pair energy spectra for (\textit{a}) $\ReR=650$ and (\textit{b}) $\ReR=1370$. Marker size and colour reflect pair energy, and numbers identify the six most energetic pairs.}
  \label{fig:spod_energy}
\end{figure*}

\begin{figure*}
  \centering
  \includegraphics[width=\textwidth]{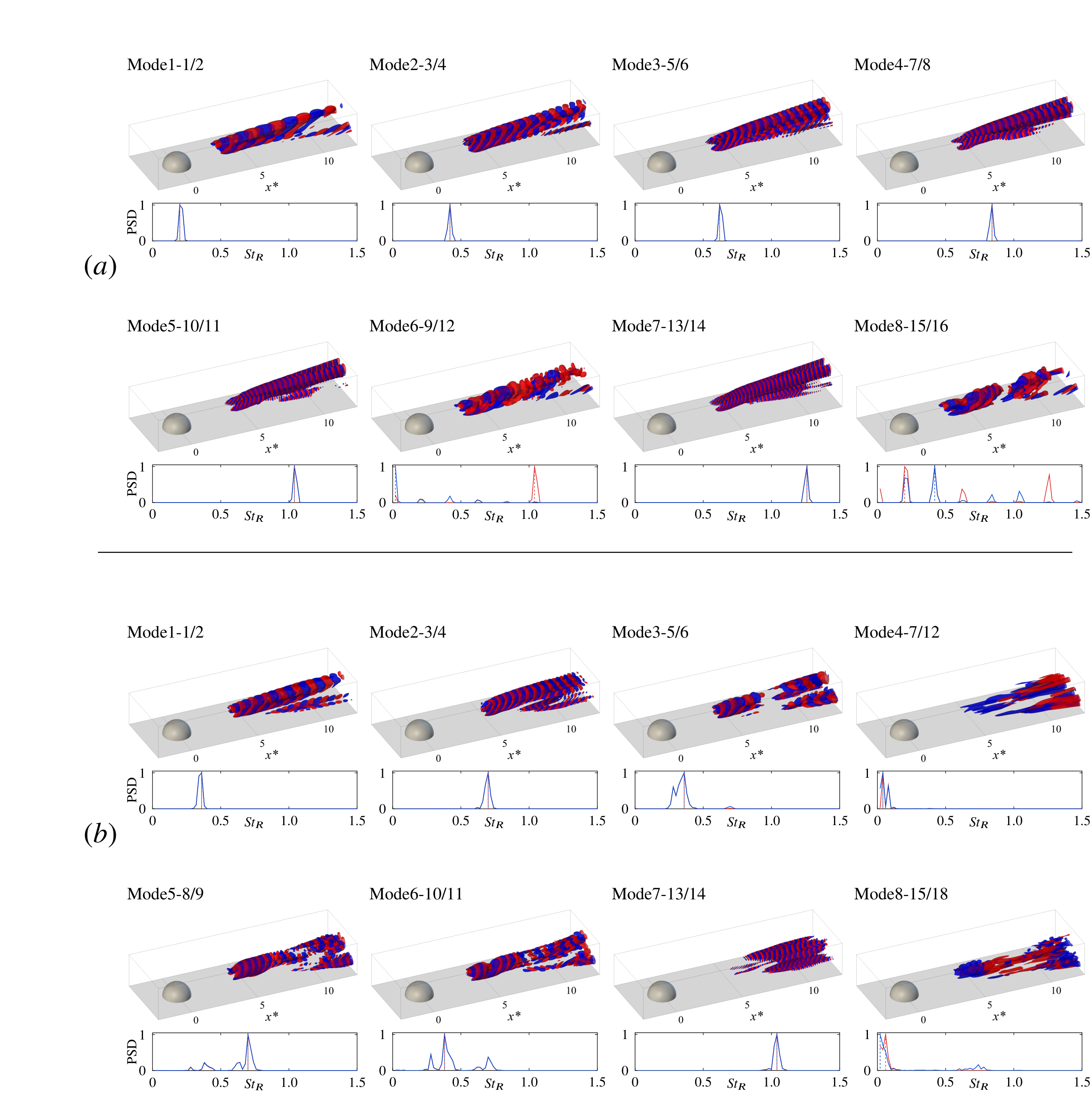}
  \caption{Spatial modes and coefficient power spectral densities (PSD) of the eight most energetic SPOD pairs at (\textit{a}) $\ReR=650$ and (\textit{b}) $\ReR=1370$. Red and blue isosurfaces show the 99th-percentile velocity magnitude of the two modes in each pair, with matching normalised PSDs below.}
  \label{fig:spod_field_layout}
\end{figure*}

Figure~\ref{fig:spod_energy} shows the energy of the mode pairs, and figure~\ref{fig:spod_field_layout} the spatial structure of the leading pairs together with the spectra of their coefficients. Modes are paired by the harmonic correlation of their temporal coefficients, obtained from a dynamic mode decomposition (DMD) of the coefficients \citep{SieberEtAl2016SPOD}. The frequency quoted for a pair (e.g.\ $\StR=0.345$ and $0.046$ at $\ReR=1370$) is the energy-weighted mean of the DMD frequencies of its two modes, whereas the peaks of the coefficient power spectral density (PSD), at $0.36$ and $0.04$, lie on the discrete Fourier grid with $\Delta\StR=0.02$. Each pair is labelled by its rank followed by the indices of its two modes. For example, Mode4-7/12 is the fourth pair, formed by modes 7 and 12.

At $\ReR=650$ the pair energies follow a single-frequency limit cycle and its integer harmonics (figure~\ref{fig:spod_energy}\textit{a}). The leading shedding pair (Mode1-1/2, $\StR=0.206$) contains $77\,\%$ of the fluctuating kinetic energy, and the first five pairs, i.e.\ the fundamental and its second to fifth harmonics (Mode2 to Mode5), together contain nearly $99\,\%$. No energetic low-frequency modes are present. In physical space (figure~\ref{fig:spod_field_layout}\textit{a}), each harmonic pair forms a mirror-symmetric travelling wave packet advected along the elevated wake core, with a streamwise wavelength that decreases in inverse proportion to the harmonic order and a narrow, single-peaked coefficient spectrum.

At $\ReR=1370$ the modal energy is distributed more broadly, and coherent low-frequency structures appear (figures~\ref{fig:spod_energy}\textit{b} and \ref{fig:spod_field_layout}\textit{b}). The share of the leading shedding pair (Mode1-1/2, $\StR=0.345$) falls to $58\,\%$, and the PSD of its coefficients peaks at $\StR=0.36$. The first eight pairs together contain $85\,\%$ of the fluctuating energy, compared with more than $99\,\%$ at $\ReR=650$. The leading pairs fall into three families. The first comprises the primary and sideband shedding pairs over $\StR=0.29$--$0.46$ (Mode1, Mode3 and Mode6), which form compact, symmetric arch-type wave trains along the elevated wake. The second comprises broadened second- and third-harmonic pairs at $\StR\approx0.67$ and $1.01$ (Mode2, Mode5 and Mode7), with progressively shorter wavelengths. The third comprises two low-frequency pairs, at $\StR=0.046$ (Mode4-7/12, PSD peak at $0.04$, fourth in rank with $3.3\,\%$ of the energy) and $\StR=0.052$ (Mode8-15/18). Unlike the compact, streamwise-periodic shedding wave trains, these low-frequency modes are elongated quasi-streamwise structures extending along the wake core and flanks. Their frequency matches the low-frequency ridge of the drag at $\StR\approx0.04$ (figure~\ref{fig:mean_speed_slices}\textit{c}), and they are the modal counterpart of the slow vertical breathing of the counter-rotating streamwise vortex pair examined in \S\ref{sec:mechanism-extension}.

\subsubsection{Triadic energy-transfer pathways}
\label{sec:tod-pathways}

The SPOD modes identify the energetic shedding and harmonic motions, but their spectra do not show how the quadratic term of the Navier--Stokes equations transfers energy between frequencies. We therefore apply TOD \citep{YeungChuSchmidt2026} to the database at $\ReR=1370$. TOD distinguishes the roles of the two velocity fields in each Fourier interaction and evaluates both their coherent coupling and the signed work of the resulting forcing, so that recurrent phase coupling can be separated from the exchange of kinetic energy.

For the Fourier expansion
$\todvel(\boldsymbol{x},t)=\sum_n\hat{\todvel}_n(\boldsymbol{x})\exp(2\pi\todimag f_n t)$,
the ordered convective contribution at recipient frequency $f_n$ is
\begin{equation}
  \hat{\todconv}_{l\rightarrow n}
  =-\left(\hat{\todvel}_{n-l}\boldsymbol{\cdot}\boldsymbol{\nabla}\right)
  \hat{\todvel}_l .
  \label{eq:tod-ordered-convection}
\end{equation}
An interaction is labelled $(l,n,k)$, where $l$ is the donor bin, $n$ the recipient bin and $k=n-l$ the catalyst bin. The donor provides the velocity gradient that is advected, the catalyst advects it, their product is a forcing at $f_n$, and the recipient is the velocity on which this forcing does work. Three interactions dominate the results below. In \emph{shedding production}, $(0,4,4)$, the shedding velocity advects the stationary wake shear and forces the shedding mode. In \emph{direct harmonic production}, $(0,8,8)$, the harmonic velocity advects the stationary wake shear and forces the second harmonic. In \emph{self-interaction harmonic production}, $(4,8,4)$, the shedding mode advects itself and forces its second harmonic.

TOD forms the cross-covariance between $\hat{\todconv}_{l\rightarrow n}$ and $\hat{\todvel}_n$ over the ensemble of blocks and computes its quadrature-weighted singular-value decomposition \citep{YeungChuSchmidt2026}. At rank $j$, $\boldsymbol{\psi}_{l\rightarrow n,j}$ is the coherent convective mode, $\boldsymbol{\phi}_{n,j}$ the paired recipient mode and $\gamma_j$ the singular value measuring their covariance. The complex work and its local density are
\begin{equation}
  T_{l\rightarrow n,j}
  =\left\langle
    \boldsymbol{\phi}_{n,j},
    \gamma_j\boldsymbol{\psi}_{l\rightarrow n,j}
   \right\rangle_W
  =\int_\Omega \tau_{l\rightarrow n,j}\,\mathrm{d}\Omega,
  \qquad
  \tau_{l\rightarrow n,j}
  =\gamma_j\boldsymbol{\phi}_{n,j}^{H}
   \boldsymbol{\psi}_{l\rightarrow n,j} .
  \label{eq:tod-transfer}
\end{equation}
A positive $\todreal(T)$ denotes kinetic energy received at $f_n$ from $f_l$, whereas the imaginary part represents forcing in quadrature with the recipient and transfers no kinetic energy. Covariance $\gamma_j$ and real work $\todreal(T_j)$ therefore measure distinct properties. Pairing each exchange $(l,n,k)$ with its reverse $(n,l,-k)$, the four-rank ($r=4$) directed pair flux and forward--reverse mismatch are
\begin{equation}
\begin{gathered}
  \mathcal{F}^{(r)}_{l\rightarrow n}
  =\frac{1}{2}\sum_{j=1}^{r}
  \left[\todreal(T_{l\rightarrow n,j})
        -\todreal(T_{n\rightarrow l,j})\right], \\[3pt]
  \delta_{ln}
  =\frac{\left|\sum_{j=1}^{r}\todreal(T_{l\rightarrow n,j}+T_{n\rightarrow l,j})\right|}
  {\sum_{j=1}^{r}\left(|\todreal T_{l\rightarrow n,j}|+|\todreal T_{n\rightarrow l,j}|\right)} .
\end{gathered}
  \label{eq:tod-pair-flux}
\end{equation}
Because the subdomain is open and the forward and reverse bases are truncated independently, $\delta_{ln}$ need not vanish. The directed flux $\mathcal{F}^{(r)}_{l\rightarrow n}$ in \eqref{eq:tod-pair-flux} retains the antisymmetric exchange supported by both orientations.

The analysis uses the short-window database at $\ReR=1370$ within the stored wake subdomain (\S\ref{sec:numericalsetup}). No reference state is subtracted, so that $\hat{\todvel}_0$ is the stationary Fourier coefficient of the data. Rectangular blocks of 250 snapshots with an overlap of 125 give seven blocks and a frequency spacing $\Delta\StR=0.08$. Bins 4 and 8 therefore represent the shedding frequency $f_s$, at $\StR=0.32$, and its second harmonic, consistent with the leading SPOD band in figure~\ref{fig:spod_energy}. TOD is evaluated for 117 ordered triads with $|n|\leq8$, retaining four ranks.

Across the 117 ordered triads, diagonal entries with $l=n$ carry strong covariance but nearly quadrature work (e.g.\ a phase of $91^\circ$ for $(4,4,0)$), representing phase propagation and convective outflow across the open subdomain rather than cross-frequency transfer (Appendix~\ref{app:tod-frequency}, figure~\ref{fig:tod-frequency}). Among the cross-frequency exchanges, shedding production, direct harmonic production and self-interaction harmonic production are the three leading positive routes, accounting for $60\,\%$ of all positive real work received by the resolved positive frequencies. Combining complex-conjugate pairs into 48 reversible exchanges, the stationary component supplies $92\,\%$ of the resolved pair flux into non-zero frequencies: $50\,\%$ through shedding production, $5\,\%$ through direct harmonic production and $37\,\%$ into sidebands adjacent to $f_s$ associated with slow amplitude and phase modulation of the shedding band. 

\begin{figure*}
  \centering
  \begingroup
  \setlength{\tabcolsep}{0pt}
  \renewcommand{\arraystretch}{1.0}
  \newcommand{\todrowlabel}[1]{%
    \rotatebox[origin=c]{90}{%
      \normalfont\fontsize{7.2pt}{8.6pt}\selectfont$\displaystyle #1$}}
  \newsavebox{\todrowlabelmeasure}
  \sbox{\todrowlabelmeasure}{%
    \todrowlabel{\sum_{j=1}^{4}\todreal(\tau_{l\rightarrow n,j})}}
  \newlength{\todinteractionpanelwidth}
  \setlength{\todinteractionpanelwidth}{\textwidth}
  \addtolength{\todinteractionpanelwidth}{-\wd\todrowlabelmeasure}
  \addtolength{\todinteractionpanelwidth}{-0.2mm}
  \addtolength{\todinteractionpanelwidth}{-2em}
  \divide\todinteractionpanelwidth by 3
  \newcommand{\todlegend}[2]{%
    {\normalfont\scriptsize
      \makebox[8.8em][l]{%
        \raisebox{-0.15ex}{\textcolor{todpositive}{\rule{1.2ex}{1.2ex}}}\ #1}%
      \makebox[8.8em][l]{%
        \raisebox{-0.15ex}{\textcolor{todnegative}{\rule{1.2ex}{1.2ex}}}\ #2}}}
  \begin{tabular}{@{}c@{\hspace{0.2mm}}c@{\hspace{1em}}c@{\hspace{1em}}c@{}}
    & {\normalfont\footnotesize(\textit{a})}
    & {\normalfont\footnotesize(\textit{b})}
    & {\normalfont\footnotesize(\textit{c})} \\[0.5ex]
    \todrowlabel{\todreal(\psi^u_{l\rightarrow n,1})} &
    \raisebox{-0.5\height}{\includegraphics[width=\todinteractionpanelwidth]{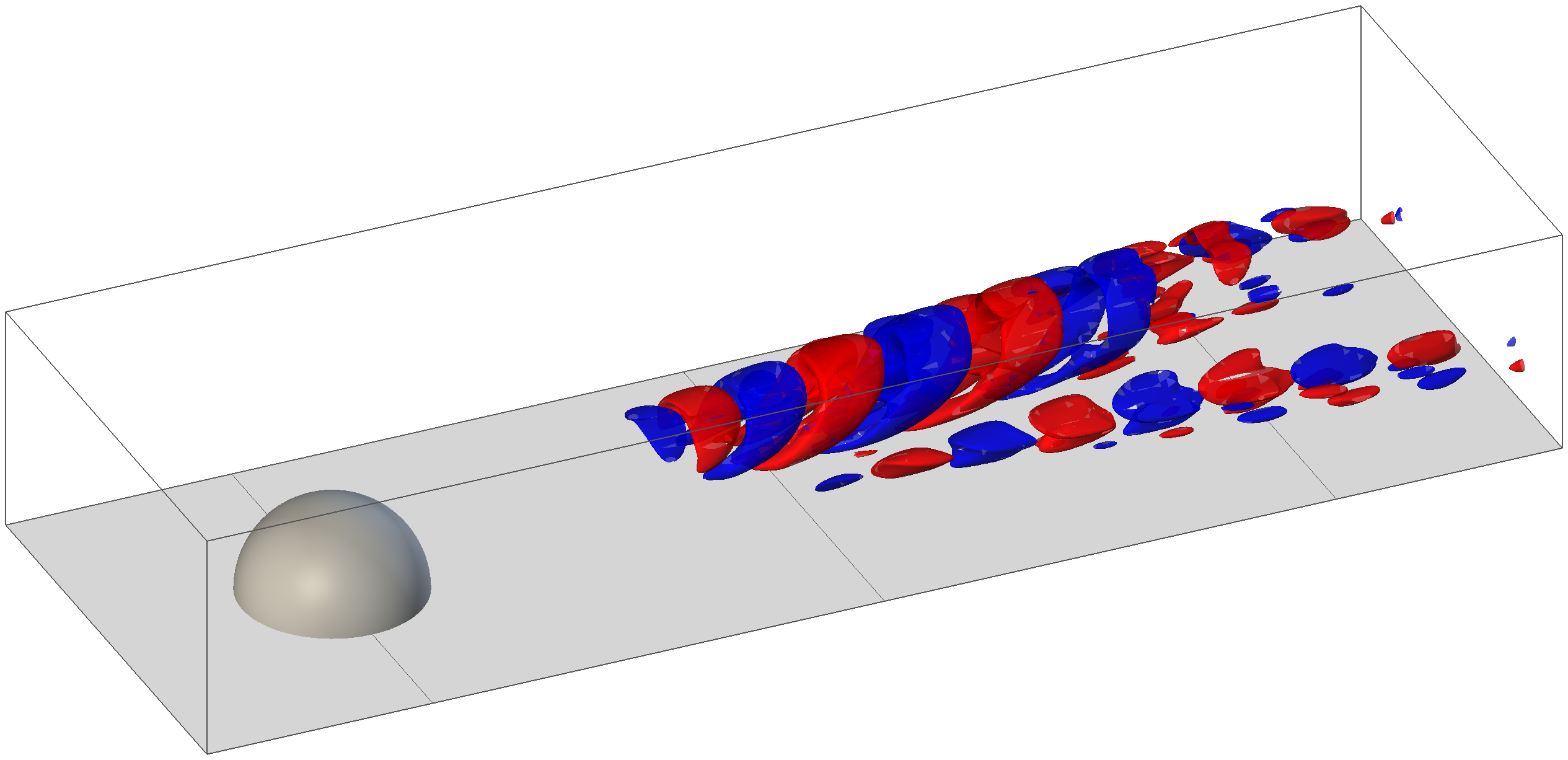}} &
    \raisebox{-0.5\height}{\includegraphics[width=\todinteractionpanelwidth]{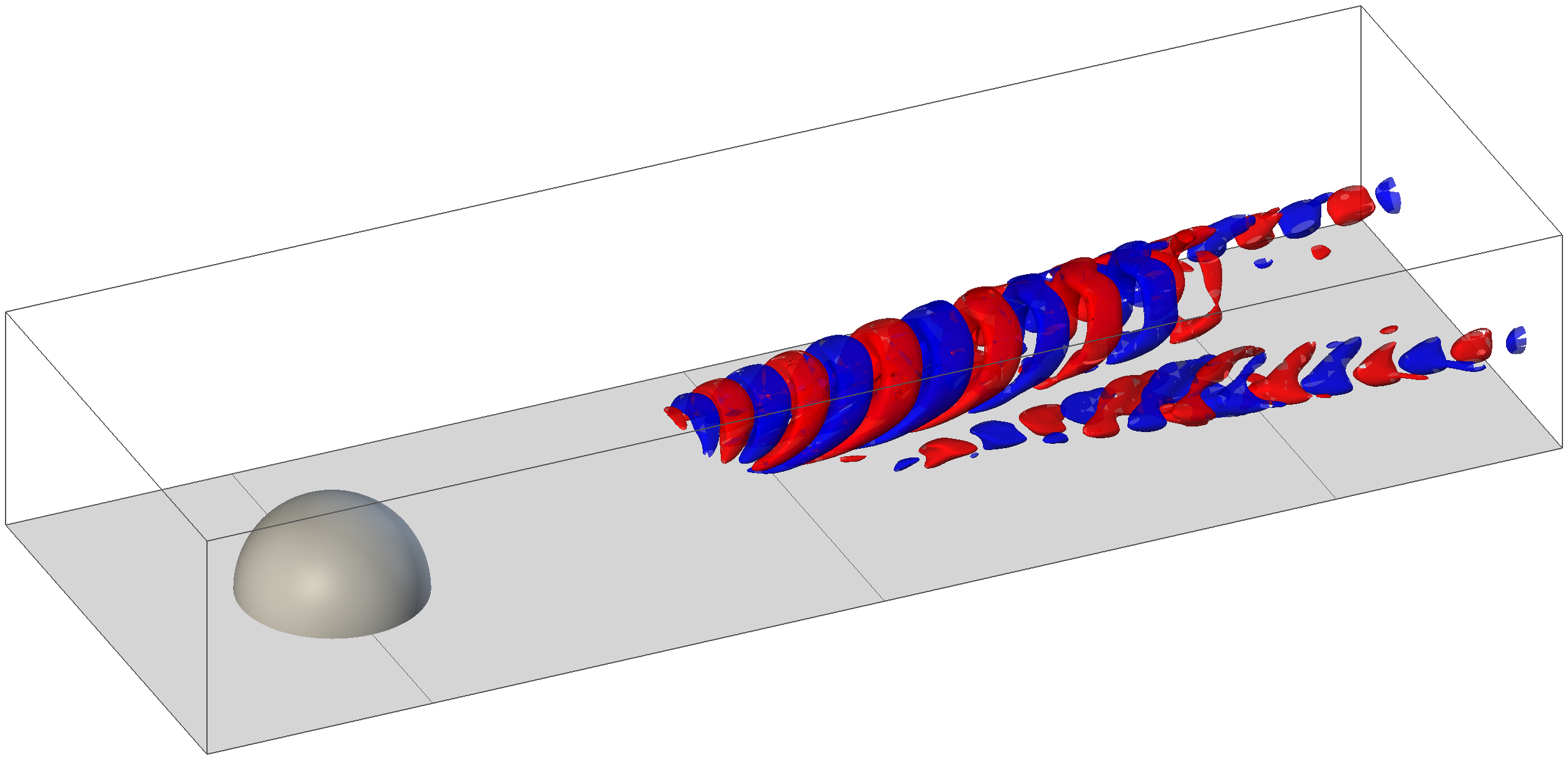}} &
    \raisebox{-0.5\height}{\includegraphics[width=\todinteractionpanelwidth]{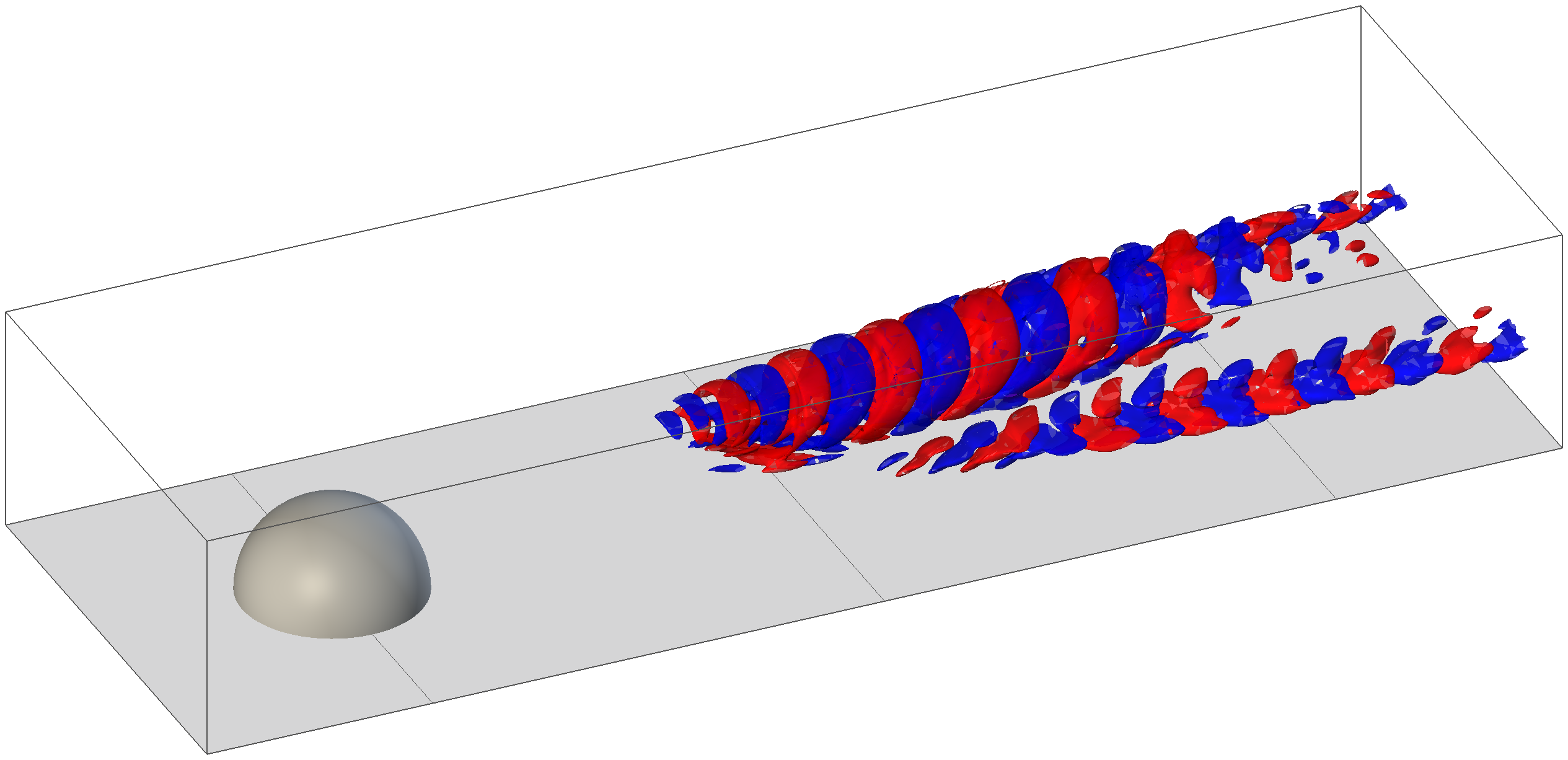}} \\[0.2em]
    & \multicolumn{3}{r}{\todlegend{positive forcing}{negative forcing}} \\[1.4ex]
    \todrowlabel{\sum_{j=1}^{4}\todreal(\tau_{l\rightarrow n,j})} &
    \raisebox{-0.5\height}{\includegraphics[width=\todinteractionpanelwidth]{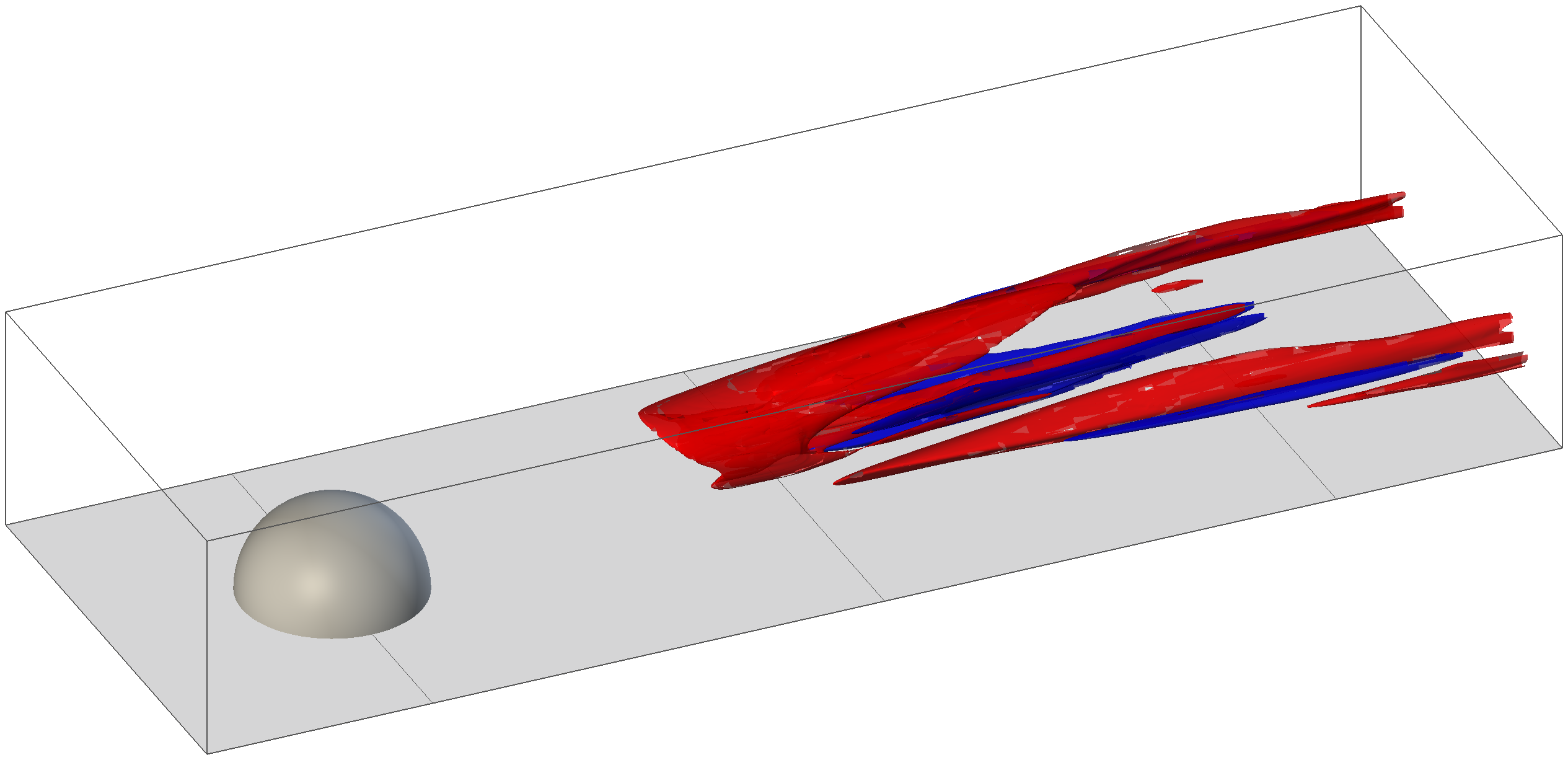}} &
    \raisebox{-0.5\height}{\includegraphics[width=\todinteractionpanelwidth]{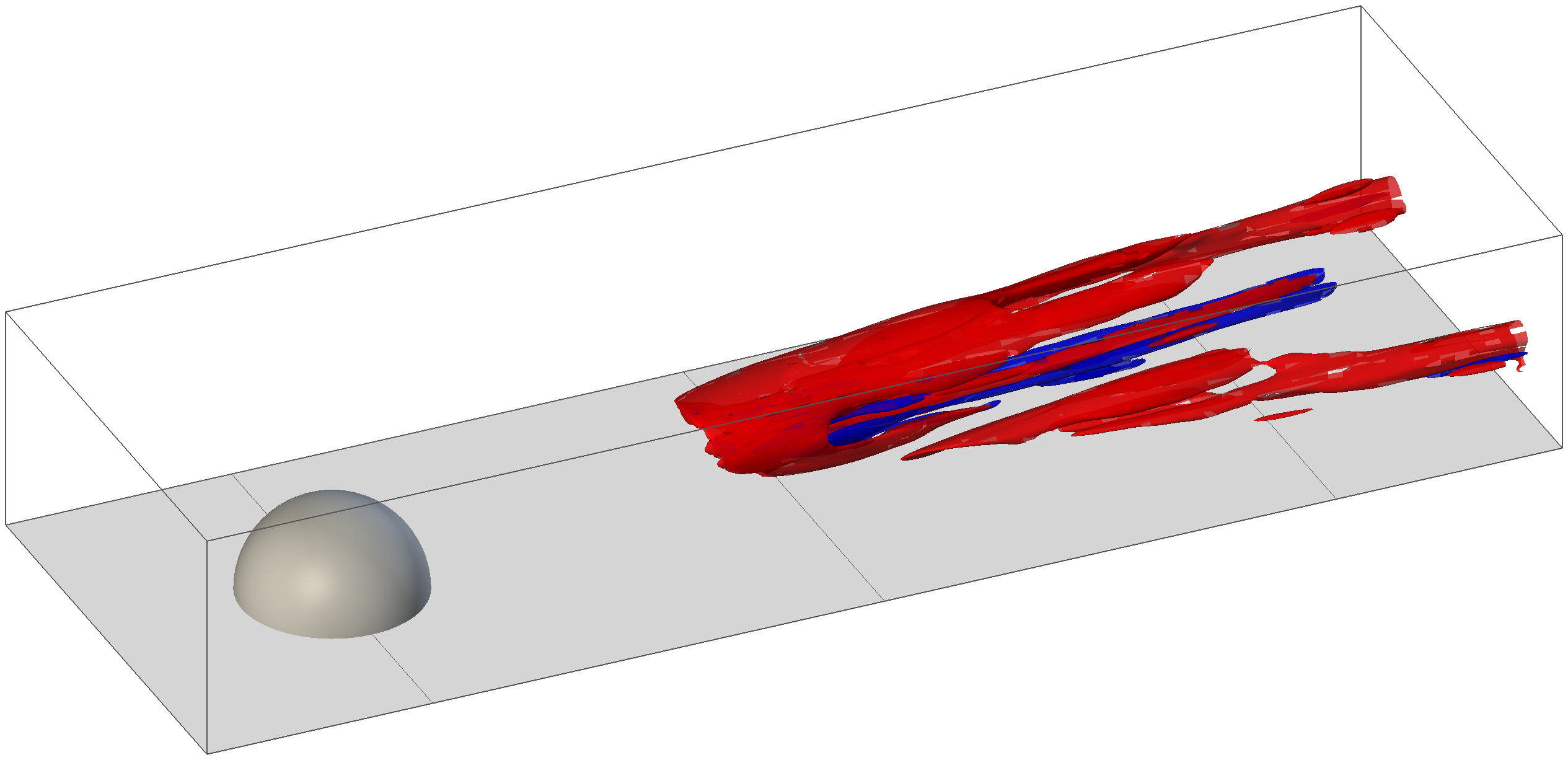}} &
    \raisebox{-0.5\height}{\includegraphics[width=\todinteractionpanelwidth]{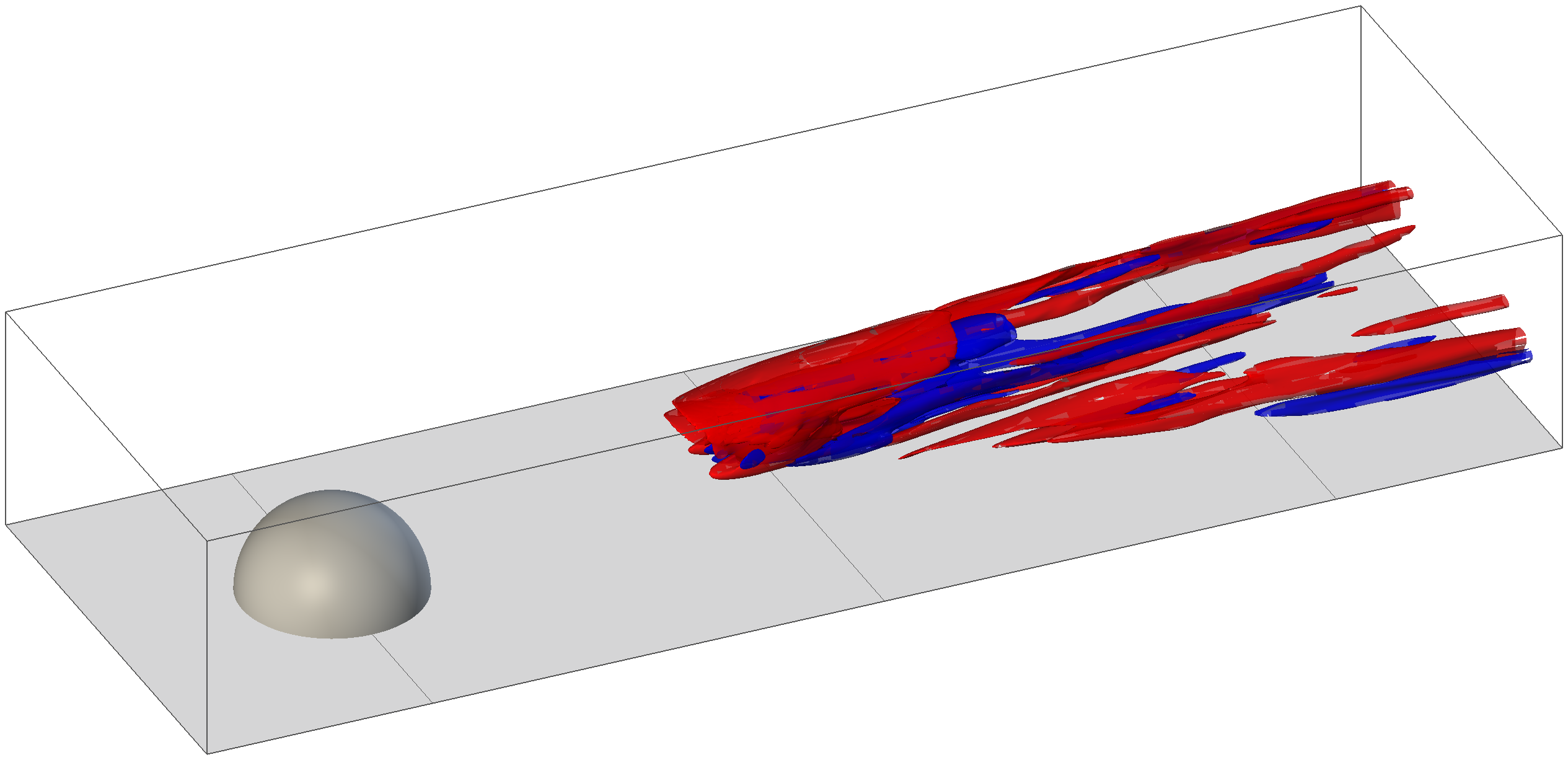}} \\[0.2em]
    & \multicolumn{3}{r}{\todlegend{recipient gain}{recipient loss}}
  \end{tabular}
  \endgroup
  \vspace{-1.0ex}
  \caption{Ordered interactions in physical space for (\textit{a}) shedding production $(0,4,4)$, (\textit{b}) direct harmonic production $(0,8,8)$ and (\textit{c}) self-interaction harmonic production $(4,8,4)$. Isosurfaces are shown at the 99th percentile in each panel.}
  \label{fig:tod-interactions}
\end{figure*}

Writing $\boldsymbol{U}_m\equiv\hat{\todvel}_m$, figure~\ref{fig:tod-interactions} shows the three interactions individually in physical space, one per column. The upper row shows the streamwise component of the leading coherent forcing, $\todreal(\psi^u_{l\rightarrow n,1})$, obtained from the product \eqref{eq:tod-ordered-convection} of donor and catalyst. The lower row shows the real work of this forcing on the paired recipient, $\sum_{j=1}^{4}\todreal(\tau_{l\rightarrow n,j})$. In shedding production and direct harmonic production, the catalyst and the recipient have the same frequency but play different roles in the convective product. In self-interaction harmonic production, $\boldsymbol{U}_4$ is both donor and catalyst, and its self-advection forces $\boldsymbol{U}_8$ at $2f_s$.

The two routes with a stationary donor can also be interpreted in terms of Reynolds stresses. With the modal stress $R_{ij}^{(n)}=\todreal(U_{n,i}^{*}U_{n,j})$ and the stationary strain rate $S_{ij}^{(0)}=(\partial_jU_{0,i}+\partial_iU_{0,j})/2$, their local real work is, up to the Fourier normalisation,
\begin{equation}
  p_{0\rightarrow n}
  =-\todreal(U_{n,i}^{*}U_{n,j})\,\partial_jU_{0,i}
  =-R_{ij}^{(n)}S_{ij}^{(0)},
  \qquad n\in\{4,8\}.
  \label{eq:tod-modal-production}
\end{equation}
Because $R_{ij}^{(n)}$ is symmetric, its contraction with the rotation tensor vanishes, and these routes measure coherent extraction from the stationary strain. TOD isolates the repeatable, low-rank part of this production. Self-interaction harmonic production involves the cross-frequency work $p_{4\rightarrow8}=-\todreal(U_{8,i}^{*}U_{4,j}\partial_jU_{4,i})$, which cannot be reduced to conventional Reynolds-stress production because the two frequencies differ and the product is not symmetric.

The forcing fields differ markedly between the three routes. In shedding production, the shedding catalyst advects the stationary gradients and produces a broad primary wave packet, and the associated work forms long positive branches, showing sustained extraction from the stationary flow. In direct harmonic production, the harmonic catalyst advects the same stationary gradients at a shorter wavelength, which gives a more compact harmonic input followed by repeated maxima downstream. In self-interaction harmonic production, the two shedding fields generate a harmonic forcing with a different arrangement of positive and negative lobes. Its work contains more interleaved branches of gain and loss, consistent with stronger spatial cancellation before the work recovers in the far wake.

Phase-invariant spatial correlations confirm these distinctions. Shedding production and direct harmonic production have nearly identical donors (correlation $>0.99$) but weakly correlated catalysts, forcing fields and recipients (correlations of at most $0.22$). Conversely, direct harmonic production and self-interaction harmonic production act on almost the same recipient at $2f_s$ (correlation $0.952$), although their donors, forcing fields and transfer densities differ (correlations of at most $0.43$). A common harmonic structure is therefore energised by two distinct mechanisms.

\begin{figure*}
  \centering
  \includegraphics[width=\textwidth]{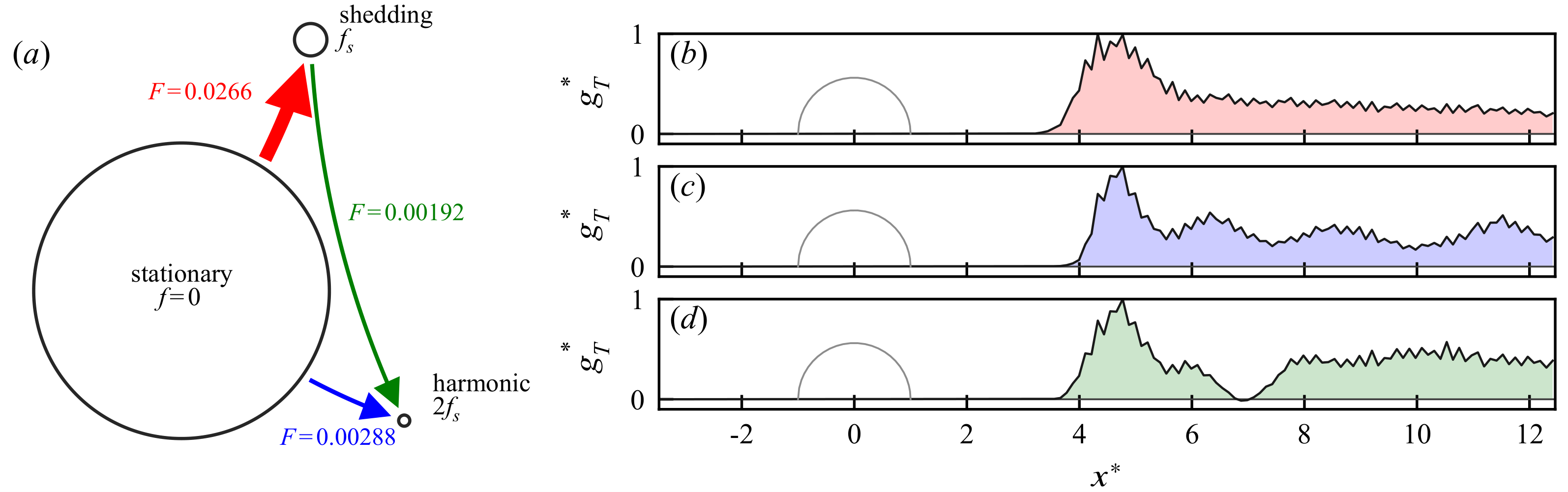}
  \caption{Resolved energy routes: (\textit{a}) directed pair-flux network; (\textit{b}--\textit{d}) normalised streamwise slab integrals $g_T^*=g_T/|g_T|_{\max}$ of forward signed work for (\textit{b}) shedding production, (\textit{c}) direct harmonic production and (\textit{d}) self-interaction harmonic production. Node area in (\textit{a}) is proportional to the modal kinetic energy.}
  \label{fig:tod-pathways}
\end{figure*}

Figure~\ref{fig:tod-pathways} shows where along the wake each route operates, by integrating the four-rank transfer density over successive streamwise slabs. The integral of each profile over $x$ recovers the total work \eqref{eq:tod-transfer} to round-off accuracy. Shedding production carries by far the largest pair flux ($\mathcal{F}_{0\rightarrow4}=2.66\times10^{-2}$), roughly $9$ times that of direct harmonic production and $14$ times that of self-interaction harmonic production. Of the combined resolved four-rank pair flux into $2f_s$ from these two routes, the second harmonic thus receives $60\,\%$ directly from the stationary shear and $40\,\%$ from the self-interaction of the shedding mode, as measured by this four-rank, reduced-order convective diagnostic within the stored wake subdomain.

All three profiles become appreciable at $x^*\approx3.5$ and reach a first maximum at $x^*\approx4.7$, where the separated shear has developed into the coherent wake. This onset coincides with the roll-up of the separated shear layer into the coherent shedding wave train, linking shear-layer roll-up to the first strong nonlinear work. Further downstream the three profiles differ. Shedding production decays into a persistent positive tail; direct harmonic production has repeated maxima; and self-interaction harmonic production passes through a minimum due to cancellation at $x^*\approx6.8$ before forming a broad branch in the far wake. The centroids of the absolute work lie at $x^*=7.55$, $7.88$ and $8.12$, respectively. With the cancellation index $\chi_T=|\int\todreal\tau\,\mathrm{d}\Omega|/\int|\todreal\tau|\,\mathrm{d}\Omega$, the values $0.70$, $0.79$ and $0.45$ show that gain and loss cancel much more strongly in self-interaction harmonic production than in the other two routes.

Across the three routes, the forward--reverse mismatch remains modest ($\delta_{ln}\leq12\,\%$), the leading rank captures $63$--$94\,\%$ of the four-rank flux, and the phase-locking factors over the seven blocks exceed $0.93$. These checks show that the three routes are robust to rank truncation and block averaging, while closure of the full kinetic-energy budget also involves pressure work, viscous dissipation and boundary transport.

In summary, the dominant transfer is shedding production, through which the primary shedding mode extracts energy from the stationary separated shear as the shear layer rolls up. The second harmonic has two resolved sources, direct harmonic production and self-interaction harmonic production, with distinct forcing and distinct spatial distributions of work. These short-window budgets describe the fast convective transfer from the stationary shear to the shedding mode and its second harmonic. The slow modulation at $\StR\approx0.04$ identified by SPOD acts across the shedding band over much longer times and is examined next.

% === Inlined from sections/mechanism_extension.tex ===
\subsection{Mean-shear conversion and low-frequency deformation}
\label{sec:mechanism-extension}

At $\ReR=1370$, both the vertical mean shear and the slow deformation of the central upwash locally amplify the shedding fluctuations in the lower wake. Following the phase-conditioned analysis of the cylinder wake by \citet{HuangEtAl2026}, we also examine how this deformation acts at different phases. We first identify where the mean shear supplies shedding energy and then follow the shedding stress through the compression and expansion of the upwash.

Two lines in the centre plane $y^*=0$ are compared: one through the upper source, at $z^*=1.2$ over $4\leq x^*\leq6$ (excluding a narrow strip around the O-grid--Cartesian block interface near $x^*=5$), and one through the lower central upwash, at $z^*=0.6$ over $6.5\leq x^*\leq8.7$ within the downstream Cartesian wake block. The velocity and its gradients are evaluated on the original curved elements at $N=7$, and the products of stress and gradient are averaged along each line. On the centre plane, derivatives are taken from the side $y^*>0$. For the mean-flow production, each shedding covariance is paired with the mean gradient over the same interval, and the values at $\ReR=1370$ are averages over the five contiguous intervals of length $100R/U_\infty$ spanning the long window, $[600,1100]$.

For a shedding-band covariance $C^H_{ij}$ and mean gradient $G_{ij}=\partial_j\overline U_i$, the local mean-flow production is
\begin{equation}
 P_H=-C^H_{ij}G_{ij},\qquad
 P_{uw}=-C^H_{uw}\partial_z\overline U,\qquad
 P_{ww}=-C^H_{ww}\partial_z\overline W.
 \label{eq:mechanism-mean-production}
\end{equation}
Repeated indices are summed. The shedding bands are $0.16\leq\StR<0.26$ at $\ReR=650$ and $0.25\leq\StR<0.45$ at $\ReR=1370$. In figure~\ref{fig:mean-shear-conversion} and table~\ref{tab:mechanism-production}, $C^H_{ij}$ is the integral over the band of the real part of the one-sided cross-spectrum, computed with a periodic Hann window after linear detrending of each interval.

\subsubsection{Reversal of the lower-centre shear production}

\begin{figure}
 \centering
 \includegraphics[width=339.40bp]{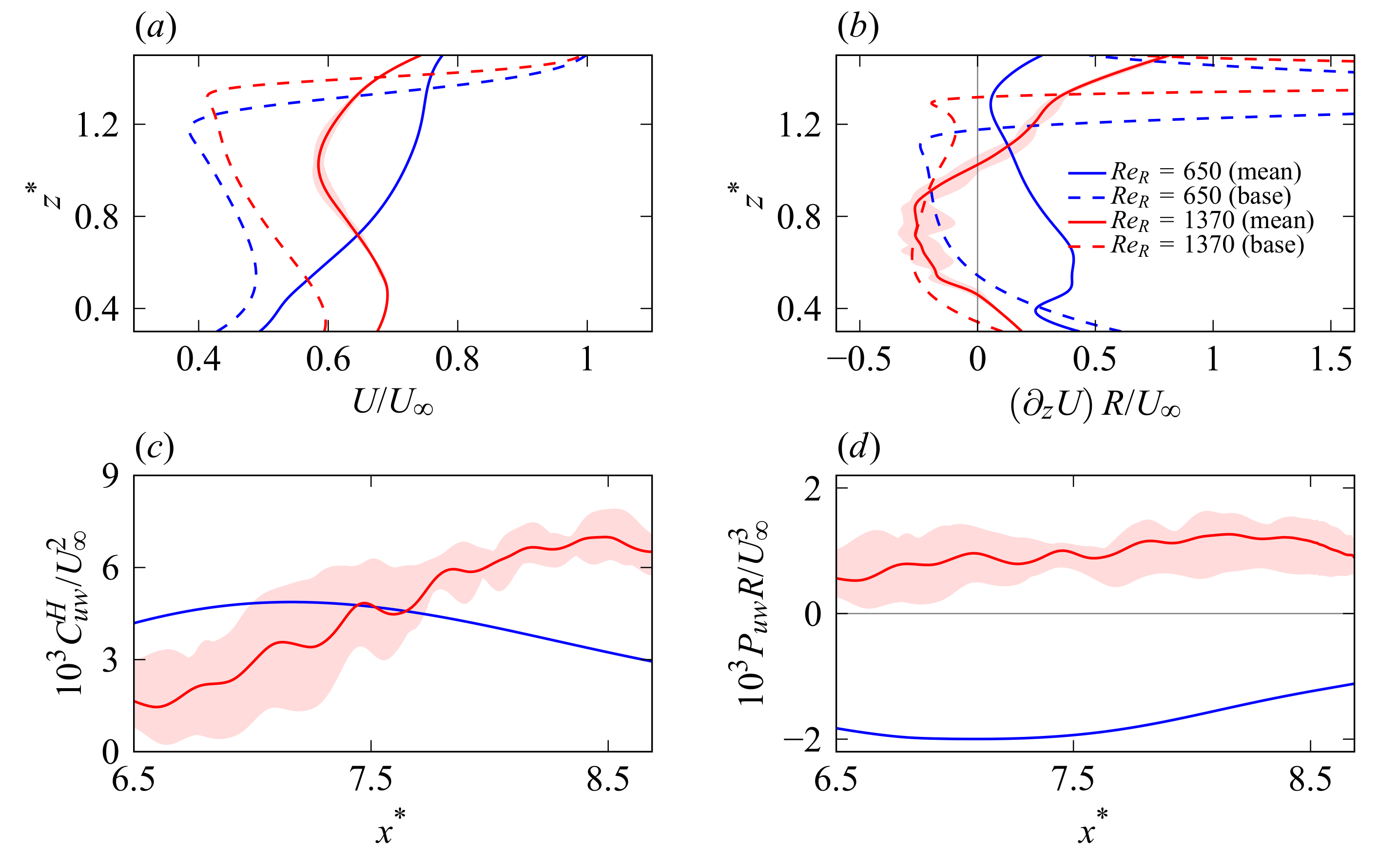}
 \caption{Mean-flow, steady base-flow and shedding-production profiles: (\textit{a},\textit{b}) time-mean (solid) and steady base-flow (dashed) streamwise velocity and vertical shear at $(x^*,y^*)=(7.75,0)$; (\textit{c},\textit{d}) shedding covariance and shear production along $y^*=0$, $z^*=0.6$. Shading spans the five $\ReR=1370$ intervals.}
 \label{fig:mean-shear-conversion}
\end{figure}

Figure~\ref{fig:mean-shear-conversion}\textit{a},\textit{b} compares the time-mean profiles at $(x^*,y^*)=(7.75,0)$ with those of the steady base flows $\boldsymbol{U}_b=(U_b,V_b,W_b)$ of \S\ref{sec:stability}. Both steady flows already contain a lifted velocity deficit with negative vertical shear beneath it. At $z^*=0.6$, $\partial_zU_b=-0.064$ at $\ReR=650$ and $-0.277$ at $\ReR=1370$, and the averages along the lower-centre line are $-0.071$ and $-0.276$ (gradients in units of $U_\infty/R$), so that the steady negative shear is roughly four times as strong at the higher Reynolds number. Nonlinear saturation acts on this layer in opposite ways at the two Reynolds numbers. At $\ReR=650$, mixing by the shedding stresses erases the weak steady layer: $\overline U(z^*)$ increases monotonically across the wake, with $\partial_z\overline U=0.41$ at $z^*=0.6$. At $\ReR=1370$, the stronger steady shear survives saturation: $\overline U(z^*)$ retains a local maximum near $z^*=0.46$ and a local minimum near $z^*=1.0$ across all five intervals, with $\partial_z\overline U=-0.20$ at $z^*=0.6$. The faster fluid beneath the elevated velocity deficit thus maintains a layer with $\partial_z\overline U<0$ in the saturated wake.

\begin{figure}
 \centering
 \includegraphics[width=373.36bp]{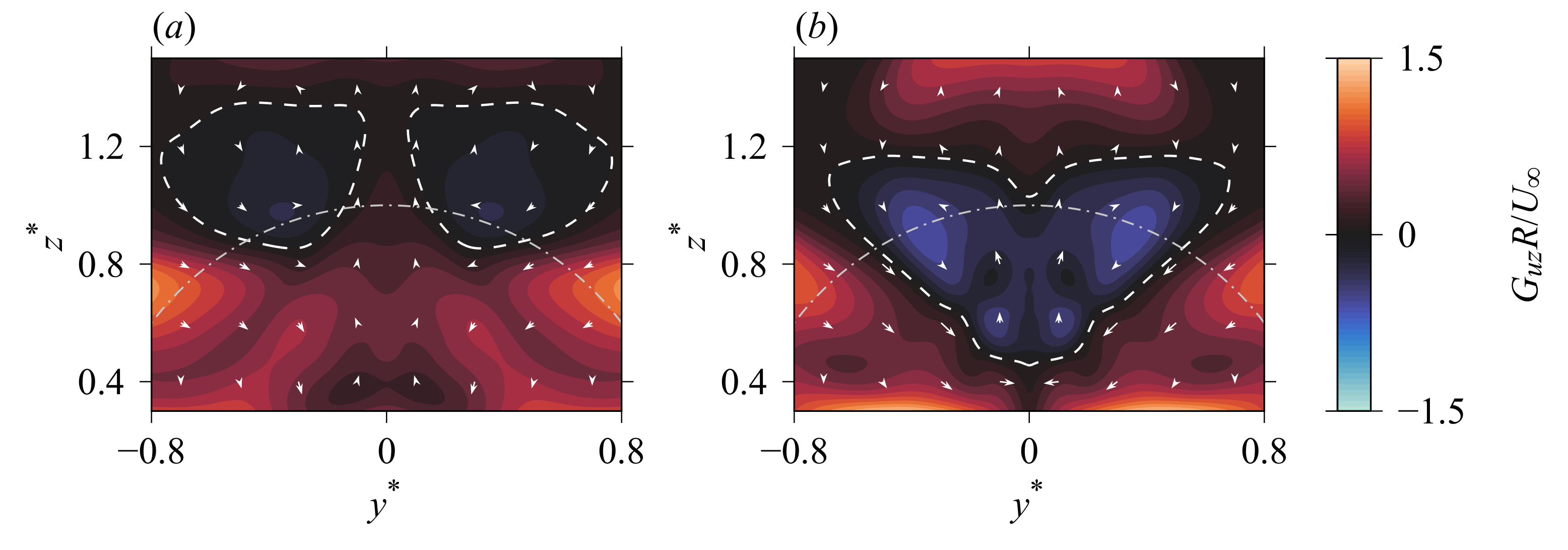}
 \caption{Mean cross-plane wall-normal shear $G_{uz}=\partial_z\overline U$ at $x^*=7.75$ for (\textit{a}) $\ReR=650$ and (\textit{b}) $\ReR=1370$ (five-interval mean). Arrows show $(\overline V,\overline W)$ and dashed curves mark $G_{uz}=0$.}
 \label{fig:cross-plane-structure}
\end{figure}

In the time-mean flow at $\ReR=650$, negative vertical shear is present only away from the centre plane; at $\ReR=1370$ it extends into the central upwash (figure~\ref{fig:cross-plane-structure}). At $x^*=7.75$ and $z^*=0.6$, the shear changes sign near $|y^*|=0.22$, and further downstream, at $x^*=10.5$, it is positive again on the centre plane.

Saturation also reverses the wall-normal strain in the lower central upwash. The steady upwash peaks high in the wake, at $W_b/U_\infty=0.15$ ($z^*=0.85$) for $\ReR=650$ and $0.31$ ($z^*=1.0$) for $\ReR=1370$, so that at $z^*=0.6$ the steady flow is in wall-normal extension ($\partial_zW_b=0.28$ and $0.36$, respectively). Saturation flattens the wake and weakens and lowers the central upwash. At $\ReR=1370$, its maximum descends to $\overline W/U_\infty\approx0.20$ near $z^*=0.55$. At $(x^*,y^*,z^*)=(7.75,0,0.6)$ the time-mean flow is still directed upwards, but in both cases $\partial_z\overline W<0$ (reaching $-0.33$ at $\ReR=1370$): upwash and wall-normal compression coexist because the upward velocity decreases with height. This change from steady extension to mean compression makes $P_{ww}$ positive at both Reynolds numbers. At the higher Reynolds number, the negative $\partial_z\overline U$ also makes $-\overline W\partial_z\overline U$ positive, i.e.\ the upwash advects streamwise momentum into the layer of negative shear.

At both Reynolds numbers the saturated shedding fluctuations carry streamwise momentum upwards along the lower-centre line, $C^H_{uw}>0$ (figure~\ref{fig:mean-shear-conversion}\textit{c}), so that the sign of $\partial_z\overline U$ in the saturated wake sets the sign of the work done by this flux (figure~\ref{fig:mean-shear-conversion}\textit{d}). Positive total Reynolds shear stress $\overline{u'w'}>0$ beneath the lifted velocity deficit on $y^*=0$ was likewise measured at $\ReR=1370$ by \citet{TuEtAl2023}. Comparing $\ReR=650$ and $1370$ against the steady base flows here isolates the survival of the negative vertical shear as the cause of the sign reversal in $P_{uw}$. The line average of $P_{uw}$ changes from $-1.74$ at $\ReR=650$ to $0.97$ at $\ReR=1370$, whereas $P_{ww}$ remains positive in both cases (table~\ref{tab:mechanism-production}; all rates in units of $10^{-3}U_\infty^3/R$). The change of $P_{uw}$ from a sink to a source is the largest positive contribution to the $57\,\%$ increase in mean-flow production. On the centre plane in the upper source, the wall-normal shear term $P_{uw}$ provides $92\,\%$ of the shedding production at $\ReR=650$ and $91\,\%$ at $\ReR=1370$, matching the crown maximum already present in the linear modes (\S\ref{sec:stability}). By contrast, the lower-centre shear source at $z^*=0.6$ has no linear counterpart: because the unstable global modes of the steady flow carry their energy and Reynolds stress in the elevated wake core, it is nonlinear saturation that brings finite-amplitude shedding fluctuations down into the persistent negative-shear layer and activates this lower-centre source at $\ReR=1370$.

\begin{table}
 \begin{center}
 \def~{\hphantom{0}}
 \begin{tabular}{llrrr}
  Region & $\ReR$ & $10^3P_H$ & $10^3P_{uw}$ & $10^3P_{ww}$ \\[3pt]
  Upper source & 650  & 26.76 & 24.75 & 0.61 \\
               & 1370 & 53.10 & 48.38 & 1.38 \\
  Lower centre & 650  & 5.36 & $-1.74$ & 7.11 \\
               & 1370 & 8.42 & 0.97 & 7.70 \\
 \end{tabular}
 \caption{Shedding-band mean-flow production averaged along the two lines, in units of $U_\infty^3/R$. The entries for $\ReR=1370$ are averages over the five intervals.}
 \label{tab:mechanism-production}
 \end{center}
\end{table}

The change in production can be split exactly into contributions from the change in covariance and from the change in mean gradient:
\begin{equation}
 \Delta(-C G)=-\Delta C\,G_m-C_m\,\Delta G,
 \qquad C_m=\tfrac12(C_{1370}+C_{650}),\quad
 G_m=\tfrac12(G_{1370}+G_{650}).
 \label{eq:mechanism-change}
\end{equation}
For the $uw$ term on the lower-centre line, the change in covariance contributes $-0.09\times10^{-3}$ and the change in gradient $2.80\times10^{-3}$, in units of $U_\infty^3/R$. Between the two saturated wakes, the sign change of this production term is therefore set by the mean gradient, i.e.\ by the survival of the steady negative shear at $\ReR=1370$ and its erasure at $\ReR=650$, rather than by a change in the shedding covariance.

\subsubsection{Slow compression and vertical breathing of the streamwise vortex pair}
\label{sec:mechanism-breathing}

The work done on the shedding fluctuations by the deformation of the slow field is
\begin{equation}
 S=-\langle u_{Hi}u_{Hj}\partial_j u_{Li}\rangle,
 \qquad S_{ww}=\langle q c\rangle,
 \qquad q=w_H^2,\quad c=-\partial_z w_L .
 \label{eq:mechanism-slow-work}
\end{equation}
Here $\boldsymbol u_L$ is the slow velocity ($0.02\leq\StR<0.06$) and $\boldsymbol u_H$ the shedding velocity ($0.25\leq\StR<0.45$) at $\ReR=1370$. Slow compression ($c>0$) does positive work on the wall-normal shedding fluctuations, and expansion ($c<0$) does negative work.

\begin{figure}
 \centering
 \includegraphics[width=332.80bp]{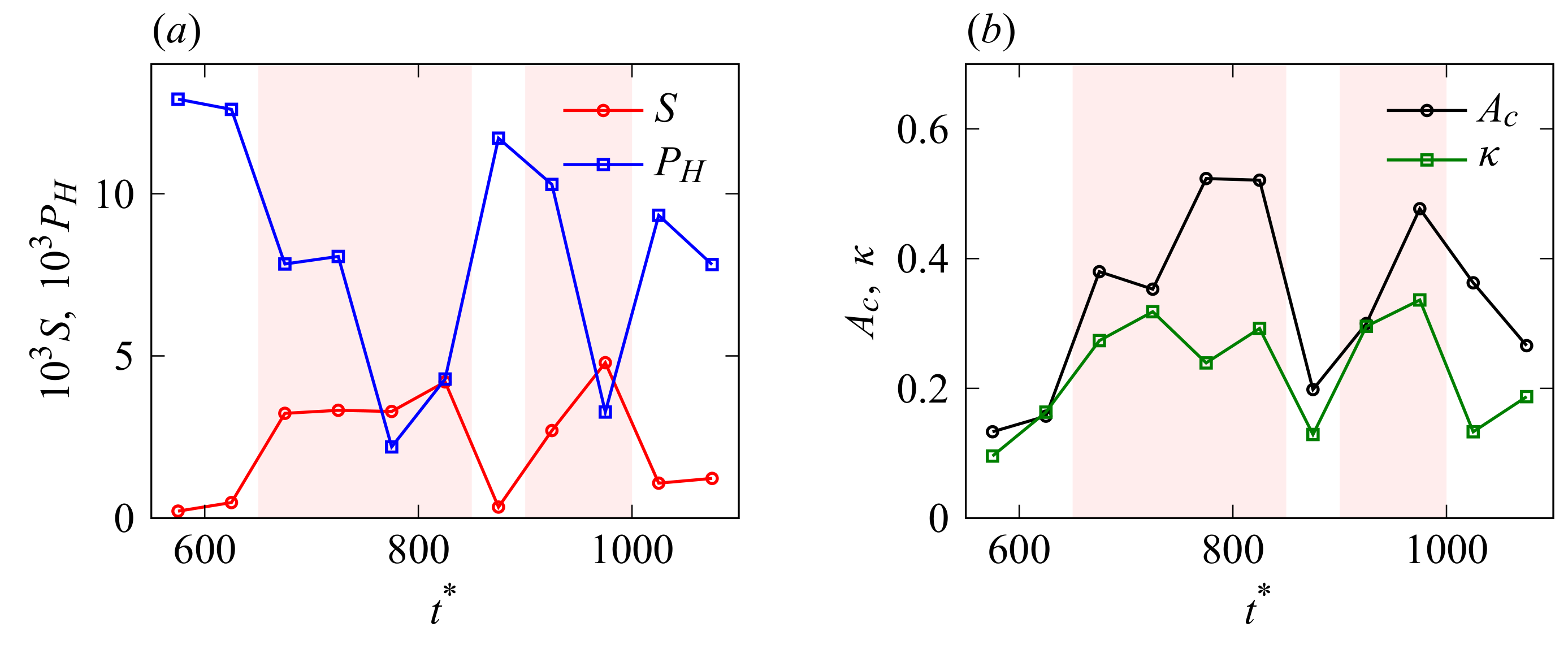}
 \caption{Interval evolution in the lower central upwash at $\ReR=1370$: (\textit{a}) slow deformation work $S$ and mean-flow production $P_H$; (\textit{b}) slow compression amplitude $A_c=\langle c^2\rangle^{1/2}$ and normalised work $\kappa=S_{ww}/(A_qA_c)$, where $A_q=\langle(q-\overline q)^2\rangle^{1/2}$. Symbols mark interval midpoints, shading identifies the strong-work group, and rates and strain rates are in units of $U_\infty^3/R$ and $U_\infty/R$.}
 \label{fig:window-work}
\end{figure}

The conditional analysis uses eleven contiguous intervals of length $50R/U_\infty$ spanning the short and long windows, $[550,1100]$. The intervals are ranked by the signed work $S$ averaged along the lower-centre line: the six largest values form the strong-work group (shaded in figure~\ref{fig:window-work}\textit{a}), and the remaining five form the weak-work group. The kinematic upwash-displacement criterion below selects the same intervals. In each interval a linear trend is removed before the velocity is projected onto the two frequency bands. The phase $\phi$ is the argument of the analytic signal of the line-averaged compression $c$, so that $\phi=0$ corresponds to compression and $\phi=\pi$ to expansion. Phase-conditioned quantities are obtained by integrating the Fourier representation over each phase sector, with equal weight given to each interval within a group.

The wall-normal work is $S_{ww}=(3.66\pm0.31)\times10^{-3}U_\infty^3/R$ in the strong group and $(0.80\pm0.20)\times10^{-3}U_\infty^3/R$ in the weak group, where $\pm$ denotes the standard error of the mean over the intervals of each group. The ratio is $4.6\pm1.2$ (table~\ref{tab:conditional-work}). The two groups are completely separated, with the smallest value in the strong group exceeding twice the largest value in the weak group (figure~\ref{fig:window-work}\textit{a}). The mean-shear term $P_{uw}$ supplies energy in both groups. In the strong group the slow compression does more work, whereas the mean wall-normal compression does less. The sum of mean and slow production, $P_H+S$, falls from $11.54$ to $9.58$ (in units of $10^{-3}U_\infty^3/R$): the slow deformation thus supplies a larger share of a smaller local energy input.

\begin{table}
 \begin{center}
 \def~{\hphantom{0}}
 \begin{tabular}{lrr}
  Contribution & Weak work & Strong work \\[3pt]
  $10^3P_H$ & 10.877 & 5.990 \\
  $10^3P_{uw}$ & 0.812 & 0.887 \\
  $10^3P_{ww}$ & 10.328 & 5.316 \\
  $10^3S$ & 0.667 & 3.589 \\
  $10^3S_{ww}$ & 0.800 & 3.659 \\
  $10^3(P_H+S)$ & 11.544 & 9.579 \\
  $10^3\langle q c_+\rangle$ & 2.234 & 6.258 \\
  $-10^3\langle q c_-\rangle$ & $-1.434$ & $-2.599$ \\
 \end{tabular}
 \caption{Conditional work contributions averaged along the lower-centre line, in units of $U_\infty^3/R$. Here $c_+=\max(c,0)$ and $c_-=\max(-c,0)$, and the last two rows sum to $S_{ww}$.}
 \label{tab:conditional-work}
 \end{center}
\end{table}

\begin{figure}
 \centering
 \includegraphics[width=379.12bp]{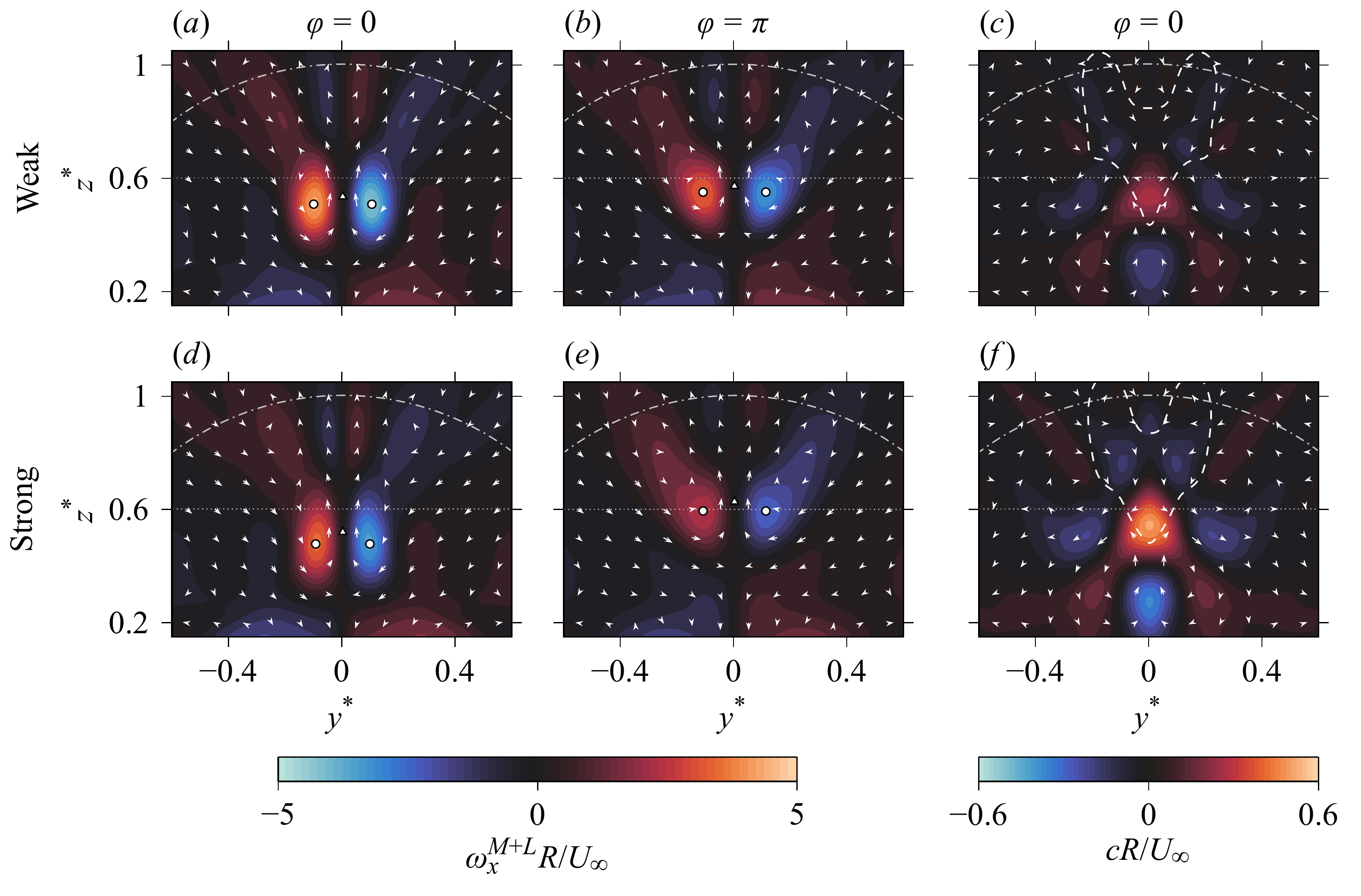}
 \caption{Phase-conditioned cross-plane structure at $x^*=7.75$ and $\ReR=1370$: (\textit{a},\textit{d}) compression phase $\phi=0$ and (\textit{b},\textit{e}) expansion phase $\phi=\pi$ of the streamwise vorticity $\omega_x^{M+L}$ of $\overline{\boldsymbol U}+\langle\boldsymbol u_L\mid\phi\rangle$; (\textit{c},\textit{f}) slow compression at $\phi=0$. Phase sectors have half-width $\pi/4$. Arrows show cross-plane velocity in (\textit{a},\textit{b},\textit{d},\textit{e}) and slow velocity in (\textit{c},\textit{f}). Circles mark rotation maxima, triangles the central upwash maximum and dashed contours in (\textit{c},\textit{f}) $\langle w_H^2\mid\phi=0\rangle/U_\infty^2=0.02$.}
 \label{fig:conditional-structure}
\end{figure}

The compression is associated with the counter-rotating streamwise vortex pair that surrounds the central upwash. Figure~\ref{fig:conditional-structure} shows the conditional field $\overline{\boldsymbol U}+\langle\boldsymbol u_L\mid\phi\rangle$ at the phases of compression and expansion. The right-hand core has negative and the left-hand core positive streamwise vorticity, which produces upward motion between them. The centres of rotation are located as maxima of the cross-plane swirling strength
\begin{equation}
 \lambda_{ci}^{\perp}=\tfrac12\left[4\det\boldsymbol{A}_{\perp}-(\operatorname{tr}\boldsymbol{A}_{\perp})^2\right]_+^{1/2},
 \qquad
 \boldsymbol{A}_{\perp}=\begin{pmatrix}\partial_y V&\partial_z V\\\partial_y W&\partial_z W\end{pmatrix},
\end{equation}
where $\boldsymbol{A}_{\perp}$ is the cross-plane block of the velocity-gradient tensor of the conditional field, with $(V,W)$ its cross-plane velocity components. At these locations the full velocity-gradient tensor also has a pair of complex-conjugate eigenvalues, consistent with the swirling-strength criterion of \citet{ZhouAdrianBalachandarKendall1999}, and at $x^*=7.75$ its real eigenvector lies within $3^\circ$ of the streamwise direction. Counter-rotating crossflow is also found in the sections examined at $x^*=6.5$ and $9$.

In the conditional field of the strong group at $x^*=7.75$, the rotation maximum ($y^*\approx0.10$) and the central upwash maximum rise together by about $0.11R$ from compression to expansion (from $z^*=0.52$ to $0.63$ for the upwash, versus only $0.53$ to $0.57$ in the weak group; figure~\ref{fig:conditional-structure}). At $z^*=0.6$, the wall-normal gradient of the conditional upwash in the strong group accordingly changes sign, from $-0.59$ to $0.26\,U_\infty/R$. This height lies on the lower flank of the shedding-stress maximum ($\langle w_H^2\rangle$ peaks at $z^*=0.66$ and retains more than $90\,\%$ of its peak value at $z^*=0.6$), and in all six strong intervals the upwash maximum reaches or crosses $z^*=0.6$.

The upwash velocity alone distinguishes the two groups. The slow upwash at $(x^*,y^*)=(7.75,0)$ is fitted by least squares over $0.2\leq z^*\leq1.05$ as $w_L(z^*,t)\approx a(t)\overline W(z^*)-d(t)\partial_z\overline W(z^*)$, where the first term represents a change in strength and the second, to first order, a vertical displacement $d$ of the mean profile. The fit explains on average $86.4\,\%$ of the variance of $w_L$ ($68.8$--$91.6\,\%$ in individual intervals): $89.0\,\%$ in the strong group and $83.4\,\%$ in the weak group, and the displacement term alone explains $79.5\,\%$ and $60.3\,\%$, respectively. The six intervals with the largest r.m.s.\ displacement are exactly the strong-work intervals, with $\langle d^2\rangle^{1/2}/R=0.04$--$0.06$ compared with $0.01$--$0.03$ in the weak group. Across all eleven intervals, the relation is continuous rather than binary: $\langle d^2\rangle^{1/2}$ correlates strongly with both $S$ and $S_{ww}$ (correlation coefficients $0.93$ and $0.94$), as do the compression amplitude $A_c$ ($0.88$) and the normalised work $\kappa$ ($0.94$; figure~\ref{fig:window-work}\textit{b}). At the compression phase, the rotation maximum is weaker in the strong group than in the weak group ($\lambda_{ci}^{\perp}R/U_\infty=1.35$ and $1.83$, respectively). Strong slow work is therefore associated with a larger excursion of the upwash, whereas the stronger mean compression in the weak group gives a larger $P_{ww}$ (table~\ref{tab:conditional-work}).

The continuity equation relates this geometry to the work. By incompressibility, $c=-\partial_z w_L=\partial_x u_L+\partial_y v_L$, so that
\begin{equation}
 S_{ww}=\langle q\,\partial_x u_L\rangle+
          \langle q\,\partial_y v_L\rangle .
 \label{eq:compression-extension}
\end{equation}
The spanwise-extension term, $\langle q\,\partial_y v_L\rangle$, accounts for virtually all of $S_{ww}$ ($101\,\%$ in the strong group and $104\,\%$ in the weak group, with a small negative streamwise offset). When the vortex rotation is concentrated lower in the wake, the crossflow spreads laterally above the cores and the upward velocity decreases with height, which produces spanwise extension together with wall-normal compression in the stress layer. The dominant local work is therefore associated with the cross-plane deformation induced by the streamwise vortex pair.

The shedding stress is oriented closely with this cross-plane deformation: at the compression phase, $\langle w_H^2\rangle$ accounts for about $94\,\%$ of the trace of the shedding covariance in both groups, and the principal stress direction lies within $10^\circ$ ($5^\circ$ in the strong group) of the most compressive principal direction of strain, so the stress is aligned with the direction along which the crossflow deformation does positive work.

\begin{figure}
 \centering
 \includegraphics[width=342.06bp]{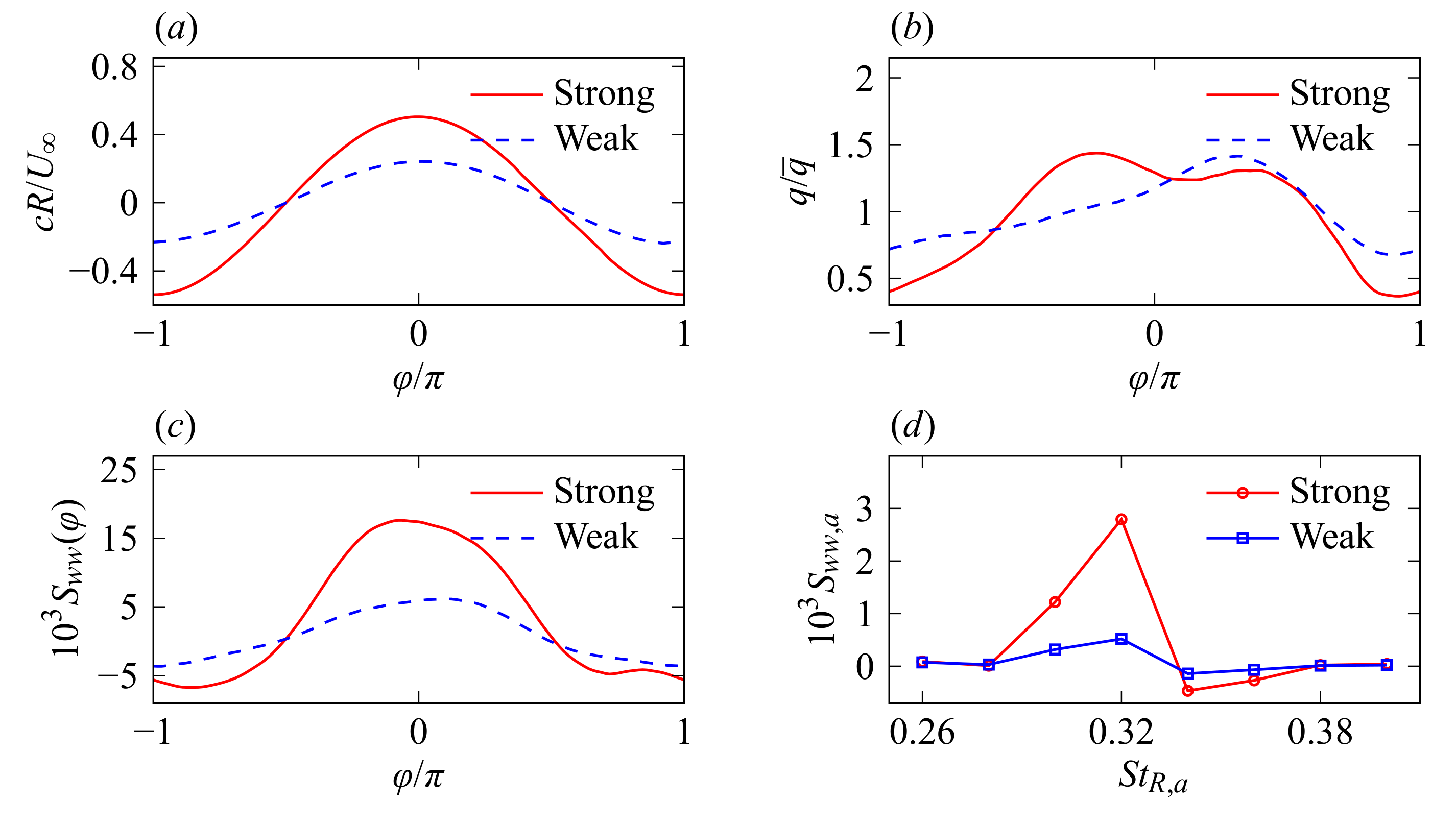}
 \caption{Phase-conditioned cycle on the lower-centre line at $\ReR=1370$: (\textit{a})--(\textit{c}) phase averages of slow compression, normalised shedding stress $q=w_H^2$ and normal work; (\textit{d}) pair contribution to $S_{ww}$ from $(\mathit{St}_{R,a},\mathit{St}_{R,a}+0.04)$ beating at $\StR=0.04$. Phase sectors in (\textit{a})--(\textit{c}) have half-width $\pi/8$.}
 \label{fig:compression-cycle}
\end{figure}

The increase in work also has a temporal origin. Since $c$ has zero mean in every interval, $J=\langle c_+\rangle=\langle c_-\rangle$. We define compression- and expansion-weighted stresses by
\begin{equation}
 q_c=\frac{\langle q c_+\rangle}{J},\qquad
 q_e=\frac{\langle q c_-\rangle}{J},
 \qquad\text{so that}\qquad S_{ww}=J(q_c-q_e).
 \label{eq:compression-cycle}
\end{equation}
Compression and expansion accumulate equal strain over a cycle, but they act on different stresses. From the weak to the strong group, $q_c/U_\infty^2$ rises from $0.026$ to $0.036$, whereas $q_e/U_\infty^2$ changes little ($0.0164$ and $0.0150$). The mean positive strain rate $J$ doubles (factor of $2.0$) and the stress difference $q_c-q_e$ increases by a factor of $2.3$, together accounting for the $4.6$-fold increase in $S_{ww}$. The stronger compressive strain thus acts preferentially on larger shedding stresses (figure~\ref{fig:compression-cycle}\textit{a}--\textit{c} and table~\ref{tab:conditional-work}).

\subsubsection{Difference-frequency coupling and the spatial work pattern}

The intervals of length $50R/U_\infty$ have a frequency resolution of $\Delta\StR=0.02$. On this grid, the broadband shedding peak at $\StR\approx0.345$ and the low-frequency component at $\StR\approx0.046$ in figure~\ref{fig:spod_energy}\textit{b} fall on neighbouring shedding bins within $0.25\leq\StR<0.45$ and on the slow bin $\StR=0.04$, respectively. The slow modulation of the stress can then be written explicitly in terms of the shedding components. For the positive-frequency coefficients $\widehat w_f$ of the wall-normal shedding velocity,
\begin{equation}
 \widehat q_{0.04}=2\sum_{f=0.26}^{0.40}
       \widehat w_{f+0.04}\widehat w_f^*,\qquad \Delta f=0.02.
 \label{eq:stress-difference-frequency}
\end{equation}
The work done by the slow compression on the stress of each pair is $4\operatorname{Re}\langle\widehat w_{f+0.04}\widehat w_f^*\widehat c_{0.04}^*\rangle$. On the lower-centre line, compression at $\StR=0.04$ accounts for $94\,\%$ of $S_{ww}$ in the strong group, and the pair $(0.32,0.36)$ alone contributes $76\,\%$ of the group-mean $S_{ww}$ (ranging over $53$--$97\,\%$ in individual strong intervals; figure~\ref{fig:compression-cycle}\textit{d}). The phase factor of this pair increases from $0.59$ in the weak group to $0.86$ in the strong group, and its amplitude product by a factor of $3.69$. The beating of the two shedding components is thus phase-locked with the slow compression by the central upwash, reinforcing the normal work at their difference frequency.

\begin{figure}
 \centering
 \includegraphics[width=374.22bp]{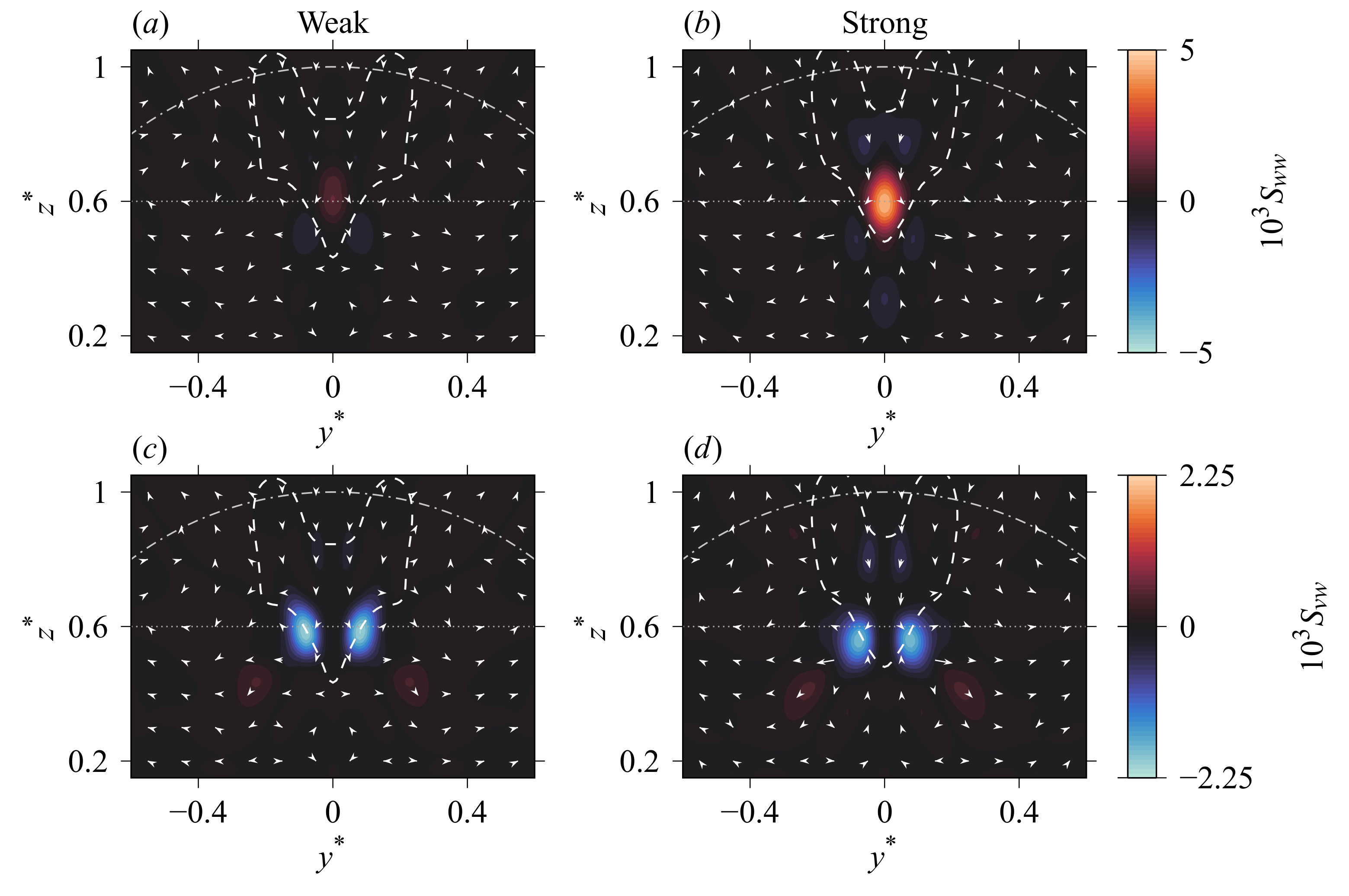}
 \caption{Spatial distribution of the slow work at $x^*=7.75$ and $\ReR=1370$: (\textit{a},\textit{b}) normal work $S_{ww}$; (\textit{c},\textit{d}) cross-plane shear work $S_{vw}$ \eqref{eq:crossplane-shear-work}. Rates are in units of $U_\infty^3/R$; arrows show the cross-plane interaction flux $\boldsymbol Q$ \eqref{eq:mechanism-paired-flux} (length $0.1$ corresponds to $5\times10^{-4}U_\infty^3$) and dashed contours mark $\langle w_H^2\mid\phi=0\rangle/U_\infty^2=0.02$.}
 \label{fig:conditional-work-fields}
\end{figure}

The work has a distinctly three-dimensional distribution (figure~\ref{fig:conditional-work-fields}). Positive $S_{ww}$ is concentrated around the lower central stress layer, whereas away from the centre plane the cross-plane shear acts on the spanwise--wall-normal covariance through
\begin{equation}
 S_{vw}=-\left\langle v_Hw_H\left(\partial_z v_L+\partial_y w_L\right)\right\rangle .
 \label{eq:crossplane-shear-work}
\end{equation}
This shear term is negative in the two lobes adjoining the central region of positive work. Its separation from the source of normal work explains why the response on the centre plane differs from that of the surrounding flow.

Across the vortex pair, the negative shear work on the flanks outweighs the positive central contribution. Averaging over the wake volume $6.5\leq x^*\leq9$, $|y^*|\leq0.6$ and $0.2\leq z^*\leq1.05$ gives, for the strong group,
\begin{equation}
 \langle S_{ww}\rangle_V=1.85\times10^{-5},\qquad
 \langle S_{vw}\rangle_V=-5.67\times10^{-5},\qquad
 \langle S\rangle_V=-4.75\times10^{-5},
\end{equation}
in units of $U_\infty^3/R$. Of the two terms in $S_{vw}$, $-\langle v_Hw_H\partial_y w_L\rangle_V=-8.26\times10^{-5}$ and $-\langle v_Hw_H\partial_z v_L\rangle_V=2.60\times10^{-5}$ in the same units, so that the negative value of $S_{vw}$ comes from the lateral gradient of the slow upwash acting on the cross-plane momentum flux, partly offset by the vertical gradient of the slow spanwise velocity. The shear work $S_{vw}$ is the largest negative contribution, with a magnitude $1.2$ times the net negative work, and the remaining contributions give a small positive offset. The strong central compression is thus embedded in a surrounding deformation field that extracts energy from the shedding band. The conditional stress is also spatially concentrated: its ratio between compression and expansion phases drops from $3.0$ on the central line to $1.2$ after volume averaging. The slow motion of the vortex pair therefore produces local amplification flanked by regions of negative work.

The local deformation is accompanied by spatial transport. With $T_L=-\langle u_{Li}u_{Hj}\partial_j u_{Hi}\rangle$ denoting the local energy transfer to the slow field and $Q_j=\langle u_{Li}u_{Hi}u_{Hj}\rangle$ the interaction flux, incompressibility ($\partial_j u_{Hj}=0$) and the product rule give
\begin{equation}
 S+T_L=-\partial_jQ_j .
 \label{eq:mechanism-paired-flux}
\end{equation}
In the strong group, the averages along the lower-centre line are $S=3.59$, $T_L=0.38$ and $-\partial_jQ_j=3.97$, and the streamwise, spanwise and wall-normal contributions to the flux convergence are $0.07$, $-0.40$ and $4.30$ (all in units of $10^{-3}U_\infty^3/R$). Both positive $S$ and positive $T_L$ on the centre line are thus supplied locally by vertical convergence of the interaction flux into the central upwash, while its spanwise component exports energy towards the flanks.

Sampling the long-window database from the windward junction through the near wake to $x^*=12$ shows that the $\StR\approx0.04$ modulation originates in the separated wake rather than from a self-sustained oscillation of the upstream horseshoe vortex. Across the upstream junction, the slow-band kinetic energy $k_L=\tfrac12\langle|\boldsymbol u_L|^2\rangle$ stays below $10^{-8}\,U_\infty^2$, more than five orders of magnitude smaller than in the near wake, while the slow velocity fluctuations there remain strongly coherent with $C_D$ (magnitude-squared coherence above $0.9$), consistent with weak potential-pressure feedback from the wake. Behind the body, $k_L$ remains small over the recirculation bubble ($x^*\leq3$) before growing roughly sixtyfold near recirculation closure and shear-layer roll-up ($x^*=3.5$--$5.0$), peaking at $k_L\approx2.9\times10^{-3}\,U_\infty^2$ near $x^*=5$. Both $w_L$ at this peak and the $\StR=0.04$ shedding-stress envelope near $x^*=4$ are strongly coherent with $C_D$ (coherence $0.97$), and the envelope phase lags monotonically downstream into the mid-wake vortex pair ($6\leq x^*\leq12$). Because global linear stability yields no unstable mode near $\StR\approx0.04$ (\S\ref{sec:stability}), the slow modulation arises nonlinearly near recirculation closure in phase with beating of the shedding envelope and convects into the lower-wake vortex pair.

In summary, two local amplification mechanisms operate in the lower central upwash at $\ReR=1370$. First, the negative vertical shear of the steady wake survives saturation, while the upwash maximum and the shedding stresses descend into the lower wake, which turns the local shear sink found at $\ReR=650$ into a source. Second, the slow vertical oscillation of the streamwise vortex pair, originating near recirculation closure ($x^*=3.5$--$5.0$), compresses the wall-normal shedding stress in phase with the stress modulation associated with beating of neighbouring shedding components. Rather than creating a net volume-integrated source, this slow breathing focuses shedding energy onto the centre plane while the surrounding cross-plane shear removes energy on the flanks of the vortex pair.
% === End of sections/mechanism_extension.tex ===

\subsection{Synthesis of the linear and nonlinear mechanisms}
\label{sec:synthesis}

Taken together, the stability results and the saturated diagnostics give a consistent picture of the change in wake dynamics between $\ReR=650$ and $1370$ at fixed inlet $\delta_{99}/R$. At $\ReR=650$, the steady flow has a single, weakly unstable varicose global mode. Shear production supplies energy almost exclusively to its streamwise component, through the lateral shear on the shoulders and the wall-normal shear on the crown of the lifted wake, and pressure--strain work redistributes this energy to the cross-stream components. Nonlinear saturation raises the frequency from $\StR=0.191$ to that of the regular hairpin shedding, $\StR\approx0.21$. The steady flow carries a weak layer of negative vertical shear beneath its lifted velocity deficit, but mixing by the saturated shedding erases it: the mean profile $\overline U(z^*)$ on the centre plane is monotonic, and the upward flux of streamwise momentum by the shedding fluctuations, $C^H_{uw}>0$, removes energy from the fluctuations in the lower central upwash rather than supplying it.

At $\ReR=1370$ the linear and nonlinear dynamics change together. The steady flow now has a broad branch of unstable, purely varicose modes spanning the saturated shedding band, together with a much weaker, predominantly antisymmetric family, so that the single-frequency selection found at $\ReR=650$ no longer applies. Lateral shear on the shoulders and wall-normal shear on the crown remain the main sources of the dominant mode, but the stronger steady upwash adds direct production of wall-normal velocity inside the elevated wake core and transfers a substantial part of the modal energy to the cross-stream motions. The steady flow also carries a roughly fourfold stronger layer of negative vertical shear beneath its lifted velocity deficit, from which the elevated unstable modes draw negligible energy. In the saturated wake this layer survives, while saturation lowers the central upwash maximum, turns the steady wall-normal extension at $z^*=0.6$ into compression and brings the shedding stresses down into the layer. The lower-centre shear sink found at $\ReR=650$ thus turns into a local shear source, complementing the much larger crown source already present in the linear mode. Two further nonlinear processes operate. Triadic coupling feeds the second harmonic both directly from the stationary shear and through the self-interaction of the shedding mode. Concurrently, slow modulation at $\StR\approx0.04$ arises nonlinearly near recirculation closure ($x^*=3.5$--$5.0$) rather than in the upstream horseshoe vortex, and is phase-locked with the stress modulation associated with beating between neighbouring shedding components at $\StR=0.32$ and $0.36$. In the intervals in which the counter-rotating streamwise vortex pair makes its largest vertical excursions, the slow wall-normal compression acts in phase with this stress modulation on the lower flank of the stress maximum and increases the local normal work by a factor of more than four. This positive compression work locally focuses shedding energy on the centre plane while being flanked by negative cross-plane shear work on the sides of the vortex pair.

\section{Conclusions}
\label{sec:conclusions}

Direct numerical simulations and global stability analyses of the steady flow, performed on the same spectral-element mesh, have been used to study the near-wake structure, the instability and the nonlinear energy transfer of the flow past a hemisphere in a Blasius boundary layer ($\delta_{99}/R=1.165$ at the inlet) at $\ReR=650$, close to the onset of global instability, and at $\ReR=1370$. The main findings are as follows.

\begin{enumerate}
  \item \textit{Wake organisation and spectral content.} At both Reynolds numbers the wall couples the upstream horseshoe-vortex system, the separated top and side shear layers and the hairpin-vortex wake. Increasing $\ReR$ from $650$ to $1370$ raises the dominant shedding frequency from $\StR\approx0.21$ to the band $0.25\leq\StR<0.45$, spreads the modal energy over a wider range of frequencies and introduces a quasi-periodic modulation at $\StR\approx0.04$ that is absent at $\ReR=650$.

  \item \textit{Global linear instability.} At $\ReR=650$ the steady flow has a single unstable varicose global mode ($\sigma=0.057$, $\StR=0.191$), sustained jointly by the lateral shear on the shoulders and the wall-normal shear on the crown, with pressure--strain work feeding the cross-stream velocity components. At $\ReR=1370$ this is replaced by a broad branch of purely varicose unstable modes over $0.22\leq\StR\leq0.66$, peaking at $\sigma=0.24$ ($\StR=0.40$), together with a much weaker, predominantly antisymmetric family ($\sigma\leq0.03$). Shoulder and crown shear remain the main sources of the dominant mode, while gradients of the steady upwash contribute $13\,\%$ of its production through direct production of $\hat w$. Locally normalised production shares show that wall-normal crown shear dominates near-wake generation ($1\leq x^*<4$) before lateral shoulder shear overtakes downstream.

  \item \textit{Triadic energy transfer at $\ReR=1370$.} TOD identifies three dominant convective routes: shedding production, from the stationary shear to the shedding mode; direct harmonic production, from the stationary shear to the second harmonic; and self-interaction harmonic production, in which the shedding mode forces its own second harmonic. Shedding production carries by far the largest flux. All three routes become active at $x^*\approx3.5$, where the separated shear layer has developed into the coherent wake. Of the combined resolved four-rank convective flux into the second harmonic from its two dominant routes, $60\,\%$ comes directly from the stationary shear and $40\,\%$ through self-interaction, a route with much stronger spatial cancellation between gain and loss.

  \item \textit{Persistent negative shear and slow compression in the lower central upwash.} At $\ReR=1370$ two local amplification mechanisms operate in the lower central upwash. First, both steady flows carry negative vertical shear beneath the lifted velocity deficit, from which the elevated linear modes draw negligible energy. Mixing erases this layer at $\ReR=650$, but at $\ReR=1370$, where the steady shear is four times stronger, it survives saturation. As saturation lowers the central upwash and brings the shedding stresses down to $z^*=0.6$, the upward flux of streamwise momentum turns from a local sink at $\ReR=650$ into a source. Second, the vertical breathing of the counter-rotating streamwise vortex pair produces a slow wall-normal compression on the lower flank of the shedding-stress maximum. In the six intervals with the largest upwash displacement, the slow normal work is more than four times that in the remaining intervals, and $76\,\%$ of it is phase-locked with the $\StR=0.04$ stress modulation associated with beating between the components at $\StR=0.32$ and $0.36$. Rather than acting as a net volume-integrated source, this slow compression locally focuses shedding energy onto the centre plane while cross-plane shear on the flanks removes shedding energy. Streamwise sampling traces this $\StR\approx0.04$ modulation to the end of the recirculation region and shear-layer roll-up ($x^*=3.5$--$5.0$), whereas the upstream horseshoe-vortex junction exhibits only a weak pressure-driven response.
\end{enumerate}

Natural extensions of this work are to other submergence ratios and to inflows with controlled free-stream disturbances or slight asymmetry. The latter would show whether the weakly growing, predominantly antisymmetric modes found at $\ReR=1370$ underlie the asymmetric wake oscillations observed in experiments.

% \backsection[Supplementary data]{\label{SupMat}Supplementary material and movies are available at \\https://doi.org/10.1017/jfm.2026}

\backsection[Acknowledgements]{Computational resources were provided by the National Academic Infrastructure for Supercomputing in Sweden (NAISS), funded by the Swedish Research Council, and resources of the Computational Shared Facility 3 (CSF3) at the University of Manchester.}

\backsection[Funding]{This work was supported by the National Natural Science Foundation of China (Grant No. 52372360) and Shanghai Key Lab of Vehicle Aerodynamics and Vehicle Thermal Management Systems (grant number 23DZ2229029). }

\backsection[Declaration of interests]{The authors report no conflict of interest.}

\backsection[Data availability statement]{The NekRS case files and the processed data that support the findings of this study will be made openly available in the GitHub repository \textsc{NekHemi} (\url{https://github.com/hweifluids/NekHemi}) upon publication.}

\backsection[Author ORCIDs]{H. Wei, \url{https://orcid.org/0000-0003-4286-8345}; Y. Xie, \url{https://orcid.org/0000-0002-4734-9846}; C. Xia, \url{https://orcid.org/0000-0002-7174-3034}; Q. Jia, \url{https://orcid.org/0009-0008-4247-1763}; Z. Yang, \url{https://orcid.org/0009-0001-4797-8140}; S. Xiao, \url{https://orcid.org/0000-0002-6364-6365}.}

% \backsection[Author contributions]{Authors may include details of the contributions made by each author to the manuscript'}

\appendix
% === Inlined from sections/stability_appendix.tex ===
\section{Base flows and global spectra}
\label{app:stability-method}

\subsection{Steady base flows}

Let $\boldsymbol{X}=(\boldsymbol{U},P)$ denote the flow state and let $\Phi_T(\boldsymbol{X})$ advance \eqref{eq:nse} over a time $T$ with the DNS discretisation. A steady flow is a fixed point of $\Phi_h$ for any $h$. We solve $\Phi_h(\boldsymbol{X})-\boldsymbol{X}=0$ by Newton iteration \citep{KnollKeyes2004},
\begin{equation}
  \bigl[\mathrm{D}\Phi_h(\boldsymbol{X}_n)-I\bigr]\delta \boldsymbol{X}_n=-\bigl[\Phi_h(\boldsymbol{X}_n)-\boldsymbol{X}_n\bigr],
  \qquad \boldsymbol{X}_{n+1}=\boldsymbol{X}_n+\alpha_n\delta \boldsymbol{X}_n ,
  \label{eq:stability-newton}
\end{equation}
with a time-integration horizon $h=4R/U_\infty$. The Jacobian is applied through centred differences of $\Phi_h$, the correction is computed with the generalised minimal residual method (GMRES) using at most 64 directions, and $\alpha_n$ is halved, starting from unity, until the residual norm decreases. The iteration starts from the time-averaged DNS field at $\ReR=1370$ and from a lower-order steady solution at $\ReR=650$.

Steadiness is then measured with the physical time step. Let $\Delta\boldsymbol{U}(T)$ be the change in velocity after unforced evolution over a time $T$, and $\|\cdot\|$ the quadrature-weighted $L_2$ norm. Table~\ref{tab:stability-base} lists the squared defect $d_1^2=\|\Delta\boldsymbol{U}(1)\|^2$ and the relative drift rate $r=\|\Delta\boldsymbol{U}(0.2)\|/(0.2\,\|\boldsymbol{U}_b\|)$. The curved GLL mesh is reflection-symmetric about $y^*=0$ to machine precision ($<10^{-14}$), and the converged base flows on the DNS mesh are symmetric to round-off: their odd kinetic-energy fractions are $O(10^{-14})$ at $\ReR=650$ and $O(10^{-12})$ at $\ReR=1370$, with $\max|V_b(y^*=0)|<10^{-5}U_\infty$. For the eigenvalue check below, the base flows were also interpolated to a mesh of $5.5\times10^4$ elements at the same order and reconverged with the same Newton iteration.

\begin{table}
  \begin{center}
  \def~{\hphantom{0}}
  \begin{tabular}{rcccc}
    & \multicolumn{2}{c}{$\ReR=650$} & \multicolumn{2}{c}{$\ReR=1370$} \\
    Elements & $d_1^2$ & $r$ & $d_1^2$ & $r$ \\[3pt]
    $5.5\times10^4$ & $9.7\times10^{-8}$ & $2.2\times10^{-5}$ & $1.4\times10^{-6}$ & $8.3\times10^{-5}$ \\
    DNS mesh & $1.4\times10^{-7}$ & $2.4\times10^{-5}$ & $4.1\times10^{-7}$ & $4.3\times10^{-5}$ \\
  \end{tabular}
  \caption{Departure of the base flows from steadiness, in units of $U_\infty^2R^3$ for $d_1^2$ and $U_\infty/R$ for $r$.}
  \label{tab:stability-base}
  \end{center}
\end{table}

\subsection{Eigenvalues of the time map}

The eigenvalues of \eqref{eq:stability-eigenproblem} are obtained from the linearised map $\mathcal{M}_T=\mathrm{D}\Phi_T(\boldsymbol{X}_b)$, whose eigenvalues are $\mu=\exp(\lambda T)$ \citep{EdwardsEtAl1994}. Its action is evaluated as
\begin{equation}
  \mathcal{M}_T\boldsymbol{v}\simeq
  \frac{\Phi_T(\boldsymbol{X}_b+\epsilon\boldsymbol{v})-\Phi_T(\boldsymbol{X}_b-\epsilon\boldsymbol{v})}{2\epsilon},
  \qquad
  \epsilon=4\times10^{-6}\,\frac{1+\|\boldsymbol{X}_b\|}{\|\boldsymbol{v}\|},
  \label{eq:stability-map}
\end{equation}
so that the linear and nonlinear problems share the same discretisation. A Krylov--Schur iteration \citep{Stewart2002} builds an orthonormal basis $V_m$ satisfying $\mathcal{M}_TV_m=V_mH_m+\beta\boldsymbol{v}_{m+1}\boldsymbol{e}_m^{\mathsf T}$ and restarts from the Schur vectors associated with the eigenvalues of largest modulus. An eigenpair $H_m\boldsymbol{y}=\mu\boldsymbol{y}$ with $\|\boldsymbol{y}\|_2=1$ gives the Ritz pair $(\mu,V_m\boldsymbol{y})$ with residual
\begin{equation}
  \rho=\|\mathcal{M}_TV_m\boldsymbol{y}-\mu V_m\boldsymbol{y}\|=|\beta\,\boldsymbol{e}_m^{\mathsf T}\boldsymbol{y}| .
  \label{eq:stability-residual}
\end{equation}
The growth rate and frequency follow from $\sigma=\ln|\mu|/T$ and $\omega=\arg\mu/T$. On the DNS mesh we use $\Delta t^*=10^{-3}$ and $T=0.4$, which resolves $\StR\leq1.25$ without aliasing, with $m=48$ and 16 retained directions at $\ReR=650$ and $m=128$ with 64 retained directions over five restart sweeps (384 linearised propagations) at $\ReR=1370$. Because $|\mu|=\exp(\sigma T)$, the Krylov--Schur iteration prioritises the eigenvalues of largest modulus within the subspace generated from an initial direction of mixed parity. At $\ReR=650$, it converges the single unstable mode together with four damped modes down to $\sigma=-0.032$, and no further unstable eigenvalue appears in the $m=48$ subspace. More eigenvalues satisfy the plotting threshold $\rho\leq5\times10^{-3}$ in figure~\ref{fig:stability-spectrum}\textit{b} than in (\textit{a}), because a wider Krylov subspace is needed to capture the multi-mode unstable branch and because high-frequency viscous damping is weaker at $\ReR=1370$.

\subsection{Verification}

Table~\ref{tab:stability-verification} compares the unstable eigenvalue at $\ReR=650$ on the two meshes. The eightfold reduction in the number of elements changes the growth rate by $4.8\,\%$ and the frequency by $0.25\,\%$. On the coarser mesh, horizons $T=0.2$, $0.4$ and $0.8$ and time steps $\Delta t^*=10^{-3}$ and $5\times10^{-4}$ give $\sigma=0.05384$ to five significant figures, and halving $\epsilon$ changes $\mathcal{M}_T\hat{\boldsymbol{u}}$ by less than $2\times10^{-6}$. The energy budget of \S\ref{sec:stability}, evaluated independently of the eigenvalue solver, reproduces the growth rate to within $10^{-5}$ on both meshes.

\begin{table}
  \begin{center}
  \def~{\hphantom{0}}
  \begin{tabular}{rcccccc}
    Elements & $T$ & $\sigma$ & $\StR$ & $\rho$ & $P/(2E)$ & $\sigma$ from budget \\[3pt]
    $5.5\times10^4$ & 0.8 & 0.05384 & 0.19175 & $3.0\times10^{-6}$ & 0.2122 & 0.05385 \\
    DNS mesh & 0.4 & 0.05652 & 0.19126 & $1.2\times10^{-5}$ & 0.2130 & 0.05653 \\
  \end{tabular}
  \caption{Unstable eigenvalue at $\ReR=650$ on two meshes. Here $\rho$ is measured by propagating the eigenvector with \eqref{eq:stability-map}.}
  \label{tab:stability-verification}
  \end{center}
\end{table}

At $\ReR=1370$ on the DNS mesh, all unstable members of the primary varicose branch converge to Ritz residuals $\rho<10^{-9}$ by the fifth Krylov--Schur sweep, and between the fourth and fifth sweeps their growth rates and frequencies change by less than $2\times10^{-6}$ and $3\times10^{-8}$, respectively. Table~\ref{tab:stability-branch} lists representative converged modes of the primary branch and of the secondary family with mixed parity. Propagating the four best-converged modes with \eqref{eq:stability-map} gives direct residuals $\rho_{\text{prop}}\approx2\times10^{-6}$, and the full-domain Reynolds--Orr energy budgets close to within $10^{-3}$ for all 20 saved unstable modes. A base flow with a larger defect, $d_1^2=1.0\times10^{-5}$, yields unstable modes over the same frequency band and with similar growth rates.

For the leading secondary mode in table~\ref{tab:stability-branch} ($64\,\%$ odd energy), the odd projection $\hat{\boldsymbol{u}}_{\text{odd}}=(\hat{\boldsymbol{u}}-\mathcal{R}\hat{\boldsymbol{u}})/2$, propagated directly at $T=0.4$ and $\Delta t^*=10^{-3}$, reproduces the eigenvalue to five significant figures, with $\rho_{\text{prop}}\approx2\times10^{-5}$. Halving $\epsilon$ changes $\mathcal{M}_T\hat{\boldsymbol{u}}_{\text{odd}}$ by about $10^{-6}$. The secondary family thus contains genuine unstable antisymmetric global modes of the symmetric steady base flow, and the mixed global parity of the eigenvectors computed without symmetry restriction reflects their near-degeneracy with closely spaced lower-growth even modes.

\begin{table}
  \begin{center}
  \def~{\hphantom{0}}
  \begin{tabular}{lccccccc}
    Branch & $\StR$ & $\sigma$ & $\rho_{\text{Ritz}}$ & $\rho_{\text{prop}}$ & $P/(2E)$ & $\sigma_{\text{budget}}$ & Closure \\[3pt]
    Varicose & 0.22447 & 0.06320 & $2.3\times10^{-10}$ & --- & 0.3097 & 0.06343 & $7.6\times10^{-4}$ \\
    Varicose & 0.29733 & 0.20319 & $2.3\times10^{-16}$ & $2.3\times10^{-6}$ & 0.3985 & 0.20331 & $3.1\times10^{-4}$ \\
    Varicose & 0.32505 & 0.21527 & $4.5\times10^{-16}$ & $2.2\times10^{-6}$ & 0.4184 & 0.21539 & $2.9\times10^{-4}$ \\
    Varicose & 0.37541 & 0.23655 & $4.2\times10^{-16}$ & $2.2\times10^{-6}$ & 0.4490 & 0.23666 & $2.5\times10^{-4}$ \\
    Varicose & 0.40449 & 0.23987 & $4.0\times10^{-16}$ & $2.3\times10^{-6}$ & 0.4612 & 0.23997 & $2.3\times10^{-4}$ \\
    Varicose & 0.65913 & 0.02911 & $1.7\times10^{-11}$ & --- & 0.4891 & 0.02943 & $6.5\times10^{-4}$ \\
    Mixed ($64\,\%$ odd) & 0.31967 & 0.03114 & $8.3\times10^{-6}$ & --- & 0.3153 & 0.03135 & $6.6\times10^{-4}$ \\
    Mixed ($73\,\%$ odd) & 0.34376 & 0.02344 & $6.0\times10^{-5}$ & --- & 0.3094 & 0.02364 & $6.5\times10^{-4}$ \\
  \end{tabular}
  \caption{Verification of representative converged unstable modes at $\ReR=1370$ on the DNS mesh ($m=128$, five sweeps): Ritz residual $\rho_{\text{Ritz}}$, direct propagation residual $\rho_{\text{prop}}$ evaluated with \eqref{eq:stability-map}, normalised shear production $P/(2E)$, growth rate $\sigma_{\text{budget}}$ from the full-domain energy budget and relative budget closure.}
  \label{tab:stability-branch}
  \end{center}
\end{table}

\section{Supplementary SPOD and TOD diagnostics}
\label{app:modal-diagnostics}

\subsection{SPOD filter-width sensitivity}
\label{app:spod-sensitivity}

\begin{figure*}
  \centering
  \includegraphics[width=359.38bp]{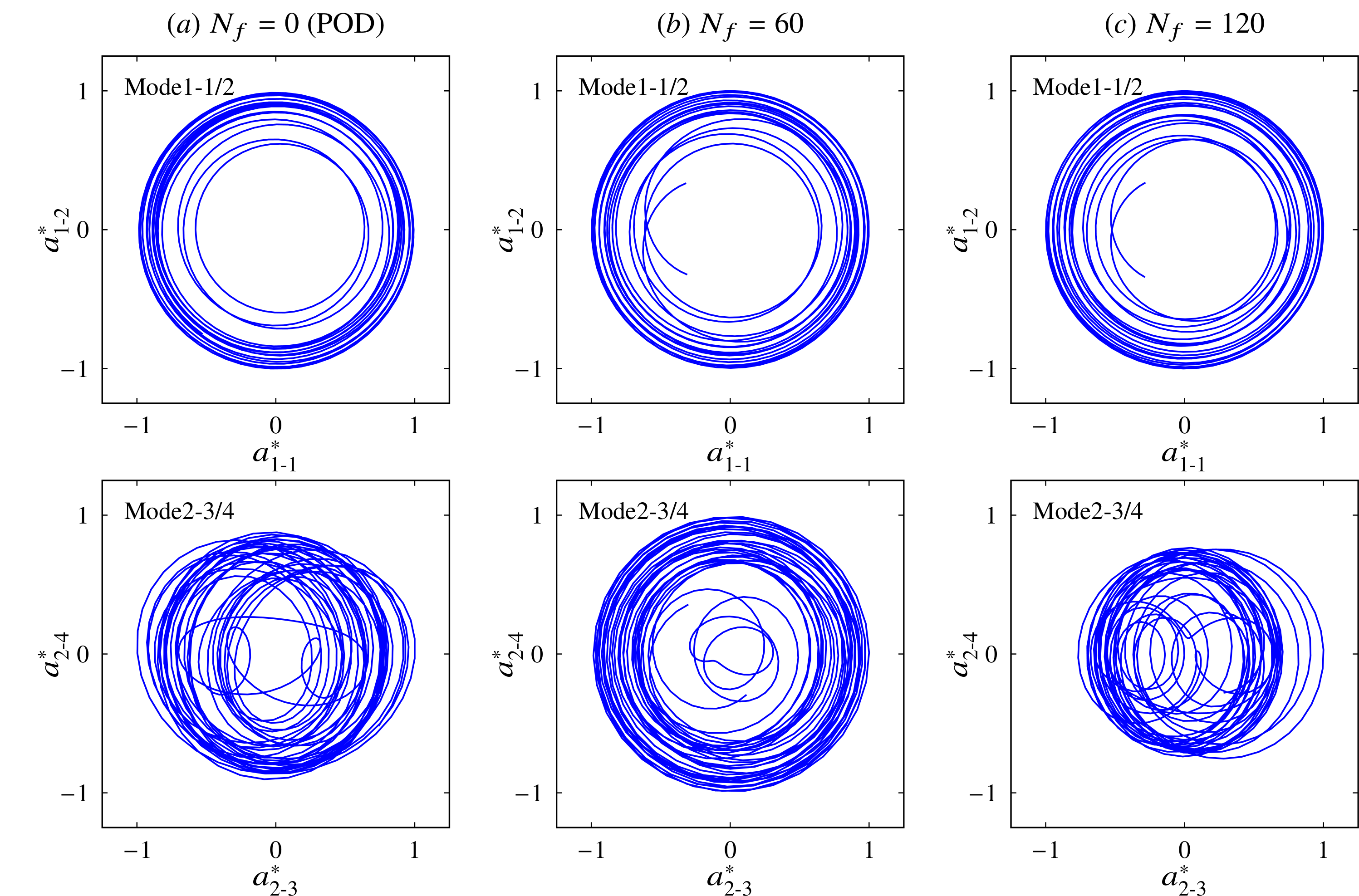}
  \caption{Phase portraits of the leading SPOD coefficient pairs at $\ReR=1370$.}
  \label{fig:spod_nf_sensitivity}
\end{figure*}

Figure~\ref{fig:spod_nf_sensitivity} compares the phase portraits of the two leading time-domain SPOD coefficient pairs at $\ReR=1370$ for filter half-widths $N_f=0$ (classical POD), $60$ and $120$. Without temporal filtering ($N_f=0$), the leading trajectories are irregular and mix frequencies. At $N_f=60$, both pairs form clean quadrature-coupled orbits while avoiding the wider spreading of modal energy over additional modes seen at $N_f=120$. Accordingly, $N_f=60$ is used in \S\ref{sec:modes}.

\subsection{Frequency-space TOD budget}
\label{app:tod-frequency}

\begin{figure*}
  \centering
  \includegraphics[width=382.32bp]{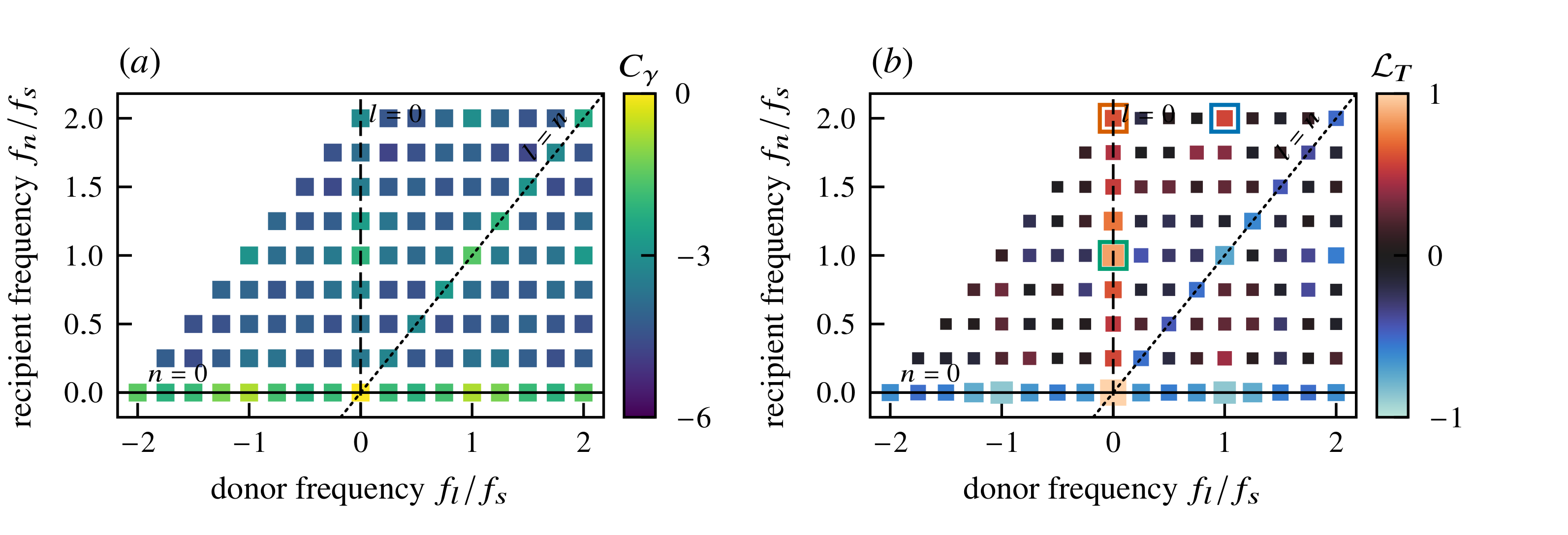}
  \caption{TOD in frequency space: (\textit{a}) leading covariance $C_\gamma=\log_{10}[\max(\gamma_1/\gamma_{1,\max},10^{-6})]$; (\textit{b}) four-rank signed work $S_T=\sum_{j=1}^{4}\todreal(T_j)$. In (\textit{b}), $\mathcal{L}_T=\operatorname{sgn}(S_T)\log(1+|S_T|/\epsilon_T)/\log(1+S_{T,\max}/\epsilon_T)$ ($S_{T,\max}=\max|S_T|$, $\epsilon_T=10^{-4}S_{T,\max}$), marker area is proportional to $|S_T|$ and boxed entries mark the three leading cross-frequency routes.}
  \label{fig:tod-frequency}
\end{figure*}

Figure~\ref{fig:tod-frequency} displays the full frequency-space matrices of leading TOD covariance and four-rank signed work across the 117 ordered triads evaluated at $\ReR=1370$ (\S\ref{sec:tod-pathways}). Large covariance along the diagonal $l=n$ corresponds to advection by the stationary catalyst with nearly quadrature forcing (e.g.\ phase $91^\circ$ at $(4,4,0)$), representing phase propagation rather than cross-frequency exchange, with its residual negative real part reflecting mean convective outflow across the open subdomain boundary. Off the diagonal, positive real work concentrates in the three boxed cross-frequency routes, namely shedding production $(0,4,4)$, direct harmonic production $(0,8,8)$ and self-interaction harmonic production $(4,8,4)$, together with stationary-driven sidebands adjacent to $f_s$.

% === End of sections/stability_appendix.tex ===

\FloatBarrier

\end{document}